\documentclass{article}
\usepackage[margin=1in]{geometry}
\usepackage{graphicx} 
\usepackage{mathtools}
\usepackage{caption}
\usepackage{subcaption}
\usepackage{amsmath}
\usepackage{amssymb}
\usepackage{array}
\usepackage{rotating}
\usepackage{booktabs}
\usepackage{placeins}

\DeclarePairedDelimiter\paren{(}{)}

\DeclarePairedDelimiter\abs{\lvert}{\rvert}

\DeclareMathOperator{\Tr}{Tr}

\usepackage{tikz, pgfplots}
\usepackage[scr=boondox]{mathalpha} 
\usepackage{tikzscale}
\usepackage{pgfplots}
\usetikzlibrary{pgfplots.fillbetween} 
\usetikzlibrary{arrows.meta, positioning, fit}
\pgfplotsset{compat=1.18}

\usetikzlibrary{arrows.meta}
\usetikzlibrary{positioning}
\usetikzlibrary{calc}
\usetikzlibrary{backgrounds}
\usetikzlibrary{shapes.geometric}

\definecolor{lightblue}{rgb}{0.63, 0.74, 0.78}
\definecolor{seagreen}{rgb}{0.18, 0.42, 0.41}
\definecolor{orange}{rgb}{0.85, 0.55, 0.13}
\definecolor{silver}{rgb}{0.69, 0.67, 0.66}
\definecolor{rust}{rgb}{0.72, 0.26, 0.06}
\definecolor{purp}{RGB}{68, 14, 156}
\definecolor{joshua}{RGB}{251,220,127}
\definecolor{sky}{RGB}{86,180,233}

\colorlet{lightsilver}{silver!30!white}
\colorlet{darkorange}{orange!75!black}
\colorlet{darksilver}{silver!65!black}
\colorlet{darklightblue}{lightblue!70!black}
\colorlet{darkrust}{rust!85!black}
\colorlet{darkseagreen}{seagreen!85!black}
\definecolor{darksky}{HTML}{154c79}

\title{Physics-informed diffusion model for reconstructing spatio-temporal cardiovascular flow}
\author{Dana Lavacot, Yuxuan Xu, Fanwei Kong\thanks{Corresponding author: kongf@wustl.edu}\\[0.5em]
\small Department of Mechanical Engineering and Materials Science\\[-0.1em]
\small Washington University, Saint Louis, MO, USA} 
\date{}

\begin{document}

\maketitle

\begin{abstract}
    Fluid flows within moving and deforming biological structures play a critical role in physiological function. In cardiovascular systems, characterizing blood flow patterns provides insights into cardiac function and disease. While advances in medical imaging enable detailed characterization of patient-specific anatomy and motion, accurately and efficiently measuring the corresponding flow fields remains challenging. Computational fluid dynamics offers an alternative but requires hemodynamic boundary conditions that are often incompletely measured. Moreover, incomplete observations may not uniquely determine the underlying flow field, motivating a probabilistic approach to flow reconstruction. We present CardioFlowGen, a physics-informed generative framework that combines a common-template representation, conditional neural fields, and latent diffusion to learn distributions of spatiotemporal flow fields across moving and anatomically varying domains. During inference, sparse velocity measurements, moving-wall boundary conditions, and continuity constraints guide the generation of flow fields within unseen moving anatomies. Experiments in idealized blood vessels and realistic left ventricular anatomies demonstrate that our model enables the reconstruction of plausible full-cycle flow fields across varying deforming geometries. Physics and sparse velocity measurement guidance improve reconstruction accuracy, enhance consistency with physical constraints, and reduce variability among generated samples. Inference-time guidance also enables reconstruction under unseen wall motions and reduces uncertainty associated with unknown inlet conditions as additional measurements become available. These findings highlight the potential of physics-informed generative modeling for reconstructing cardiovascular flow fields from incomplete and uncertain observations.
\end{abstract}

\section{Introduction}

Fluid flows within moving or deforming domains occur in a wide range of biological systems, where the motion of surrounding tissues directly interacts with fluid transport. Examples include blood flow within the beating heart and compliant vasculature, respiratory airflow, and other physiological fluid transport processes \cite{brown_cardiac_2026, taylor_experimental_2004,saib_review_2025,romano_human_2026}. Advances in medical imaging, segmentation, and registration techniques have increasingly enabled the characterization of patient-specific anatomy and motion in three dimensions over time \cite{nguyen_introductory_2020,li_multimodality_2023}. However, measuring the corresponding flow fields remains significantly more challenging. Clinical measurements typically provide only partial observations of the flow, with limitations in spatial coverage, spatial and temporal resolution, measurable velocity components, or measurement noise depending on the imaging modality \cite{bissell_4dflow_2023,zhong_application_2018}. Obtaining the full spatiotemporal flow field within such physiological systems is of great interest, as it can provide insights into the underlying fluid dynamics and transport processes, including flow organization, vortical structures, transport and residence time, pressure gradients, energy loss, and other hemodynamic metrics relevant to disease characterization, treatment planning, and surgical intervention \cite{bissell_4dflow_2023,morris_computational_2016,zhong_application_2018, mittal_computational_2016}.

Cardiac flow presents a particularly challenging and clinically significant example of this problem. Over the cardiac cycle, the heart undergoes large deformations, and the interaction between the fluid and the chamber motion, along with the heart valves, results in complex flow patterns ~\cite{cimino_vivo_2012,gharib_optimal_2006,hammareus_wall_2024}. Modern cardiac imaging and image analysis techniques can provide detailed information about chamber anatomy and motion throughout the cardiac cycle ~\cite{kong_learning_2023,kong_deep-learning_2021,sveinsson_cepero_meshgrow_2026}. However, available clinical measurements provide only partial information about intracardiac flow and are generally insufficient to uniquely determine the full velocity field ~\cite{rodriguez_munoz_intracardiac_2013}. Doppler echocardiography offers noisy measurements of specific velocity components along the ultrasound beam direction, while phase-contrast MRI can quantify flow velocity across predefined imaging planes~\cite{russ_pulsed_2023,nayak_cardiovascular_2015}. Although 4D Flow MRI provides volumetric velocity measurements, it is limited by spatial and temporal resolution, noise, and long acquisition time ~\cite{bissell_4dflow_2023, rothenberger_modeling_2022}. Invasive techniques such as cardiac catheterization can also provide pressure or flow information at specific locations but do not directly resolve the complete three-dimensional flow field~\cite{sorajja_scaihfsa_2017}.

Computational methods provide a means to reconstruct full-field flow information from available anatomical and measurement data. Conventional computational fluid dynamics (CFD) simulations solve the governing equations of blood flow in patient-specific anatomies reconstructed from medical images. However, the flow and pressure boundary conditions required for patient-specific simulations are often not fully available from clinical measurements, necessitating additional assumptions or computationally expensive parameter calibration~\cite{kong_image-based_2026,black_calibration_2023,schiavazzi_patient-specific_2017}. An alternative is to formulate flow estimation as an inverse or conditional reconstruction problem, in which the underlying flow field is inferred by enforcing consistency with available observations and governing physical constraints~\cite{wong_3d_2025,vixege_full-volume_2022,arzani_uncovering_2021,shu_physics_informed_2023}. However, when measurements are sparse or noisy, multiple flow fields may remain consistent with the available information. A probabilistic formulation is therefore particularly attractive, as it can represent a distribution of plausible flow fields conditioned on the observations rather than producing a single deterministic estimate~\cite{salvador_fast_2023,du_conditional_2024,amoros-trepat_guiding_2026}. Although recent machine learning methods have explored both deterministic reconstruction and probabilistic approaches, probabilistic flow reconstruction in moving and anatomically varying domains remains relatively unexplored.

In this work, we develop a generative machine learning model to enable probabilistic flow reconstruction in moving and anatomically varying domains, with cardiovascular flow as the primary application. Our model simultaneously incorporates the domain geometry, motion, available measurements, and governing physics into the reconstruction process. Specifically, we use a conditional neural field (CNF) to represent the flow fields on a common template, and a latent diffusion model to learn the distribution of flow trajectories across different moving geometries. The continuity constraint, moving wall boundary conditions, and available velocity measurements are incorporated through inference-time conditional guidance. We first evaluate the framework in idealized vessels with varying geometries, wall-motion patterns, and inflow conditions, demonstrating how physics and measurement guidance improve reconstruction and reduce uncertainty. Finally, we demonstrate the approach in realistic moving left-ventricular anatomies, where sparse velocity measurements and clinically motivated Doppler observations, together with physics guidance, enable promising reconstruction of intracardiac flow patterns throughout the cardiac cycle.

\section{Related Work}

\subsection{Patient-Specific CFD and Inverse Flow Modeling}

Patient-specific CFD has been increasingly used to simulate intracardiac hemodynamics using image-derived cardiac anatomy and motion \cite{mittal_computational_2016,zhong_application_2018,seo_effect_2013,vedula_hemodynamics_2015,bavo_patient-specific_2016}. More sophisticated whole-heart models have incorporated all four cardiac chambers and valves to capture their interactions with blood flow. For example, Davey et al. \cite{davey_simulating_2024} and Feng et al. \cite{feng_whole-heart_2024} developed comprehensive whole-heart fluid--structure interaction models using immersed boundary methods. More recently, Kong et al. \cite{kong_image-based_2026} developed an image-based whole-heart flow simulation framework using a finite-element arbitrary Lagrangian--Eulerian formulation with immersed valve representations, and compared simulated hemodynamics with catheterization and 4D Flow MRI measurements. Despite advances in anatomical and physiological fidelity, these approaches remain forward models that require hemodynamic boundary conditions to be prescribed or estimated. Because these conditions are often incompletely measured, their specification introduces additional assumptions and may require case-specific calibration to reproduce the available patient data.

To address uncertainties in hemodynamic boundary conditions, various approaches have been developed to estimate patient-specific parameters from clinical measurements for CFD simulations. Itu et al. \cite{itu_personalized_2017} developed a hierarchical approach to infer structured-tree boundary condition parameters from clinical pressure and flow measurements in a patient-specific coarctation model. Schiavazzi et al. \cite{schiavazzi_patient-specific_2017} used Bayesian estimation to calibrate lumped-circulation parameters for single-ventricle patients while quantifying uncertainty. Black et al. \cite{black_calibration_2023} iteratively calibrated three-element Windkessel parameters against time-resolved branch flows from 4D Flow MRI in three-dimensional aortic CFD simulations. The sensitivity of CFD predictions to simulation parameters has also been investigated. Karabelas et al. \cite{karabelas_global_2022} developed Gaussian process emulators as surrogates for CFD simulations to investigate the sensitivity of four-chamber cardiac flow to hemodynamic parameters, while Antonuccio et al. \cite{antonuccio_effects_2021} evaluated the effects of uncertain outlet resistance on predicted flow waveforms. Although these studies provide methods for parameter calibration and uncertainty quantification, they primarily focus on predefined model parameters rather than directly reconstructing complete spatiotemporal flow fields from incomplete measurements. Obtaining these flow fields still requires computationally expensive CFD simulations.

\subsection{Machine Learning for Cardiovascular Mechanics and Flow Field Reconstruction}

Recent advances in scientific machine learning have enabled efficient surrogate and reduced-order modeling of cardiovascular dynamics, including cardiac electrophysiology, electromechanics, and hemodynamics \cite{regazzoni_machine_2022,motiwale_neural_2024,cicci_efficient_2024,salvador_digital_nodate,martinez_full-field_2026}. In particular, neural operators learn mappings between functional inputs and PDE solutions that can be evaluated on new problem instances without retraining \cite{lu_learning_2021,li_fourier_2020}, with recent extensions accommodating varying geometries and spatial discretizations \cite{li_geometry-informed_2023,alkin_universal_nodate}. In cardiovascular applications, neural operators have been developed to predict heart valve leaflet deformation under varying loading conditions \cite{you_physics-guided_2022,koohy_physics-conditioned_2026} and cardiac electrical activation across different ventricular anatomies \cite{naghavi_rapid_2026}. Related learning-based approaches have also accelerated myocardial mechanics simulations \cite{cicci_efficient_2024,shi_heartsimsage_2026}. For cardiovascular hemodynamics, Du et al. \cite{du_deep_2022} learned full-field aortic flow across patient-specific geometries, Pegolotti et al. \cite{pegolotti_learning_2024} used graph neural networks to predict pressure and flow dynamics across vascular networks, and Salvador and Marsden \cite{salvador_liquid_2026} developed Liquid Fourier Latent Dynamics Networks to predict three-dimensional aortic flow under varying inflow and outflow boundary conditions. These approaches primarily serve as forward surrogates that require the defining inputs and boundary conditions to be specified. Neural operators have also been investigated for inverse reconstruction, with Kaczmarek et al. \cite{kaczmarek_reconstructing_2025} and Ryan et al. \cite{ryan_physics-informed_2026} addressing flow reconstruction and parameter inference from sparse measurements in one-dimensional vascular networks. Despite these advances, neural-operator-based reconstruction of three-dimensional flow fields within moving and deforming domains remains largely unexplored. 

Other learning-based approaches have sought to reconstruct cardiovascular flow fields from incomplete measurements. Convolutional neural networks have been used to recover high-resolution flow fields from lower-resolution volumetric measurements, such as 4D Flow MRI \cite{long_super-resolution_2023,Callmer11456266,ferdian20204dflownet,ozturk2026spatialtemporalsuperresolutiondenoising}. For reconstruction from sparse measurements, physics-informed neural networks (PINNs) incorporate the governing equations directly into the inverse problem. For example, Kissas et al. \cite{kissas_machine_2020} employed a one-dimensional blood flow model to infer arterial pressure waveforms from sparse velocity and cross-sectional area measurements, while Arzani et al. \cite{arzani_uncovering_2021} reconstructed near-wall velocity fields and wall shear stress from sparse velocity measurements without prescribing inlet and outlet boundary conditions. More recently, Wong et al. \cite{wong_3d_2025} reconstructed three-dimensional velocity and pressure fields in a moving left ventricle from noisy color-Doppler measurements while accounting for ventricular and valvular motion. Despite these advances, PINN-based reconstruction generally requires computationally expensive case-specific optimization for each new anatomy and measurement set and produces a deterministic solution rather than a distribution of plausible flow fields consistent with the available information.

\subsection{Generative Models for Probabilistic Flow Reconstruction}

Generative models offer a probabilistic approach to flow reconstruction by learning distributions of physical fields rather than predicting a single deterministic solution. In particular, diffusion and score-based generative models have emerged as promising approaches for inverse problems, where learned priors can be conditioned on incomplete observations to generate plausible solutions. Song et al. \cite{song2021scorebased} established a score-based generative framework for conditional generation and inverse problems, while Chung et al. \cite{chung_diffusion_2023} introduced diffusion posterior sampling (DPS), which incorporates measurement guidance into the reverse diffusion process without retraining the generative model. These advances have motivated applications to scientific computing, where generative models can reconstruct physical fields while incorporating available measurements and governing physical constraints. For example, Shu et al. \cite{shu_physics_informed_2023} developed a physics-informed diffusion model for flow field reconstruction from sparse or low-resolution measurements, incorporating PDE residuals during training and sampling. Huang et al. \cite{huang_diffusionpde_nodate} proposed DiffusionPDE, which learns joint distributions of PDE coefficients and solutions for forward and inverse problems under partial observations. Jacobsen et al. \cite{jacobsen_cocogen_2025} introduced CoCoGen, incorporating discretized PDE constraints and conditional models into score-based generative modeling. Amoros-Trepat et al. \cite{amoros-trepat_guiding_2026} developed a diffusion-based approach for reconstructing turbulent flow fields from sparse measurements using inference-time guidance and physics-informed training.

However, an important consideration for generative flow reconstruction is the representation of physical fields in complex geometries and on irregular spatial discretizations. Many existing diffusion-based approaches, including those discussed above, operate on regular grids. Implicit neural representations provide an alternative by representing physical fields as continuous coordinate-based functions, enabling evaluation at arbitrary spatial locations independently of a fixed discretization \cite{sitzmann_implicit_2020,tancik_fourier_2020}. Building on this representation, Du et al. \cite{du_conditional_2024} developed CoNFiLD, which combines conditional neural fields with latent diffusion to learn distributions of spatiotemporal turbulent flow fields in three-dimensional domains. Despite these advances, existing generative flow reconstruction methods have primarily been demonstrated in relatively simple, fixed domains. Probabilistic reconstruction of three-dimensional flow fields in complex, moving and deforming anatomies, while incorporating measurement and physics guidance, remains largely unexplored.

\section{Methods}

\subsection{CFD for data generation}
\label{sec:ale_mesh_motion}

Our approach aims to generate plausible full velocity fields within various deforming anatomies by leveraging the governing physics and sparse velocity measurements. This generative framework requires training on a dataset of plausible velocity fields. Our training and validation datasets were generated using three-dimensional finite-element simulations of an incompressible Newtonian fluid. Let $\Omega(t)\subset\mathbb{R}^3$ represent the fluid domain, $\mathbf{x}$ the physical coordinate, $\mathbf{u}(\mathbf{x},t)$ the velocity field, and $p(\mathbf{x},t)$ the pressure field. For deforming domains, the governing equations are expressed in the arbitrary Lagrangian--Eulerian (ALE) formulation as:
\begin{align}
    \rho \left[
    \left.\frac{\partial \mathbf{u}}{\partial t}\right|_{\boldsymbol{\chi}}
    + \paren*{\mathbf{u}-\mathbf{w}_m}\cdot\nabla_{\mathbf{x}}\mathbf{u}
    \right]
    - \nabla_{\mathbf{x}}\cdot\boldsymbol{\sigma}_f &= \mathbf{0}
    &&\text{in }\Omega(t),
    \label{eq:ale_momentum}\\
    \nabla_{\mathbf{x}}\cdot\mathbf{u} &= 0
    &&\text{in }\Omega(t),
    \label{eq:ale_continuity}\\
    \boldsymbol{\sigma}_f &= -p\mathbf{I}
    + \mu\paren*{\nabla_{\mathbf{x}}\mathbf{u}
    + \nabla_{\mathbf{x}}\mathbf{u}^{\mathsf T}},
    \label{eq:newtonian_stress}
\end{align}
where $\rho$ and $\mu$ are the fluid density and dynamic viscosity, $\boldsymbol{\chi}$ is the ALE reference coordinate, and $\mathbf{w}_m$ is the mesh velocity. The fixed-domain formulation follows by setting $\mathbf{w}_m=\mathbf{0}$. Blood was modeled with $\rho=1.06~\mathrm{g\,cm^{-3}}$ and $\mu=0.04~\mathrm{g\,cm^{-1}\,s^{-1}}$.  For a moving no-slip wall $\Gamma_w(t)$, the fluid velocity equals the prescribed wall velocity,
\begin{equation}
    \mathbf{u}=\mathbf{u}_w=\frac{\partial \mathbf{x}_w}{\partial t}
    \qquad \text{on }\Gamma_w(t).
    \label{eq:moving_no_slip}
\end{equation}
The prescribed wall displacement was imposed as a Dirichlet condition in the \texttt{svMultiPhysics} mesh-motion solver ~\cite{codoni2026svmultiphysicsfiniteelementbasedsolver} and extended to the volume mesh by solving the linear-elastostatic equations. The resulting mesh coordinates and velocities define the ALE configuration used in Equations~\ref{eq:ale_momentum}--\ref{eq:ale_continuity}. The geometry-specific inflow and outlet boundary conditions used to construct each dataset are given with the corresponding experiments described in Section \ref{sec:experiments}. Full numerical and implementation details are provided by Vedula \emph{et al.} and Dave \emph{et al.}~\cite{vedula_method_2017,codoni2026svmultiphysicsfiniteelementbasedsolver}.

\subsection{CardioFlowGen framework}

\begin{figure}[!t]
    \centering
    \includegraphics[width=\textwidth]{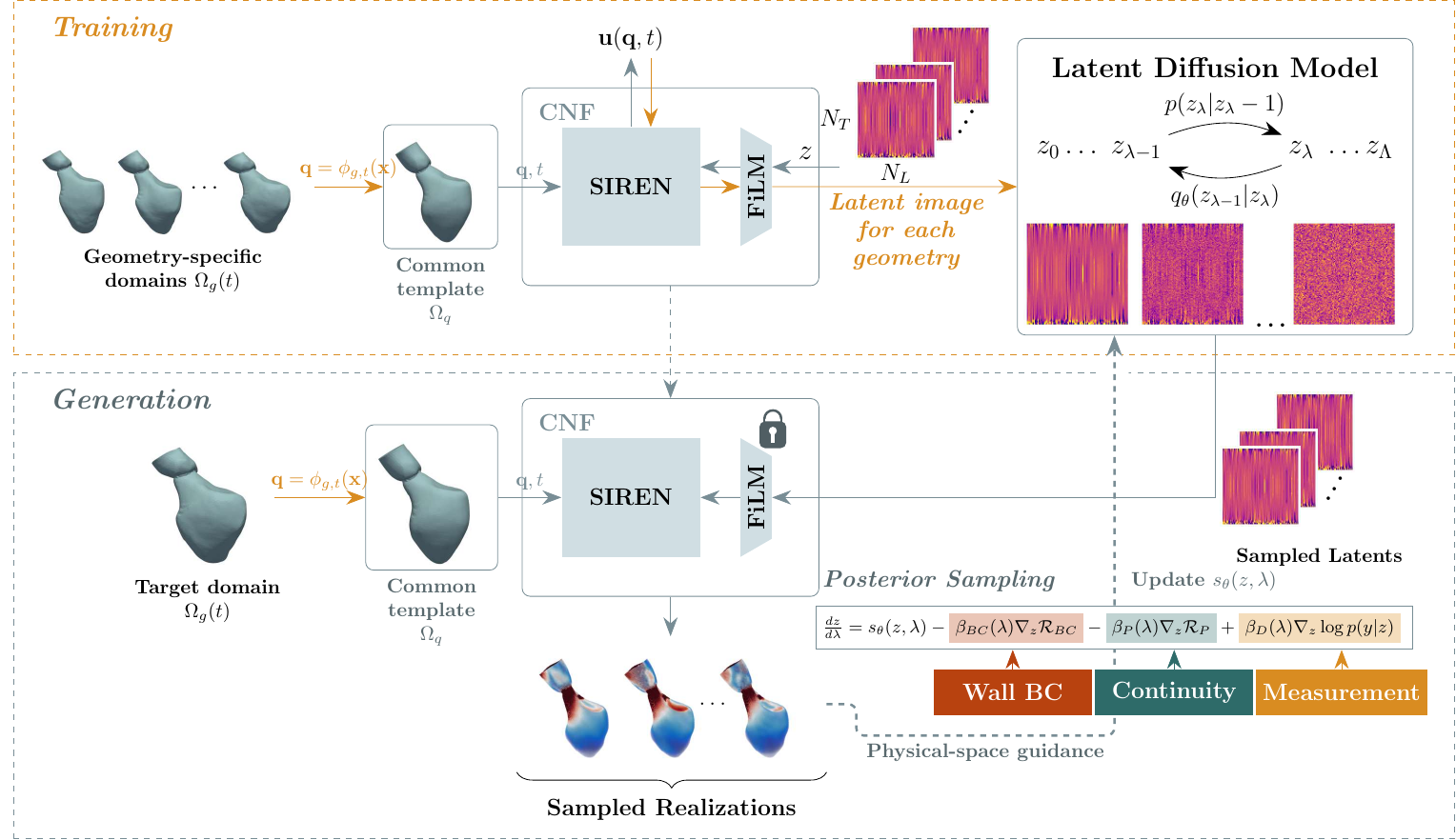}
    \caption{Overview of CardioFlowGen and its methodological contributions. (1) Geometry-specific CFD trajectories are mapped to a common template, on which the CNF and latent diffusion prior are trained. (2) At inference, a specified anatomy and its motion are reintroduced through the coordinate map, and measurement and physics residuals guide reverse diffusion through the frozen decoder, producing an ensemble of full-field flow reconstructions on the moving anatomy.}
    \label{fig:model_diagram}
\end{figure}

CardioFlowGen is a probabilistic, physics-informed framework for reconstructing flow across various deforming anatomies. As illustrated in Figure~\ref{fig:model_diagram}, geometry-specific CFD flow fields are first mapped onto a common template, enabling a conditional neural field to learn a compact latent representation of the high-dimensional flow field in a shared coordinate space. A latent diffusion model is then trained on the temporal evolution of these latent codes to capture the prior distribution of plausible flow patterns across the training set. At inference, flow fields for specific anatomies are predicted by sampling from the learned latent diffusion prior and decoding the latent samples through the frozen CNF decoder. Consistency with anatomy, motion, and physics is enforced through guidance during the reverse diffusion process. This approach enables reconstruction in complex moving anatomies, integrates measurements, and represents uncertainty when the available information is incomplete.

\subsubsection{Common template representation}
\label{sec:common_template}

Let $\Omega_g(t)$ be the physical domain for geometry $g$, and let $\Omega_q$ be a common template domain with coordinate $\mathbf{q}$. We define an invertible, geometry- and time-dependent correspondence
\begin{equation}
    \mathbf{q}=\phi_{g,t}(\mathbf{x}),
    \qquad
    \mathbf{x}=\psi_{g,t}(\mathbf{q})=\phi_{g,t}^{-1}(\mathbf{q}).
    \label{eq:template_map}
\end{equation}
CardioFlowGen requires the correspondence in Equation~\ref{eq:template_map} to be invertible and differentiable at the evaluation points, but does not prescribe how the correspondence must be constructed. For simple idealized anatomies, $\phi_{g,t}$ can be an analytic invertible transformation. For more complex anatomies, the correspondence can instead be learned using a neural ordinary differential equation (neural ODE). Specifically, let $s\in[0,1]$ denote an auxiliary integration coordinate that parameterizes the continuous mapping from the template space ($s=0$) to the anatomy-specific physical space ($s=1$), and let $\mathbf{z}^{\mathrm{shape}}_g$ denote the shape code for anatomy $g$. The deformation of a template point $\mathbf{q}$ along this mapping is governed by

\begin{equation}
    \frac{\mathrm{d}\mathbf{h}_g(s)}{\mathrm{d}s}
    =
    \mathbf{v}_{\eta}\left(
        \mathbf{h}_g(s),s;
        \mathbf{z}^{\mathrm{shape}}_g
    \right),
    \qquad
    \mathbf{h}_g(0)=\mathbf{q},
    \label{eq:geometry_node}
\end{equation}
where $\mathbf{v}_{\eta}$ is the learned deformation velocity field. Denoting the associated ODE flow by
$\Phi_{\eta,g}^{s_0\rightarrow s_1}$, the initial template-to-physical and physical-to-template maps are
\begin{equation}
    \psi_{g,0}(\mathbf{q})
    =
    \Phi_{\eta,g}^{0\rightarrow1}(\mathbf{q}),
    \qquad
    \phi_{g,0}(\mathbf{x})
    =
    \Phi_{\eta,g}^{1\rightarrow0}(\mathbf{x})
    =
    \psi_{g,0}^{-1}(\mathbf{x}).
    \label{eq:geometry_node_maps}
\end{equation}
Thus, the template is mapped to the geometry-specific anatomy by forward integration of Equation~\ref{eq:geometry_node}, while the inverse correspondence is obtained by integrating the same neural ODE backward.

For a moving domain, the initial anatomical correspondence is extended over physical time by a motion map
\begin{equation}
    \mathcal{M}_{g,t}:
    \Omega_g(0)\rightarrow\Omega_g(t),
    \qquad
    \mathbf{x}(t)=\mathcal{M}_{g,t}\paren*{\mathbf{x}(0)}.
    \label{eq:physical_motion_map}
\end{equation}
The resulting time-dependent template correspondence is
\begin{equation}
    \psi_{g,t}
    =
    \mathcal{M}_{g,t}\circ\psi_{g,0},
    \qquad
    \phi_{g,t}
    =
    \phi_{g,0}\circ\mathcal{M}_{g,t}^{-1}.
    \label{eq:time_dependent_template_map}
\end{equation}
In the present experiments, the displacement field from the CFD mesh-motion solver provides a convenient realization of $\mathcal{M}_{g,t}$. If $\mathbf{d}_{g,t}(\mathbf{x}_0)$ denotes the displacement from the reference configuration, then
\begin{equation}
    \mathcal{M}_{g,t}(\mathbf{x}_0)
    =
    \mathbf{x}_0+\mathbf{d}_{g,t}(\mathbf{x}_0).
    \label{eq:ale_motion_map}
\end{equation}

\subsubsection{Conditional neural field autodecoder}

We use a SIREN-based autodecoder ~\cite{du_conditional_2024} to represent the flow fields on the common template. The autodecoder learns a function that outputs a continuous 3D flow field given a latent code for each time snapshot. Specifically, it predicts velocity at query points in the template domain, thereby learning a continuous neural field (CNF) representation of the flow. For each time snapshot, the CNF represents the normalized field
$\widetilde{\mathbf{y}}=(\widetilde{u},\widetilde{v},\widetilde{w})$ as a continuous function:
\begin{equation}
	\widehat{\widetilde{\mathbf{y}}}_{g,t}(\widetilde{\mathbf{q}})
	=\mathcal{E}_{\Theta}\paren*{\widetilde{\mathbf{q}},\mathbf{z}_{g,t}},
	\label{eq:cnf_decoder}
\end{equation}
where $\widehat{\widetilde{\mathbf{y}}}_{g,t}$ denotes the reconstructed normalized velocity field for time snapshot $t$ of geometry $g$, $\mathbf{z}_{g,t}\in\mathbb{R}^{L_z}$ is a trainable latent code of dimension $L_z$ unique to that snapshot, and $\Theta$ denotes the trainable decoder parameters. The decoder is a sinusoidal representation network (SIREN) \cite{sitzmann_implicit_2020} with additive, feature-wise latent modulation ~\cite{perez_film_2018}. In layer notation:
\begin{align}
	\mathbf{h}_0 &= \widetilde{\mathbf{q}},\\
	\mathbf{h}_{\ell+1}
	&=\sin\left[
	\omega_0\paren*{
	\mathbf{W}_{\ell}\mathbf{h}_{\ell}
	+\mathbf{b}_{\ell}
	+\mathbf{A}_{\ell}\mathbf{z}_{g,t}}
	\right],
	\qquad \ell=0,\ldots,L_h-1,\\
	\mathcal{E}_{\Theta}\paren*{\widetilde{\mathbf{q}},\mathbf{z}_{g,t}}
	&=\mathbf{W}_{o}\mathbf{h}_{L_h}+\mathbf{b}_{o},
	\label{eq:cnf_layers}
\end{align}
where tildes denote min--max normalization to $[-1,1]$, $L_h$ is the number of hidden layers, $\omega_0$ is the SIREN frequency-scaling hyperparameter that introduces an inductive bias toward particular spatial frequency ranges by scaling the sinusoidal activations, and $\mathbf{A}_{\ell}\mathbf{z}_{g,t}$ is the learned feature-wise linear modulation \cite{perez_film_2018}. Since the decoder accepts arbitrary coordinates, it can be evaluated at CFD nodes, sensor points, wall points, or the vertices of selected elements within the flow domain.

The decoder parameters and all training-snapshot latent codes are optimized jointly using mean-squared reconstruction error,
\begin{equation}
    \paren*{\Theta^*,\{\mathbf{z}_{g,t}^*\}}
    =\arg\min_{\Theta,\{\mathbf{z}_{g,t}\}}
    \frac{1}{N_sN_m}
    \sum_{g,t}\sum_{j=1}^{N_m}
    \left\lVert
    \widetilde{\mathbf{y}}_{g,t,j}
    -\mathcal{E}_{\Theta}
    \paren*{\widetilde{\mathbf{q}}_{g,t,j},\mathbf{z}_{g,t}}
    \right\rVert_2^2,
    \label{eq:cnf_objective}
\end{equation}
where $N_s$ is the number of training snapshots, $N_m$ is the number of sampled spatial points per snapshot, and $j$ indexes the sampled spatial points. The corresponding prediction in physical coordinates and physical velocity units is
\begin{equation}
    \widehat{\mathbf{u}}_g\paren*{\mathbf{x},t}
    :=
    \operatorname{denorm}_{\mathbf{y}}
    \left[
    \widehat{\widetilde{\mathbf{y}}}_{g,t}
    \paren*{\widetilde{\phi_{g,t}(\mathbf{x})}}
    \right],
    \qquad \mathbf{x}\in\Omega_g(t),
    \label{eq:decoded_physical_velocity}
\end{equation}
where $\operatorname{denorm}_{\mathbf{y}}$ reverses the velocity normalization and the tilde over $\phi_{g,t}(\mathbf{x})$ denotes normalization of the mapped template coordinate. Thus, $\widehat{\widetilde{\mathbf{y}}}_{g,t}$ and $\widehat{\mathbf{u}}_g$ denote the normalized-template and physical-domain representations, respectively, of the same CNF prediction.

\subsubsection{Latent diffusion prior}

After CNF training, the codes for one geometry are ordered in time to form a latent trajectory
\begin{equation}
    \mathbf{Z}_{g}=
    \begin{bmatrix}
    \mathbf{z}_{g,1}^{\mathsf T}\\[-2pt]
    \vdots\\[-2pt]
    \mathbf{z}_{g,N_t}^{\mathsf T}
    \end{bmatrix}
    \in\mathbb{R}^{N_t\times L_z}.
    \label{eq:latent_image}
\end{equation}
Thus, a trajectory during a complete cardiac is represented as a one-channel image whose axes are physical time and latent feature. We then train a denoising diffusion probabilistic model \cite{ho_denoising_2020,du_conditional_2024} on these latent images. As a generative model, the diffusion model learns the distribution of latent trajectories in the training data, allowing new latents to be generated by transforming samples from a simple Gaussian distribution toward the learned latent data distribution.

For diffusion step $\lambda\in\{1,\ldots,N_\lambda\}$, where $\lambda$ indexes the discrete steps of the forward noising process and $N_\lambda$ is the total number of diffusion steps, Gaussian noise is progressively added to the clean latent representation $\mathbf{Z}_0$. At each step, the latent state $\mathbf{Z}_{\lambda}$ can be sampled directly from $\mathbf{Z}_0$ as
\begin{align}
    q\paren*{\mathbf{Z}_{\lambda}\mid\mathbf{Z}_0}
    &=\mathcal{N}\paren*{
    \sqrt{\overline{\alpha}_{\lambda}}\mathbf{Z}_0,
    \paren*{1-\overline{\alpha}_{\lambda}}\mathbf{I}},\\
    \mathbf{Z}_{\lambda}
    &=\sqrt{\overline{\alpha}_{\lambda}}\mathbf{Z}_0
    +\sqrt{1-\overline{\alpha}_{\lambda}}\boldsymbol{\epsilon},
    \qquad \boldsymbol{\epsilon}\sim\mathcal{N}(\mathbf{0},\mathbf{I}),
    \label{eq:forward_diffusion}
\end{align}
where $\overline{\alpha}_{\lambda}=\prod_{k=1}^{\lambda}(1-\beta_k)$ and $\beta_k$ is the prescribed noise variance at diffusion step $k$. As $\lambda$ increases, the contribution from the original latent representation decreases while the contribution from Gaussian noise increases, such that the latent state approaches a standard Gaussian distribution after sufficiently many diffusion steps.

To learn the reverse denoising process, a U-Net $\boldsymbol{\epsilon}_{\theta}(\mathbf{Z}_{\lambda},\lambda)$ is trained to estimate the noise component added to $\mathbf{Z}_0$ at an arbitrary diffusion step $\lambda$. During training, a clean latent sample $\mathbf{Z}_0$, a diffusion step $\lambda$, and a Gaussian noise realization $\boldsymbol{\epsilon}$ are sampled, and $\mathbf{Z}_{\lambda}$ is constructed using Eq.~\ref{eq:forward_diffusion}. The U-Net then predicts the added noise by minimizing
\begin{equation}
    \mathcal{L}_{\mathrm{LDM}}
    =\mathbb{E}_{\mathbf{Z}_0,\lambda,\boldsymbol{\epsilon}}
    \left[
    \left\lVert
    \boldsymbol{\epsilon}
    -\boldsymbol{\epsilon}_{\theta}(\mathbf{Z}_{\lambda},\lambda)
    \right\rVert_2^2
    \right].
    \label{eq:diffusion_objective}
\end{equation}
By learning to recover the injected noise across all diffusion steps, the network learns the direction in latent space that points from low-probability noisy samples toward regions of higher probability informed by the training-data distribution.

\subsubsection{Anatomy- and motion-aware inference with data and physics guidance}

After training, we freeze both the CNF decoder and the latent diffusion model. Flow fields are generated by sampling latents from the learned prior distribution and decoding them with the CNF to produce full-field reconstructions. The common-template representation ensures that the generative prior is independent of the target anatomy, allowing the model to focus on representing flow within the template domain. During inference, the target anatomy and wall motion are incorporated as physical constraints through differentiable guidance applied in the moving physical domain. At each reverse-diffusion step, gradients of measurement, continuity and boundary-condition residuals evaluated on the generated flow field are used to guide the latent trajectory. 

\paragraph{Velocity measurement guidance}
For velocity measurements at sensor locations within the domain, let $\mathcal{H}_d$ denote the operator that decodes the latent trajectory at the measurement locations and selects the observed velocity components. The point-velocity residual is
\begin{equation}
    \mathcal{R}_d
    =\sum_{c\in\{u,v,w\}}
    \left\lVert
    \mathcal{H}_{d,c}\paren*{\widehat{\mathbf{Z}}_0}
    -\mathbf{u}_{d,c}^{\mathrm{obs}}
    \right\rVert_2.
    \label{eq:data_residual}
\end{equation}

In cardiovascular applications, only the velocity component along the ultrasound beam may be available from Doppler measurements. In this case, the decoded velocity prediction is projected onto the local Doppler beam direction $\widehat{\mathbf{d}}_m$,
\begin{align}
    \widehat{v}_{D,m}(t)
    &=\widehat{\mathbf{d}}_m^{\mathsf T}
    \widehat{\mathbf{u}}_g\paren*{\mathbf{x}_m,t},\\
    \mathcal{R}_D
    &=\frac{1}{\sqrt{N_D}}
    \left\lVert
    \widehat{\mathbf{v}}_D-\mathbf{v}_D^{\mathrm{obs}}
    \right\rVert_2,
    \label{eq:doppler_residual}
\end{align}
where $N_D$ is the total number of beam-point and time observations. 

\paragraph{Physics-based guidance}
For physics-based constraints, we evaluate the continuity residual
\begin{equation}
    \mathcal{R}_c
    =\left[
    \frac{1}{N_c}
    \sum_{(e,t)\in\mathcal{C}}
    \paren*{
    \nabla_{\mathbf{x}}\cdot
    \widehat{\mathbf{u}}_g\paren*{\mathbf{x}_e(t),t}}^2
    \right]^{1/2},
    \label{eq:continuity_guidance}
\end{equation}
where $\mathcal{C}$ contains randomly selected interior mesh element and time pairs. Only a subset of mesh elements is randomly selected from the full mesh at each diffusion step to control memory usage and computational cost.$\mathbf{x}_e(t)$ denotes the physical centroid of mesh element $e$ at time $t$, and $N_c$ is the number of evaluated mesh element and time pairs. Only mass conservation is imposed in the present work; the momentum residual in Equation~\ref{eq:ale_momentum} is not used for guidance.

The moving-wall residual additionally enforces the no-slip boundary condition,
\begin{equation}
    \mathcal{R}_b
    =\left[
    \frac{1}{N_b}
    \sum_{(j,t)\in\mathcal{B}}
    \left\lVert
    \widehat{\mathbf{u}}_g\paren*{\mathbf{x}_{w,j}(t),t}
    -\mathbf{u}_{w,j}(t)
    \right\rVert_2^2
    \right]^{1/2},
    \label{eq:wall_residual}
\end{equation}
where $\mathcal{B}$ denotes the sampled wall-point and time pairs and $N_b$ is the number of such evaluations. The prescribed wall velocity is computed from the wall displacement history using the first-order difference
\begin{equation}
    \mathbf{u}_{w,j}(t_n)
    \approx
    \frac{\mathbf{d}_{w,j}(t_{n+1})-\mathbf{d}_{w,j}(t_n)}
    {t_{n+1}-t_n}.
    \label{eq:wall_velocity_difference}
\end{equation}

\paragraph{Guided reverse diffusion in the physical domain}
The residuals are combined into the guidance objective
\begin{equation}
    \mathcal{J}_{\lambda}
    =
    a_d(\lambda)\mathcal{R}_d
    +
    a_D(\lambda)\mathcal{R}_D
    +
    a_c(\lambda)\mathcal{R}_c
    +
    a_b(\lambda)\mathcal{R}_b,
    \label{eq:guidance_objective}
\end{equation}
where the nonnegative weights $a_d$, $a_D$, $a_c$, and $a_b$ control the strength of the corresponding guidance terms. At each reverse-diffusion step, the unconditional model first produces a prior proposal $\mathbf{Z}_{\lambda-1}^{\mathrm{prior}}$. This proposal is then corrected using the gradient of the guidance objective,
\begin{equation}
    \mathbf{Z}_{\lambda-1}
    =
    \mathbf{Z}_{\lambda-1}^{\mathrm{prior}}
    -
    \nabla_{\mathbf{Z}_{\lambda}}
    \mathcal{J}_{\lambda}.
    \label{eq:guided_reverse_update}
\end{equation}
Repeating this correction throughout reverse diffusion steers the generated samples toward agreement with the target measurements and physical constraints while retaining plausibility under the learned flow prior.

Two considerations are important when evaluating the residuals at each reverse step. First, the current noisy latent state $\mathbf{Z}_\lambda$ must be converted into a flow field. Because $\mathbf{Z}_\lambda$ is a noisy state and generally lies outside the distribution of noise-free latent codes on which the CNF decoder was trained, we use the denoising network to estimate the corresponding clean latent trajectory from the current noisy state,
\begin{equation}
    \widehat{\mathbf{Z}}_0
    =
    \frac{
        \mathbf{Z}_{\lambda}
        -
        \sqrt{1-\overline{\alpha}_{\lambda}}\,
        \boldsymbol{\epsilon}_{\theta}
        \left(\mathbf{Z}_{\lambda},\lambda\right)
    }{
        \sqrt{\overline{\alpha}_{\lambda}}
    }.
    \label{eq:clean_latent_estimate}
\end{equation}

Second, the measurement and physics residuals are defined at physical locations in the target domain, whereas the CNF is queried in the common template domain. We therefore map each physical coordinate $\mathbf{x}$ to its corresponding template coordinate using
\begin{equation}
    \mathbf{q}
    =\phi_{g,t}(\mathbf{x})
    =\psi_{g,t}^{-1}(\mathbf{x}).
\end{equation}
The estimated clean latent trajectory $\widehat{\mathbf{Z}}_0$ is then decoded by the frozen CNF at these template coordinates, and the predicted normalized velocity is transformed back to physical units before the residuals are evaluated.

Because the physics residuals are defined in the moving physical domain, spatial derivatives must also be expressed with respect to the physical coordinate $\mathbf{x}$ rather than the template coordinate $\mathbf{q}$. For the map $\mathbf{x}=\psi_{g,t}(\mathbf{q})$, we define
\begin{equation}
    \mathbf{J}(\mathbf{q},t)
    =\frac{\partial\mathbf{x}}{\partial\mathbf{q}}.
\end{equation}
The physical velocity gradient is then obtained from the CNF gradient through the chain rule,
\begin{equation}
    \nabla_{\mathbf{x}}\widehat{\mathbf{u}}
    =\nabla_{\mathbf{q}}\widehat{\mathbf{u}}\,
    \mathbf{J}^{-1},
    \qquad
    \nabla_{\mathbf{x}}\cdot\widehat{\mathbf{u}}
    =\Tr\paren*{
    \nabla_{\mathbf{q}}\widehat{\mathbf{u}}\,
    \mathbf{J}^{-1}}.
    \label{eq:template_chain_rule}
\end{equation}
The gradients of the measurement and physics residuals are then propagated through the coordinate transformation, the frozen CNF decoder, and the clean-latent estimate back to the current diffusion state $\mathbf{Z}_\lambda$. The overall inference pathway can therefore be summarized as
\begin{equation}
    \mathbf{Z}_{\lambda}
    \rightarrow
    \widehat{\mathbf{Z}}_0
    \xrightarrow{\;\mathcal{E}_{\Theta^*}\;}
    \widehat{\widetilde{\mathbf{y}}}_{g,t}\paren*{\widetilde{\mathbf{q}}}
    \xrightarrow{\;\operatorname{denorm}_{\mathbf{y}},\,\phi_{g,t},\,\mathbf{J}^{-1},\,\mathbf{u}_w\;}
    \{\mathcal{R}_d,\mathcal{R}_D,\mathcal{R}_c,\mathcal{R}_b\}
    \xrightarrow{\;\nabla_{\mathbf{Z}_\lambda}\;}
    \mathbf{Z}_{\lambda-1}.
    \label{eq:CardioFlowGen_inference_pipeline}
\end{equation}

\section{Experiments and Results}
\label{sec:experiments}

We design three evaluation scenarios of increasing complexity to assess the proposed method. Namely, we evaluate flow prediction in stationary domains, deforming domains, and complex moving domains, such as heart chambers.

\subsection{Flow through stationary conduits with geometric variations}

We first train our model using a dataset of flow through stationary conduits with varying degrees of localized contraction or expansion. These geometries are also analogous to idealized blood vessels with stenoses or aneurysms. This experiment evaluates the framework’s ability to generate flow fields in simple but geometrically different stationary domains, conditioned on sparse sensor measurements and physical constraints.

\subsubsection{Experimental setup}

\paragraph{Mesh generation and CFD simulations}

\begin{figure}
    \centering
	\begin{subfigure}[b]{0.45\textwidth}
        \centering
        \includegraphics[width=\textwidth]{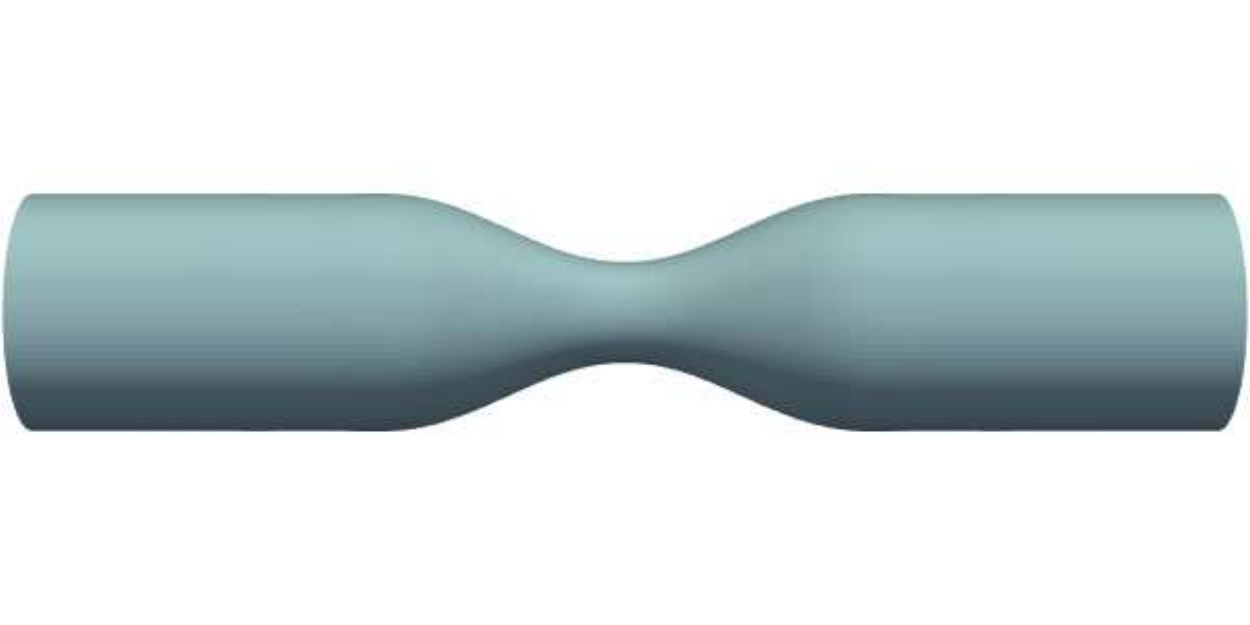}
    \end{subfigure}
    \hfill
    \begin{subfigure}[b]{0.45\textwidth}
        \centering
        \includegraphics[width=\textwidth]{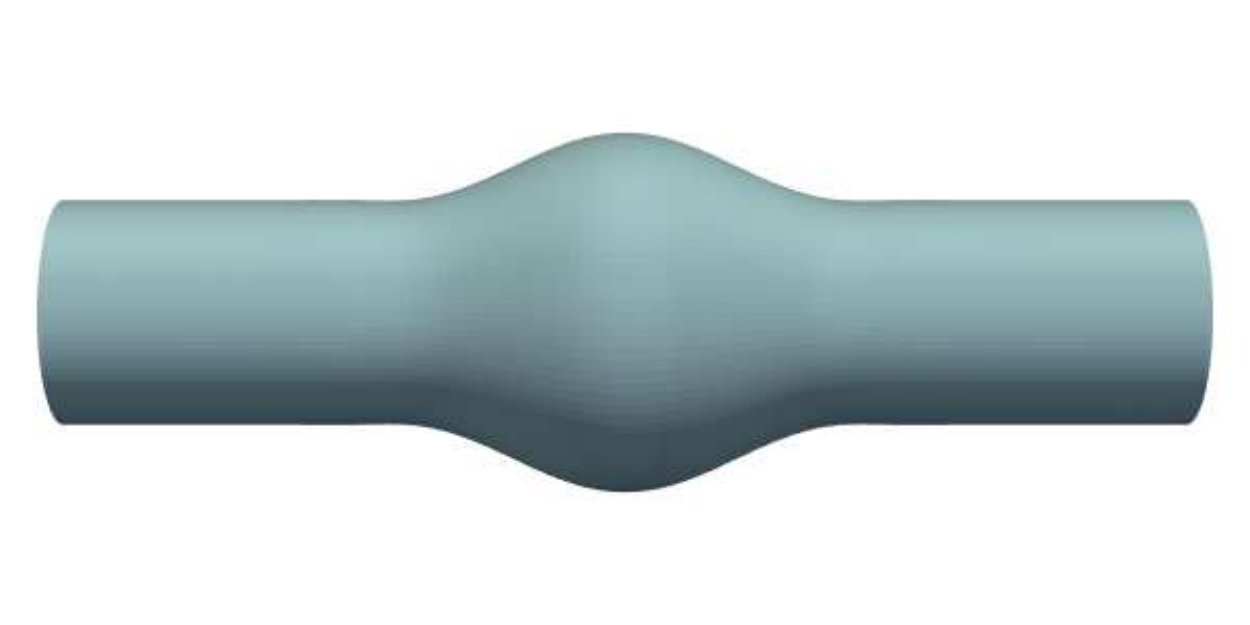}
    \end{subfigure}
    \begin{subfigure}[b]{0.45\textwidth}
        \centering
        \includegraphics[width=\textwidth]{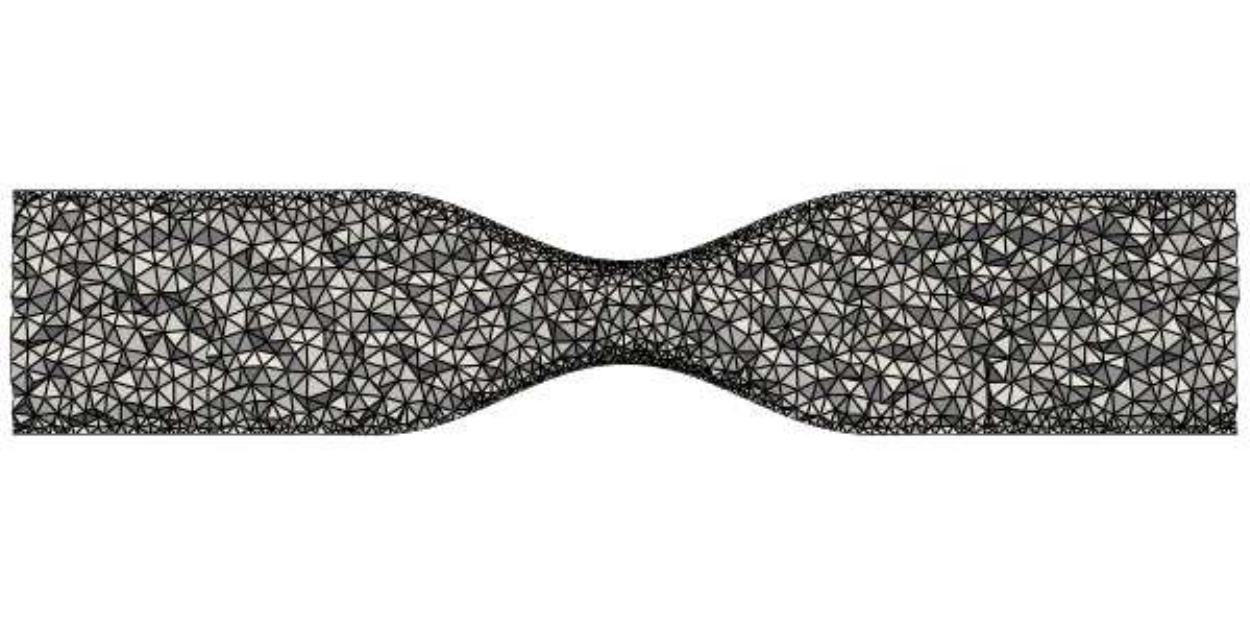}
        \caption{Stenosis.}
    \end{subfigure}
    \hfill
    \begin{subfigure}[b]{0.45\textwidth}
        \centering
        \includegraphics[width=\textwidth]{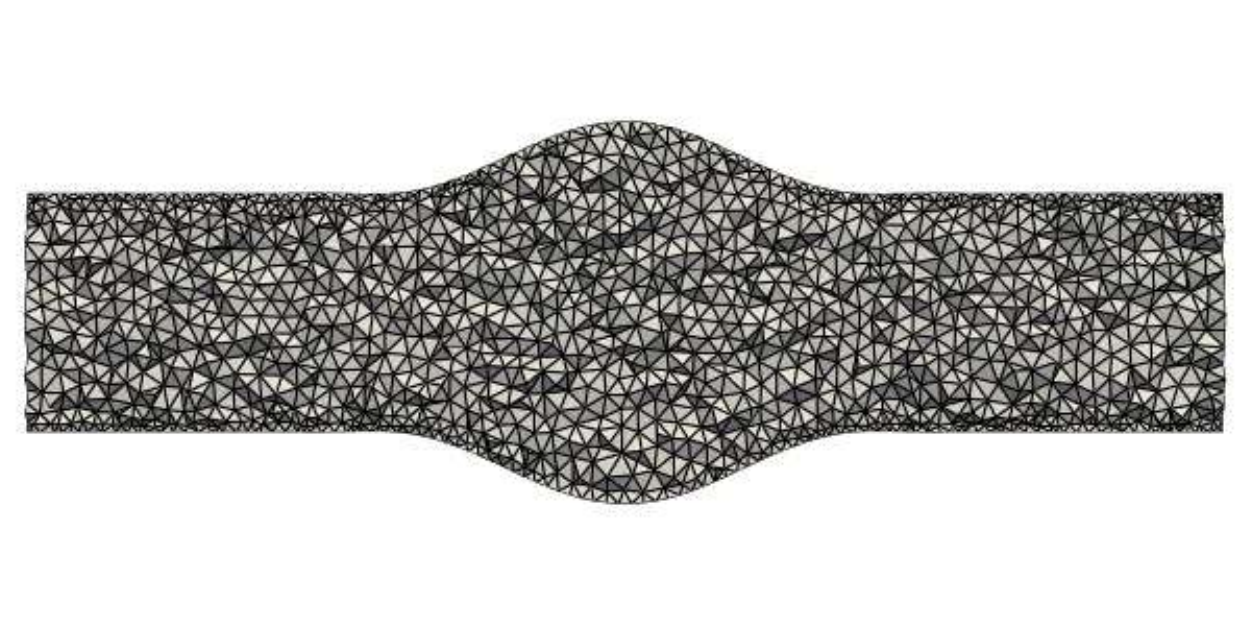}
        \caption{Aneurysm.}
    \end{subfigure}
    \caption{3D geometries and cross-sectional views of the meshes for the idealized conduits.}
    \label{fig:stationary_vessel_mesh}

	\end{figure}

	We define $x$ as the axial direction, $y$ as pointing into the page, and $z$ as the transverse direction, following a right-handed coordinate system.
	As illustrated in Figure \ref{fig:stationary_vessel_mesh}, all vessels have inlet and outlet radii of $R=1$ cm, with a variable cosine-shaped bump located at $x_p=0$.
	The amplitude of the cosine bump determines the severity of the resulting constriction (stenosis) or dilation (aneurysm) at this location.
	The radius as a function of axial position $x$ is defined as:
	\begin{align}
		r_p(x) =
		\begin{cases}
			R - \frac{h}{2}\paren*{1 + \cos\paren*{\pi \frac{x_p}{w}}} & \abs{x_p}\leq w, \\
			R & \abs{x_p}>w,
		\end{cases}
		\label{eq:r_vessel}
	\end{align}
	where $h$ is the height of the bump and $w$ is the width of the bump.

	Using \texttt{TetGen}~\cite{si_tetgen_2015}, we generate meshes for $50$ geometries with $h$ linearly spaced between $-0.6$ and $0.6$.
	The meshes contain approximately $30,000$ to $40,000$ points and $140,000$ to $180,000$ cells each.
	Example meshes are shown in Figure \ref{fig:stationary_vessel_mesh}.

	For the simulations, we apply time-periodic inflow boundary conditions.
	Specifically, the time-varying inflow rate is defined as:
	\begin{align}
		Q_{in}=\frac{\cos\paren*{2\pi t}-1}{2},
		\label{eq:inflow_rate}
	\end{align}
	which is used to create a parabolic velocity profile at the inlet. The outlet boundary condition employs a three-element Windkessel model, with proximal resistance $R_p=121,\mathrm{dyn\cdot s/cm^5}$, capacitance $C=1.5\times10^{-5},\mathrm{cm^5/dyn}$, and distal resistance $R_d=1212,\mathrm{dyn\cdot s/cm^5}$. No-slip boundary condition is applied at the walls. With this setup, we generate a dataset of $50$ flow cases, each with $256$ timesteps (corresponding to a total physical time of $1$ second per simulation).

	\paragraph{Mapping to the common template}
	\label{sec:vessel_morphing}
	
    For the idealized vessel geometries, we construct the correspondence analytically by mapping each vessel to a straight cylinder of unit radius. Let $r_g(x)$ denote the local vessel radius at axial position $x$ for geometry $g$. The physical-to-template mapping and its inverse are defined as
    \begin{equation}
    \mathbf{q} = \phi_g(\mathbf{x}) =
    \begin{bmatrix}
    x \ y/r_g(x) \ z/r_g(x)
    \end{bmatrix},
    \qquad
    \mathbf{x} = \psi_g(\mathbf{q}) =
    \begin{bmatrix}
    q_x \ r_g(q_x)q_y \ r_g(q_x)q_z
    \end{bmatrix}.
    \label{eq:morph_mapping}
    \end{equation}
    where $\mathbf{x}=(x,y,z)^\top$ and $\mathbf{q}=(q_x,q_y,q_z)^\top$ denote the physical and template coordinates, respectively. 

\paragraph{Training details.} 40 out of the 50 vessel geometries was split into a training set and the rest into a held-out test set. Each simulation was interpolated to 128 time snapshots. We randomly sample $5000$ points from each mesh when training the CNF. The CNF used 128-dimensional latent codes per time snapshot and 15 hidden SIREN layers with 128 neurons per layer. Coordinates and output fields were normalized to $[-1,1]$ using extrema computed from the training set. The CNF and latent codes were optimized jointly with Adam using learning rates of $10^{-4}$ and $10^{-5}$, respectively, a batch size of 128, and 10,000 training epochs.

For latent diffusion training, an internal validation split was formed from the 40 CNF-training geometries by selecting four geometries stratified by vessel bump height, with the remaining geometries used for diffusion training. The diffusion model used a 2D U-Net with an input and output size of $128\times128$, corresponding to the latent dimensions, a base channel width of 128, two residual blocks per level, four attention heads, attention at resolutions 32, 16, and 8, and the default channel multipliers associated with the image size. The diffusion process used 1000 steps with a cosine noise schedule. The U-Net was trained with AdamW at a learning rate of $5\times10^{-5}$ for 210,000 optimization steps, with an exponential moving average of the model weights using a decay of 0.9999.

\paragraph{Experiments and comparisons}

We evaluated the framework on conditional generation of time-varying flow fields from sparse measurements for the 10 held-out test cases. Three conditioning settings were considered. In the first, sufficient measurements are provided to constrain the reconstructed flow field. Three sensors are randomly sampled at locations upstream of, within, and downstream of the localized contraction or expansion. In the second setting, measurements are available only at the conduit inlet, with no observations near the localized contraction or expansion. In this case, the sparse measurements alone are insufficient to determine the downstream flow field. Additional physical information is therefore required to constrain the reconstruction. We thus consider a third setting in which the generation is conditioned on the same inlet sensor data while additionally enforcing the continuity equation for incompressible flow. For all experiments, sensor measurements are obtained by randomly sampling point velocities from the corresponding CFD simulations. Using this test case, we also compared the proposed template-coordinate CNF with a baseline CNF operating directly in physical coordinates. Both models used identical CNF and LDM architectures, training data splits, and optimization settings to isolate the effect of coordinate representation.

\subsubsection{Results}

\begin{figure}[p]
	\centering
	\begin{subfigure}[t]{0.9\linewidth}
		\centering
		\begin{tikzpicture}
			\node[anchor=south west,inner sep=0pt] (wholeOur) at (0,0)
				{\includegraphics[width=\linewidth]{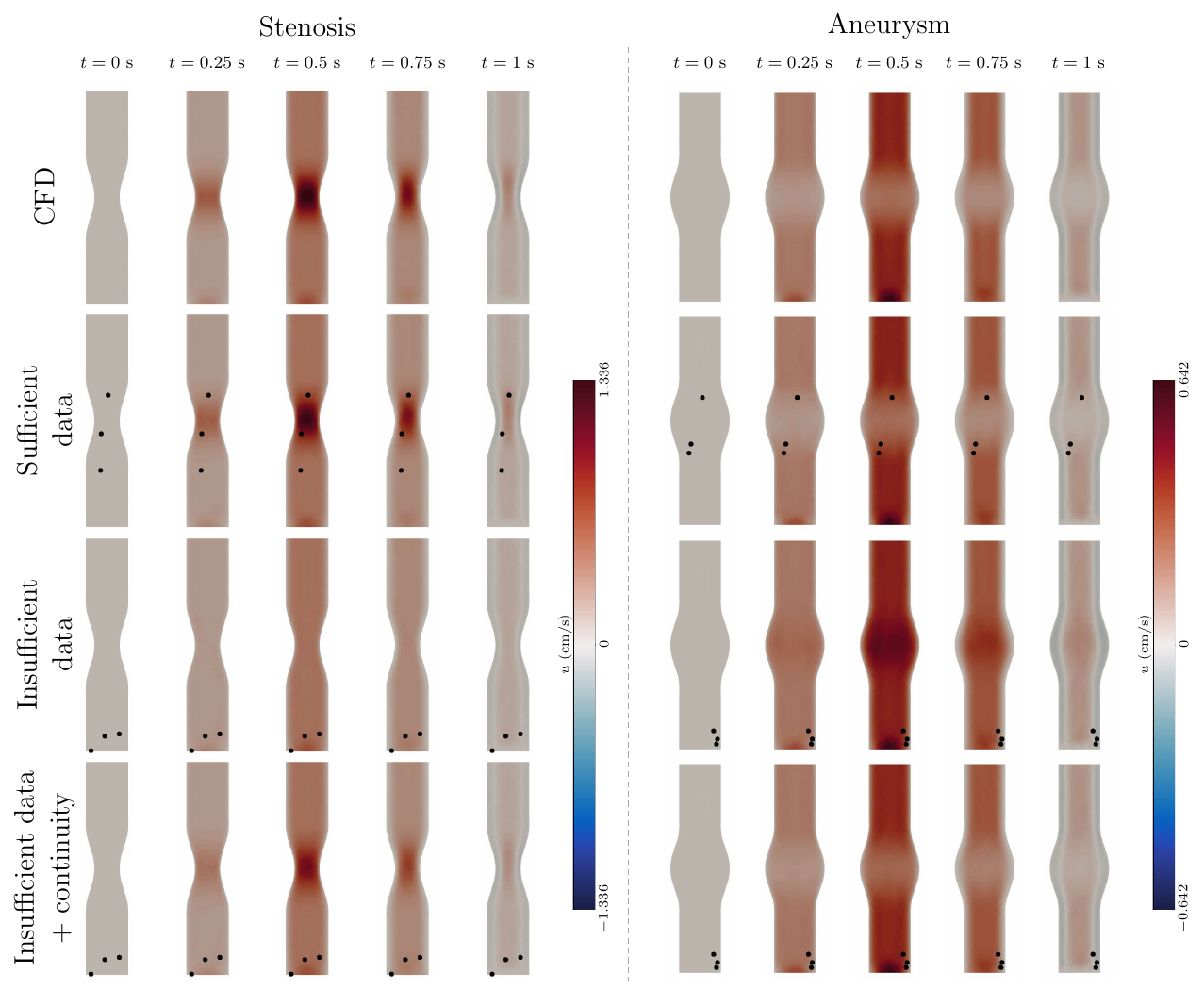}};
			\coordinate (wholeOurTop) at ($(wholeOur.north west)!0.30!(wholeOur.south west)$);
			\coordinate (wholeOurBottom) at ($(wholeOur.north west)!0.98!(wholeOur.south west)$);
			\draw[overlay,line width=0.5pt]
				(wholeOurTop) -- ($(wholeOurTop)+(-0.12,0)$)
				-- ($(wholeOurBottom)+(-0.12,0)$) -- (wholeOurBottom);
			\node[overlay,font=\small\bfseries,rotate=90] at
				($(wholeOurTop)!0.5!(wholeOurBottom)+(-0.40,0)$) {Our approach};
		\end{tikzpicture}
		\phantomsubcaption\label{fig:stationary_vessel_data}
	\end{subfigure}
	\vspace{-1.25em}

	\begin{subfigure}[t]{0.9\linewidth}
		\centering
		\begin{tikzpicture}
			\node[anchor=south west,inner sep=0pt] (wholeBase) at (0,0)
				{\includegraphics[width=\linewidth,trim=0 0 0 165,clip]{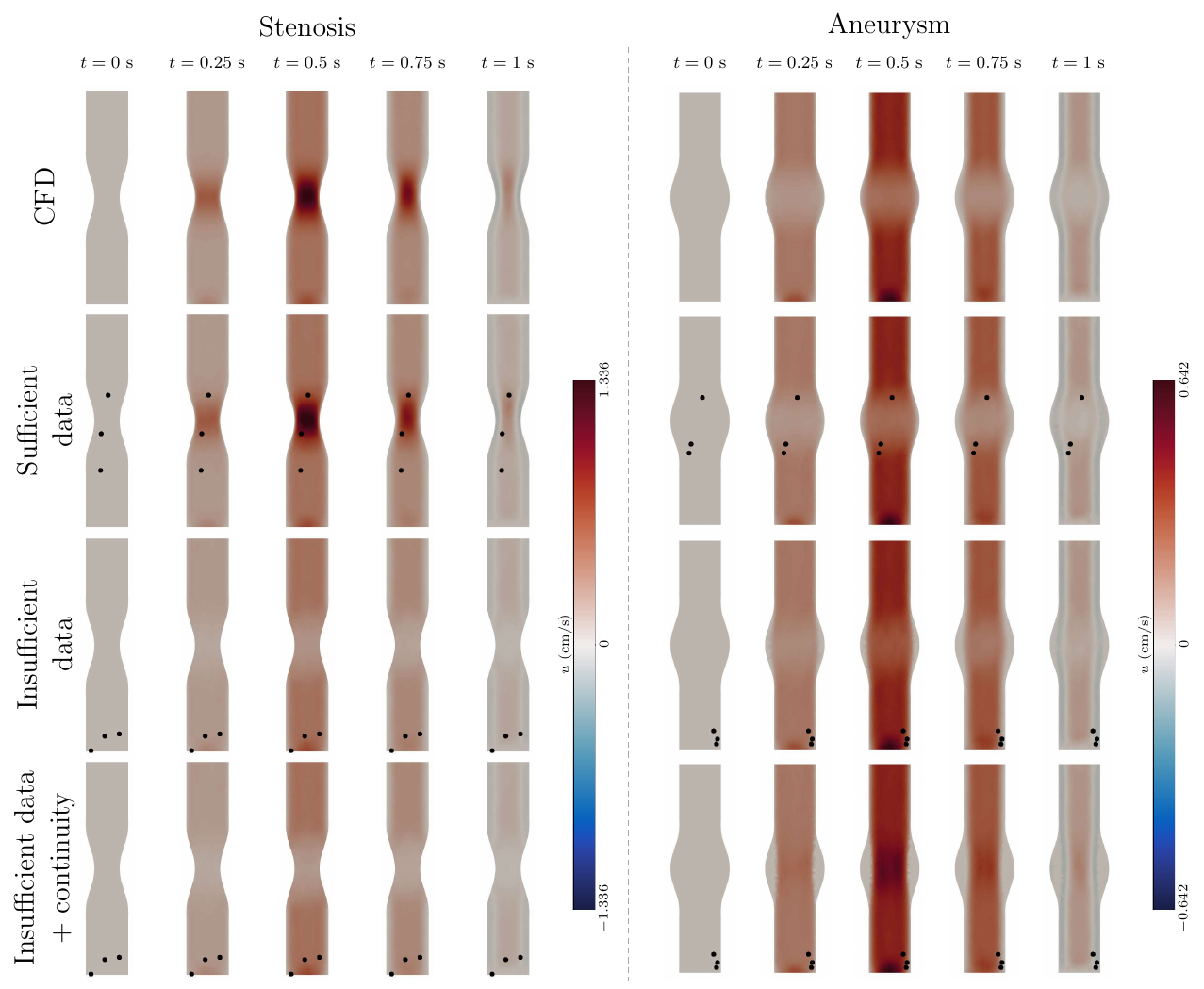}};
			\coordinate (wholeBaseTop) at ($(wholeBase.north west)!0.02!(wholeBase.south west)$);
			\coordinate (wholeBaseBottom) at ($(wholeBase.north west)!0.98!(wholeBase.south west)$);
			\draw[overlay,line width=0.5pt]
				(wholeBaseTop) -- ($(wholeBaseTop)+(-0.12,0)$)
				-- ($(wholeBaseBottom)+(-0.12,0)$) -- (wholeBaseBottom);
			\node[overlay,font=\small\bfseries,rotate=90] at
				($(wholeBaseTop)!0.5!(wholeBaseBottom)+(-0.40,0)$) {No template baseline};
		\end{tikzpicture}
		\phantomsubcaption\label{fig:stationary_vessel_data_physical}
	\end{subfigure}
	\caption{Comparison of the proposed approach and the physical-coordinate baseline for the stationary stenosis (left) and aneurysm (right) validation cases. Columns correspond to different time steps. The generated rows use sufficient sensor data, insufficient sensor data, and insufficient sensor data with an additional continuity constraint. Black markers indicate the synthetic sensor locations.}
	\label{fig:stationary_vessel_data_comparison}
\end{figure}

The top panel of Figure~\ref{fig:stationary_vessel_data_comparison} shows the predicted flow fields in representative stenosis and aneurysm cases over one inflow period. When sufficient sensor measurements are available, our model is able to generate flow fields that closely match the CFD reference, despite using only three sensors. The generated flow fields capture both the temporal evolution of the flow and the changes in velocity features associated with variations in conduit diameter. In the insufficient-data setting, where only inlet measurements are available, the generated flow fields deviate from the CFD solution near the stenosis or aneurysm. This is expected because, with only inlet measurements and without incorporating physics, there is insufficient information to determine whether and how the flow should accelerate or decelerate in these regions. When jointly conditioned on the inlet measurements and the continuity constraint, our approach successfully incorporates this physics information and recovers flow fields that are more consistent with the CFD reference.

One might question whether explicitly separating geometry and flow information is necessary or if a latent representation that jointly encodes both could capture the geometry-dependent flow behavior. In other words, instead of using a morphing function to map to the template space, the geometry information could be provided directly through the physical coordinates as input to the CNF. Our results demonstrate that the latter approach is ineffective in the insufficient-data setting. The bottom panel of Figure~\ref{fig:stationary_vessel_data_comparison} shows the results when the CNF is trained on physical coordinates instead of template coordinates, leading to a latent representation where geometry and flow information are entangled. In the sufficient-data setting, the generated flow fields are comparable to those obtained using our proposed approach. However, with insufficient sensor data, the model fails to recover flow fields that correspond to the specific anatomy, even when incompressibility guidance is included. For example, in the aneurysm case, the generated flow fields fail to conform to the conduit geometry and instead resemble the flow pattern of a straight conduit.

\begingroup

\begin{table}[htbp]
  \centering
  \caption{Full-cycle reconstruction accuracy and physics residuals for the
  stationary idealized blood-vessel validation cases under different
  conditioning configurations and coordinate representations. Values are the
  mean $\pm$ standard deviation across validation cases.}
  \label{tab:stationary_ldm_full_cycle_error}

  \textbf{(a) Reconstruction accuracy}\par\smallskip
  \setlength{\tabcolsep}{4pt}
  \resizebox{\textwidth}{!}{%
  \begin{tabular}{llcccccc}
    \toprule
    & & \multicolumn{3}{c}{Full-cycle RMSE (cm/s)}
    & \multicolumn{3}{c}{Full-cycle $R^2$} \\
    \cmidrule(lr){3-5}\cmidrule(lr){6-8}
    Condition & Method & $u$ & $v$ & $w$ & $u$ & $v$ & $w$ \\
    \midrule
    Sufficient data & Ours
      & \pgfmathprintnumber[fixed,fixed zerofill,precision=3]{0.007467}\,$\pm$\,\pgfmathprintnumber[fixed,fixed zerofill,precision=3]{0.006121}
      & \pgfmathprintnumber[fixed,fixed zerofill,precision=3]{0.002613}\,$\pm$\,\pgfmathprintnumber[fixed,fixed zerofill,precision=3]{0.001332}
      & \pgfmathprintnumber[fixed,fixed zerofill,precision=3]{0.002594}\,$\pm$\,\pgfmathprintnumber[fixed,fixed zerofill,precision=3]{0.001311}
      & \pgfmathprintnumber[fixed,fixed zerofill,precision=3]{0.995576}\,$\pm$\,\pgfmathprintnumber[fixed,fixed zerofill,precision=3]{0.006152}
      & \pgfmathprintnumber[fixed,fixed zerofill,precision=3]{0.833725}\,$\pm$\,\pgfmathprintnumber[fixed,fixed zerofill,precision=3]{0.104220}
      & \pgfmathprintnumber[fixed,fixed zerofill,precision=3]{0.838044}\,$\pm$\,\pgfmathprintnumber[fixed,fixed zerofill,precision=3]{0.097017} \\
    & No template
      & \pgfmathprintnumber[fixed,fixed zerofill,precision=3]{0.010138}\,$\pm$\,\pgfmathprintnumber[fixed,fixed zerofill,precision=3]{0.007742}
      & \pgfmathprintnumber[fixed,fixed zerofill,precision=3]{0.002844}\,$\pm$\,\pgfmathprintnumber[fixed,fixed zerofill,precision=3]{0.001520}
      & \pgfmathprintnumber[fixed,fixed zerofill,precision=3]{0.002658}\,$\pm$\,\pgfmathprintnumber[fixed,fixed zerofill,precision=3]{0.001417}
      & \pgfmathprintnumber[fixed,fixed zerofill,precision=3]{0.991443}\,$\pm$\,\pgfmathprintnumber[fixed,fixed zerofill,precision=3]{0.008843}
      & \pgfmathprintnumber[fixed,fixed zerofill,precision=3]{0.810935}\,$\pm$\,\pgfmathprintnumber[fixed,fixed zerofill,precision=3]{0.116204}
      & \pgfmathprintnumber[fixed,fixed zerofill,precision=3]{0.831174}\,$\pm$\,\pgfmathprintnumber[fixed,fixed zerofill,precision=3]{0.106167} \\
    \addlinespace
    Insufficient data & Ours
      & \pgfmathprintnumber[fixed,fixed zerofill,precision=3]{0.045708}\,$\pm$\,\pgfmathprintnumber[fixed,fixed zerofill,precision=3]{0.038656}
      & \pgfmathprintnumber[fixed,fixed zerofill,precision=3]{0.008946}\,$\pm$\,\pgfmathprintnumber[fixed,fixed zerofill,precision=3]{0.006719}
      & \pgfmathprintnumber[fixed,fixed zerofill,precision=3]{0.008940}\,$\pm$\,\pgfmathprintnumber[fixed,fixed zerofill,precision=3]{0.006710}
      & \pgfmathprintnumber[fixed,fixed zerofill,precision=3]{0.752444}\,$\pm$\,\pgfmathprintnumber[fixed,fixed zerofill,precision=3]{0.313639}
      & \pgfmathprintnumber[fixed,fixed zerofill,precision=3]{-2.071309}\,$\pm$\,\pgfmathprintnumber[fixed,fixed zerofill,precision=3]{5.330288}
      & \pgfmathprintnumber[fixed,fixed zerofill,precision=3]{-2.031107}\,$\pm$\,\pgfmathprintnumber[fixed,fixed zerofill,precision=3]{5.205435} \\
    & No template
      & \pgfmathprintnumber[fixed,fixed zerofill,precision=3]{0.050893}\,$\pm$\,\pgfmathprintnumber[fixed,fixed zerofill,precision=3]{0.046023}
      & \pgfmathprintnumber[fixed,fixed zerofill,precision=3]{0.008283}\,$\pm$\,\pgfmathprintnumber[fixed,fixed zerofill,precision=3]{0.006595}
      & \pgfmathprintnumber[fixed,fixed zerofill,precision=3]{0.008211}\,$\pm$\,\pgfmathprintnumber[fixed,fixed zerofill,precision=3]{0.006618}
      & \pgfmathprintnumber[fixed,fixed zerofill,precision=3]{0.756233}\,$\pm$\,\pgfmathprintnumber[fixed,fixed zerofill,precision=3]{0.265361}
      & \pgfmathprintnumber[fixed,fixed zerofill,precision=3]{-1.049906}\,$\pm$\,\pgfmathprintnumber[fixed,fixed zerofill,precision=3]{3.008765}
      & \pgfmathprintnumber[fixed,fixed zerofill,precision=3]{-1.017142}\,$\pm$\,\pgfmathprintnumber[fixed,fixed zerofill,precision=3]{3.012911} \\
    \addlinespace
    Insufficient data + continuity & Ours
      & \pgfmathprintnumber[fixed,fixed zerofill,precision=3]{0.017209}\,$\pm$\,\pgfmathprintnumber[fixed,fixed zerofill,precision=3]{0.024789}
      & \pgfmathprintnumber[fixed,fixed zerofill,precision=3]{0.003908}\,$\pm$\,\pgfmathprintnumber[fixed,fixed zerofill,precision=3]{0.004021}
      & \pgfmathprintnumber[fixed,fixed zerofill,precision=3]{0.003896}\,$\pm$\,\pgfmathprintnumber[fixed,fixed zerofill,precision=3]{0.004008}
      & \pgfmathprintnumber[fixed,fixed zerofill,precision=3]{0.965271}\,$\pm$\,\pgfmathprintnumber[fixed,fixed zerofill,precision=3]{0.076891}
      & \pgfmathprintnumber[fixed,fixed zerofill,precision=3]{0.752534}\,$\pm$\,\pgfmathprintnumber[fixed,fixed zerofill,precision=3]{0.170210}
      & \pgfmathprintnumber[fixed,fixed zerofill,precision=3]{0.757566}\,$\pm$\,\pgfmathprintnumber[fixed,fixed zerofill,precision=3]{0.168316} \\
    & No template
      & \pgfmathprintnumber[fixed,fixed zerofill,precision=3]{0.048814}\,$\pm$\,\pgfmathprintnumber[fixed,fixed zerofill,precision=3]{0.046092}
      & \pgfmathprintnumber[fixed,fixed zerofill,precision=3]{0.007899}\,$\pm$\,\pgfmathprintnumber[fixed,fixed zerofill,precision=3]{0.007052}
      & \pgfmathprintnumber[fixed,fixed zerofill,precision=3]{0.007832}\,$\pm$\,\pgfmathprintnumber[fixed,fixed zerofill,precision=3]{0.007081}
      & \pgfmathprintnumber[fixed,fixed zerofill,precision=3]{0.770594}\,$\pm$\,\pgfmathprintnumber[fixed,fixed zerofill,precision=3]{0.256652}
      & \pgfmathprintnumber[fixed,fixed zerofill,precision=3]{-0.062637}\,$\pm$\,\pgfmathprintnumber[fixed,fixed zerofill,precision=3]{0.842615}
      & \pgfmathprintnumber[fixed,fixed zerofill,precision=3]{-0.033152}\,$\pm$\,\pgfmathprintnumber[fixed,fixed zerofill,precision=3]{0.837777} \\
    \bottomrule
  \end{tabular}%
  }

  \medskip
  \textbf{(b) Physics residuals}\par\smallskip
  \scriptsize
  \begin{tabular}{llcc}
    \toprule
    Condition & Method & Continuity RMS (s$^{-1}$) & Wall BC RMS (cm/s) \\
    \midrule
    CFD reference & ---
      & \pgfmathprintnumber[fixed,fixed zerofill,precision=3]{0.032712985399999998}\,$\pm$\,\pgfmathprintnumber[fixed,fixed zerofill,precision=3]{0.0099232840133730398}
      & --- \\
    Sufficient data & Ours
      & \pgfmathprintnumber[fixed,fixed zerofill,precision=3]{0.046498}\,$\pm$\,\pgfmathprintnumber[fixed,fixed zerofill,precision=3]{0.030078}
      & \pgfmathprintnumber[fixed,fixed zerofill,precision=3]{0.001905}\,$\pm$\,\pgfmathprintnumber[fixed,fixed zerofill,precision=3]{0.000442} \\
    & No template
      & \pgfmathprintnumber[fixed,fixed zerofill,precision=3]{0.049524}\,$\pm$\,\pgfmathprintnumber[fixed,fixed zerofill,precision=3]{0.033130}
      & \pgfmathprintnumber[fixed,fixed zerofill,precision=3]{0.009342}\,$\pm$\,\pgfmathprintnumber[fixed,fixed zerofill,precision=3]{0.012151} \\
    \addlinespace
    Insufficient data & Ours
      & \pgfmathprintnumber[fixed,fixed zerofill,precision=3]{0.169279}\,$\pm$\,\pgfmathprintnumber[fixed,fixed zerofill,precision=3]{0.120004}
      & \pgfmathprintnumber[fixed,fixed zerofill,precision=3]{0.001722}\,$\pm$\,\pgfmathprintnumber[fixed,fixed zerofill,precision=3]{0.000072} \\
    & No template
      & \pgfmathprintnumber[fixed,fixed zerofill,precision=3]{0.040459}\,$\pm$\,\pgfmathprintnumber[fixed,fixed zerofill,precision=3]{0.010241}
      & \pgfmathprintnumber[fixed,fixed zerofill,precision=3]{0.047298}\,$\pm$\,\pgfmathprintnumber[fixed,fixed zerofill,precision=3]{0.062981} \\
    \addlinespace
    Insufficient data + continuity & Ours
      & \pgfmathprintnumber[fixed,fixed zerofill,precision=3]{0.069080}\,$\pm$\,\pgfmathprintnumber[fixed,fixed zerofill,precision=3]{0.072297}
      & \pgfmathprintnumber[fixed,fixed zerofill,precision=3]{0.001769}\,$\pm$\,\pgfmathprintnumber[fixed,fixed zerofill,precision=3]{0.000534} \\
    & No template
      & \pgfmathprintnumber[fixed,fixed zerofill,precision=3]{0.036876}\,$\pm$\,\pgfmathprintnumber[fixed,fixed zerofill,precision=3]{0.003376}
      & \pgfmathprintnumber[fixed,fixed zerofill,precision=3]{0.048626}\,$\pm$\,\pgfmathprintnumber[fixed,fixed zerofill,precision=3]{0.053345} \\
    \bottomrule
  \end{tabular}
\end{table}

\endgroup

Table~\ref{tab:stationary_ldm_full_cycle_error} quantitatively summarizes the reconstruction accuracy and physics residuals across the 10 held-out test cases. With sufficient data, both approaches achieve accurate flow reconstruction, with the proposed approach showing slightly lower errors. The smaller RMSEs but lower $R^2$ values for the transverse velocity components ($v$ and $w$) are due to their substantially smaller magnitudes compared with the axial component ($u$). The continuity guidance substantially improves reconstruction accuracy for the proposed approach under insufficient data. In contrast, the no-template baseline shows little improvement in reconstruction accuracy with continuity guidance. Furthermore, the common template representation enables the model to better preserve the no-slip boundary condition across varying geometries, even without explicitly enforcing it during guided generation. The wall-boundary residual remains consistently small for our proposed approach across all conditions but increases substantially for the no-template baseline when measurements are insufficient. 

\begin{figure}[htbp]
	\centering
	\includegraphics[width=\linewidth]
		{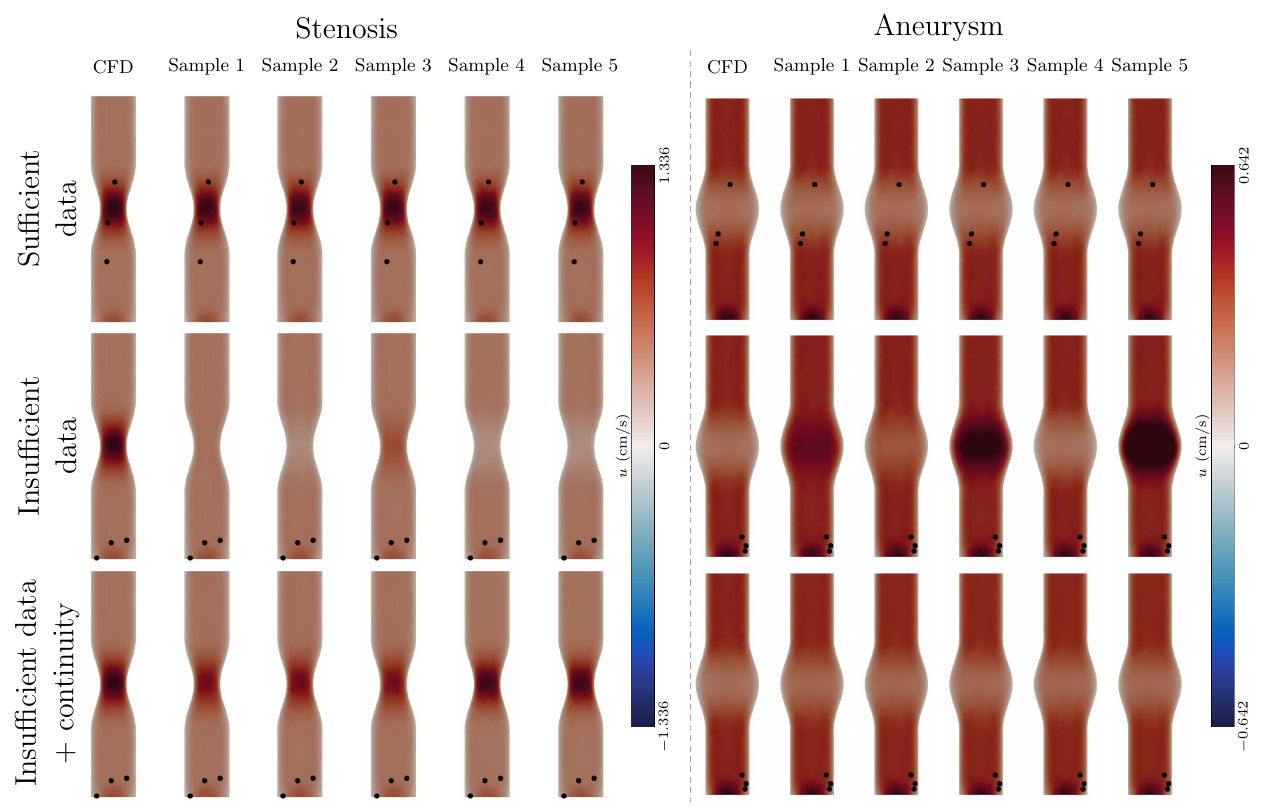}
	\caption{Conditionally generated axial-velocity samples from the proposed template-coordinate approach for the stationary stenosis (left) and
	aneurysm (right) validation cases at $t=0.5$ s.  Within each case, the
	first column shows the CFD reference and the remaining columns show
	generated samples.  From top to bottom, the rows correspond to sufficient
	sensor data, insufficient sensor data, and insufficient sensor data with a
	continuity constraint.  Black markers indicate the sensor locations.}
	\label{fig:stationary_vessel_losses}
\end{figure}

Our generative framework produces posterior distributions of flow fields conditioned on the available sensor measurements and physical constraints, rather than a deterministic prediction. Figure~\ref{fig:stationary_vessel_losses} shows multiple flow samples generated by our approach for representative stenosis and aneurysm cases. In the sufficient-data setting, or when continuity guidance is applied alongside inlet-only measurements, the posterior distribution narrows significantly around the CFD reference. In contrast, when sensor measurements are insufficient and no physical constraints are applied, the generated flow fields exhibit substantial variability. Corresponding sample ensembles for the no-template baseline are shown in Appendix Figure~\ref{fig:stationary_vessel_losses_physical}. Under inlet-only conditioning, with or without continuity guidance, the posterior distribution fails to collaspe to the CFD solution and the generated samples fail to consistently satisfy the wall boundary conditions or conform to the target geometry.

\subsection{Flow through deforming conduits with geometric variations}

To assess our framework's capabilities in moving domains, we consider idealized blood vessels with deforming walls and evaluate flow reconstruction conditioned on sparse sensor measurements and physical constraints. We use two datasets. The first varies vessel geometries and wall-motion amplitudes to evaluate the framework's ability to generalize across different anatomies and motion profiles. The second dataset additionally introduces variability in the inlet boundary conditions, which are often unknown or uncertain in cardiovascular applications.

\subsubsection{Experimental setup}

\begin{figure}[htbp]
    \centering
    \begin{subfigure}[t]{0.48\textwidth}
        \centering
        \resizebox{\linewidth}{!}{%
            \begin{tikzpicture}[font=\scriptsize]
    \def\meshimagewidth{4.4cm}
    \def\meshspacing{1.72}

    \node[inner sep=0] at (0,0) {%
        \rotatebox{90}{\includegraphics[width=\meshimagewidth]{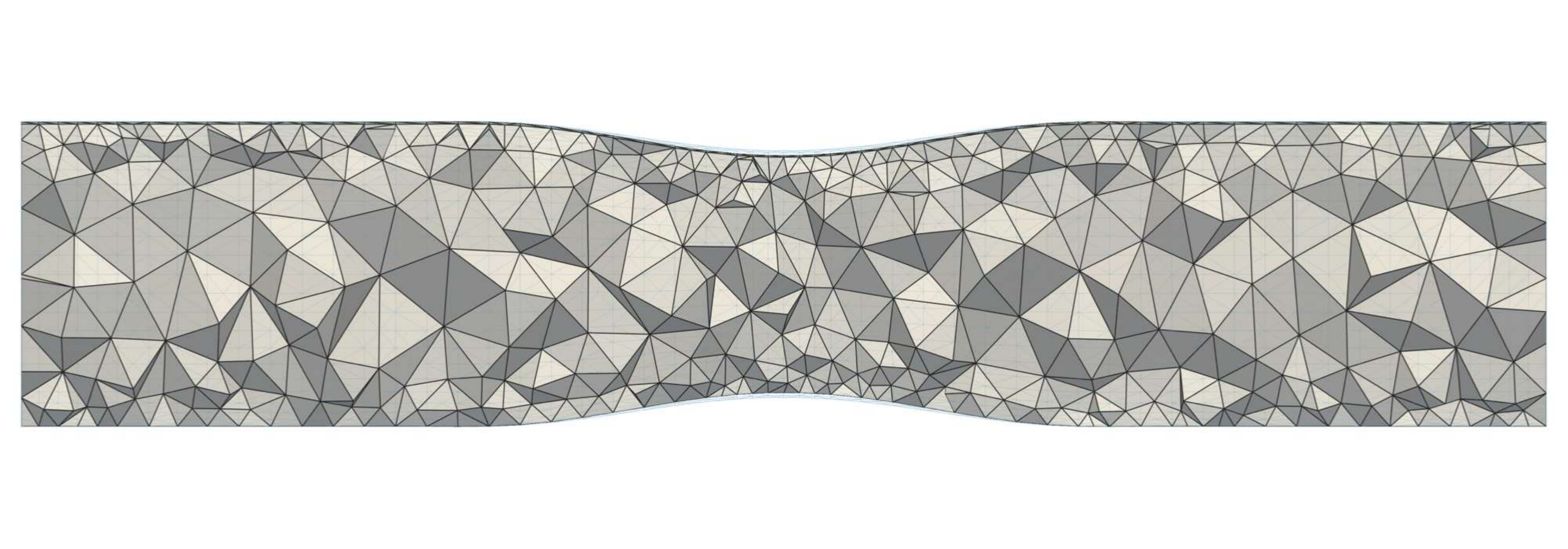}}};
    \node[inner sep=0] at (\meshspacing,0) {%
        \rotatebox{90}{\includegraphics[width=\meshimagewidth]{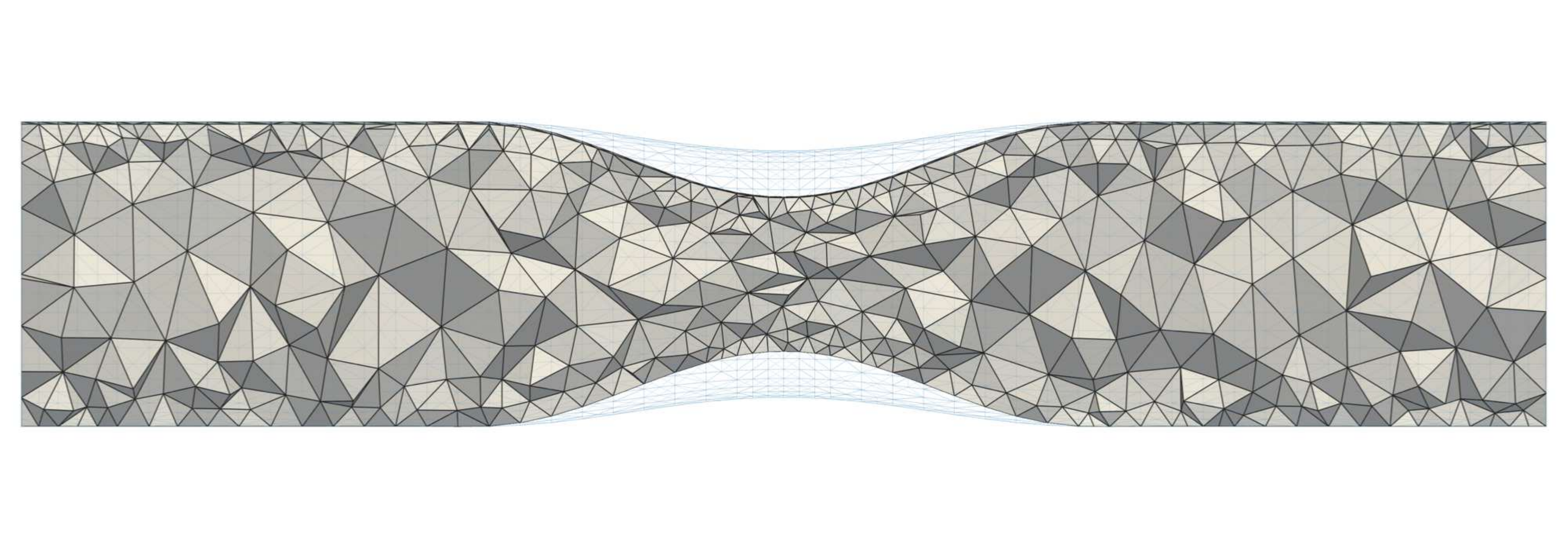}}};
    \node[inner sep=0] at (2*\meshspacing,0) {%
        \rotatebox{90}{\includegraphics[width=\meshimagewidth]{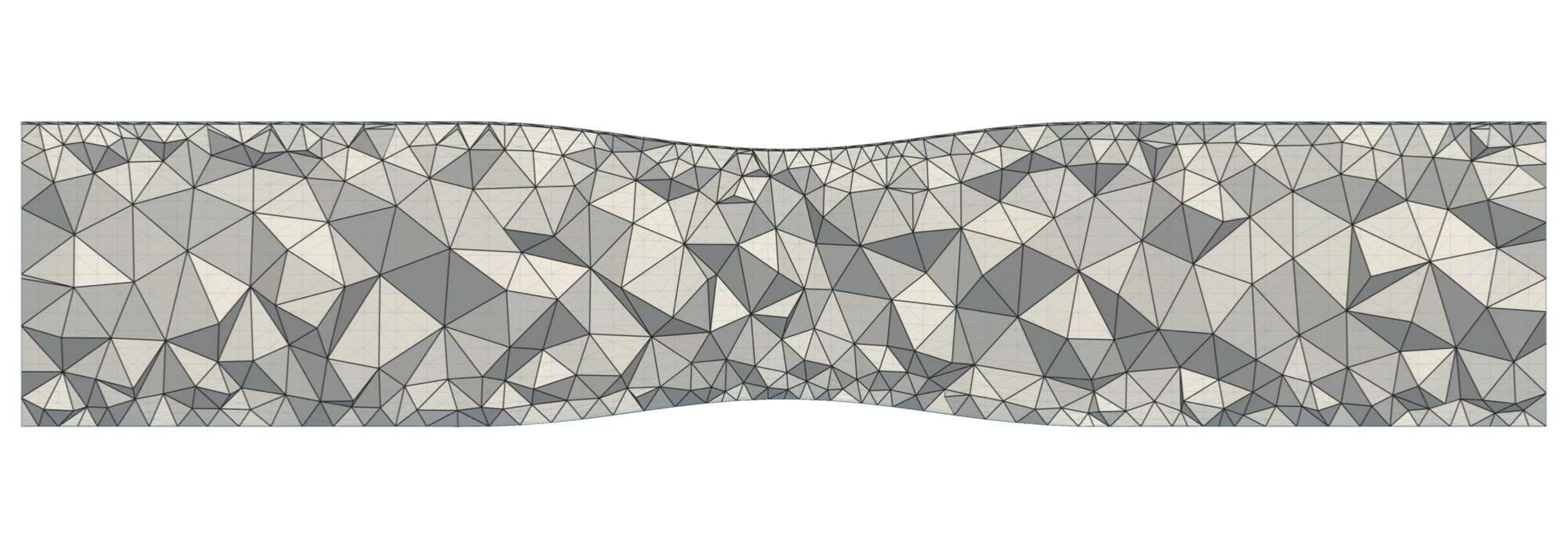}}};
    \node[inner sep=0] at (3*\meshspacing,0) {%
        \rotatebox{90}{\includegraphics[width=\meshimagewidth]{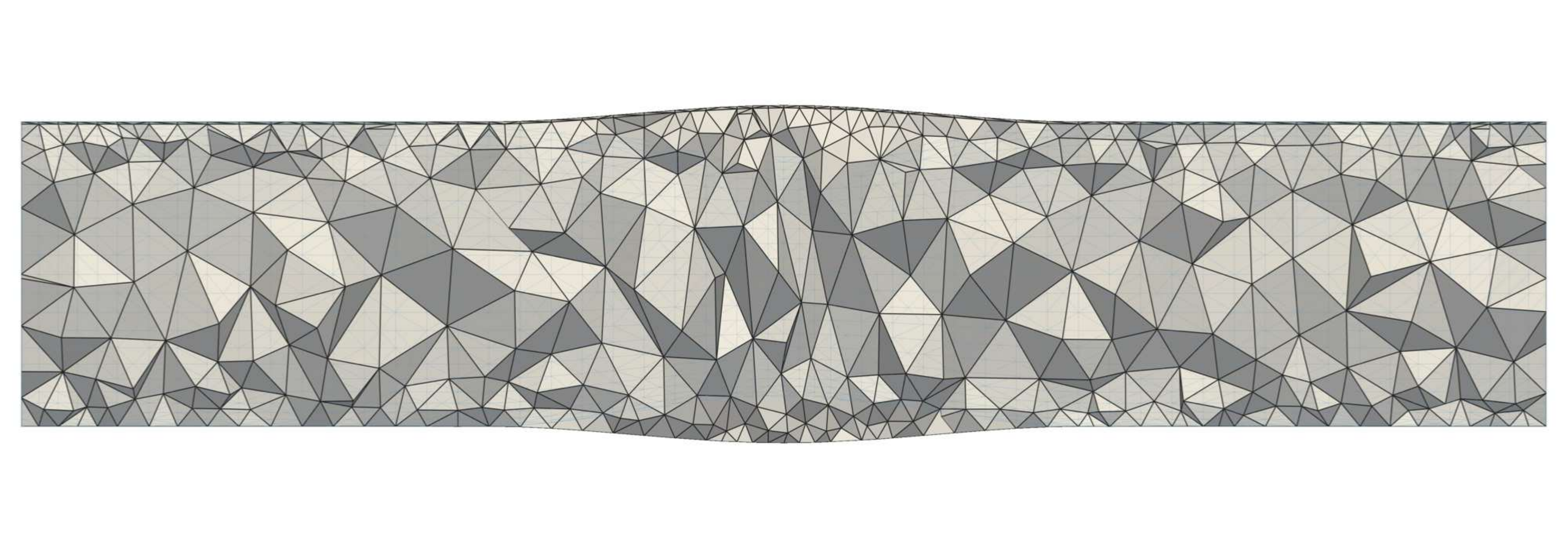}}};

    \node[anchor=east] at (-0.58,-2.36) {$t/T=$};
    \node at (0,-2.36) {$0$};
    \node at (\meshspacing,-2.36) {$1/4$};
    \node at (2*\meshspacing,-2.36) {$1/2$};
    \node at (3*\meshspacing,-2.36) {$3/4$};
\end{tikzpicture}
        }
        \caption{Stenosis.}
    \end{subfigure}
    \hfill
    \begin{subfigure}[t]{0.48\textwidth}
        \centering
        \resizebox{\linewidth}{!}{%
            \begin{tikzpicture}[font=\scriptsize]
    \def\meshimagewidth{4.4cm}
    \def\meshspacing{1.72}

    \node[inner sep=0] at (0,0) {%
        \rotatebox{90}{\includegraphics[width=\meshimagewidth]{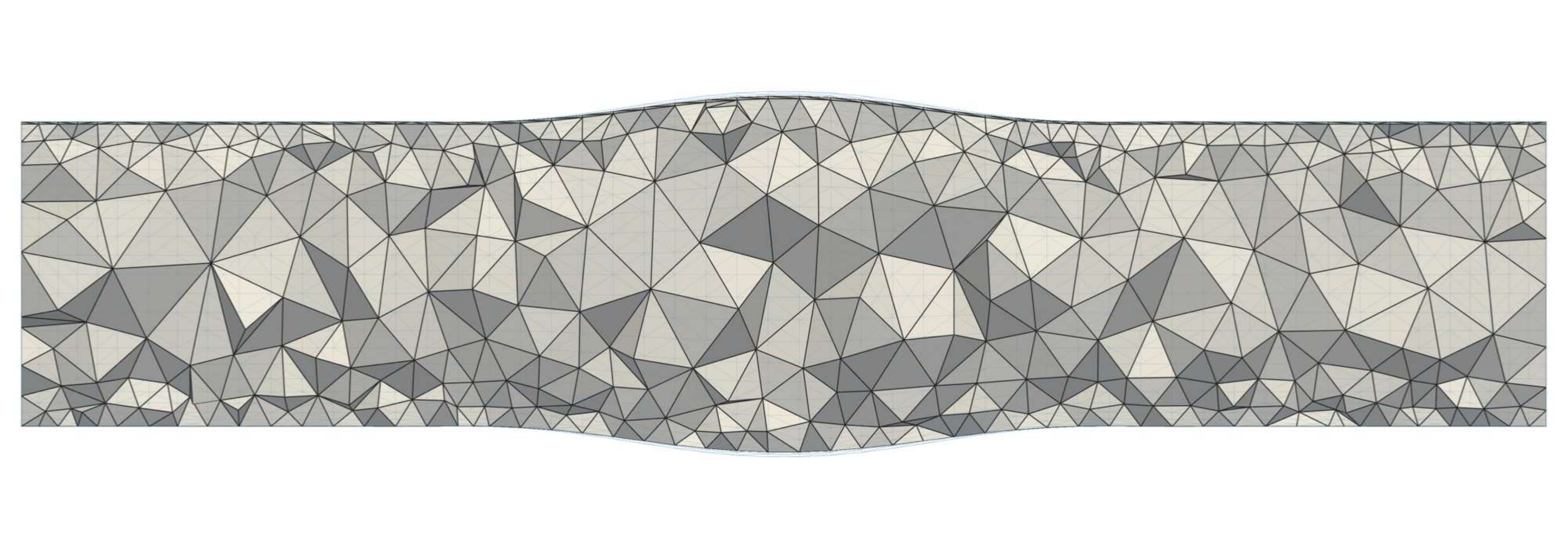}}};
    \node[inner sep=0] at (\meshspacing,0) {%
        \rotatebox{90}{\includegraphics[width=\meshimagewidth]{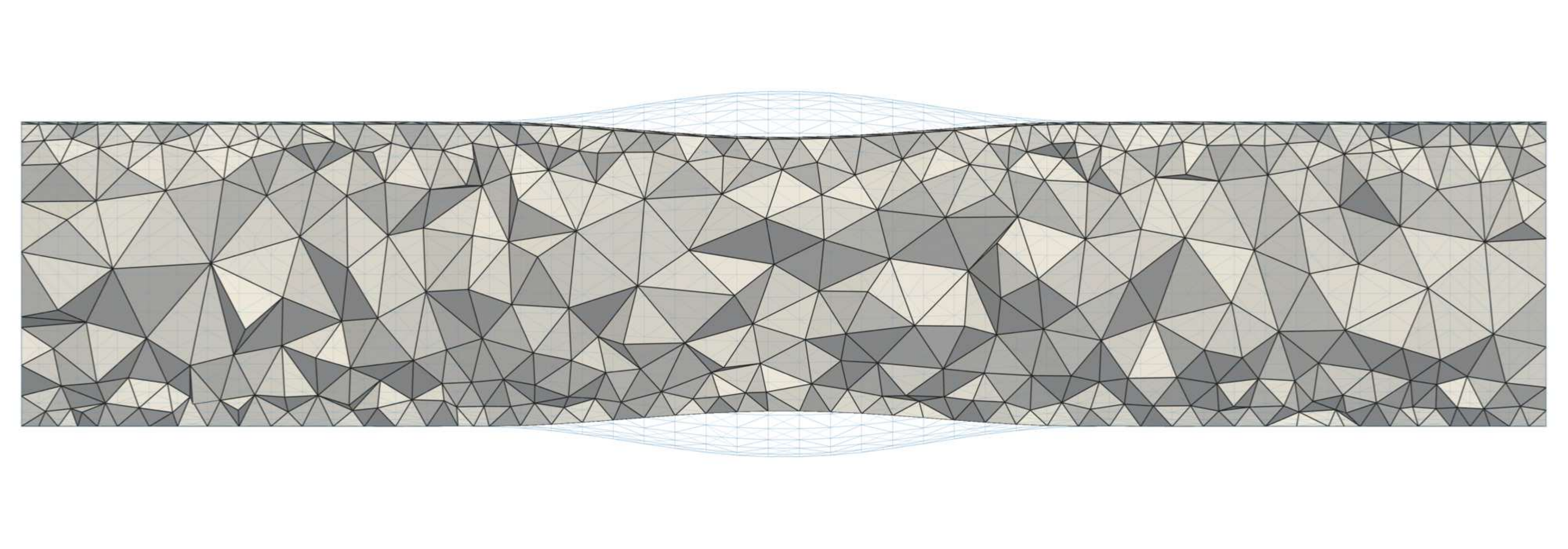}}};
    \node[inner sep=0] at (2*\meshspacing,0) {%
        \rotatebox{90}{\includegraphics[width=\meshimagewidth]{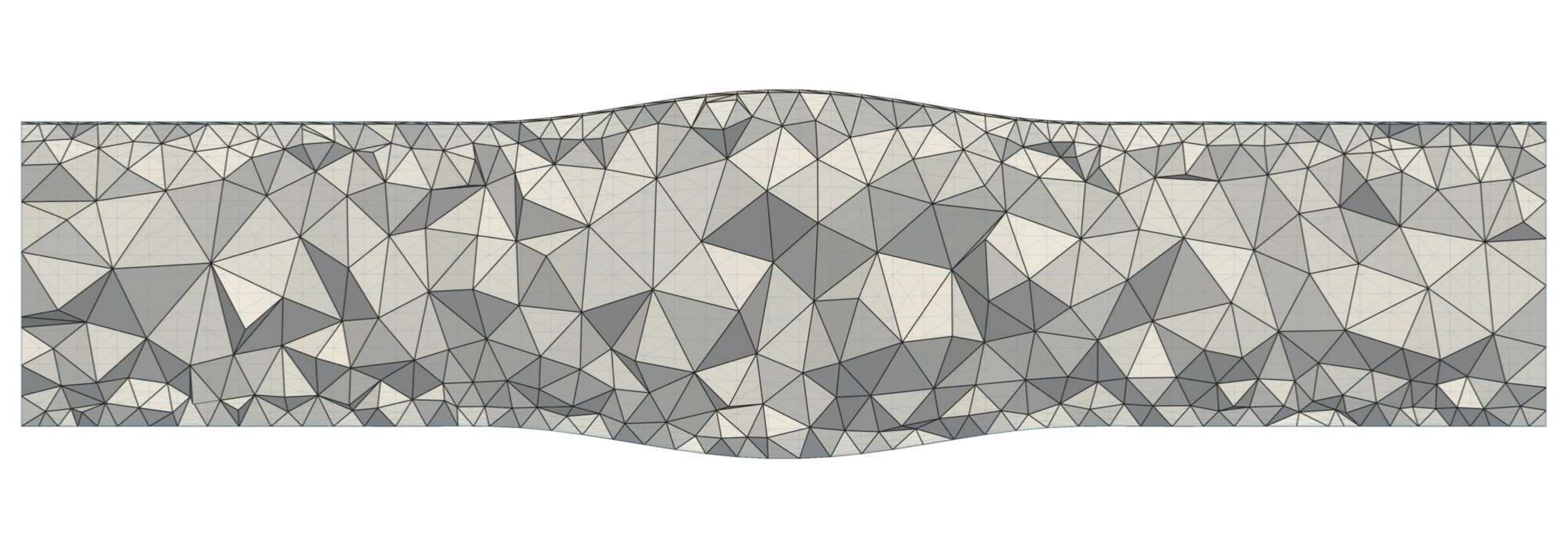}}};
    \node[inner sep=0] at (3*\meshspacing,0) {%
        \rotatebox{90}{\includegraphics[width=\meshimagewidth]{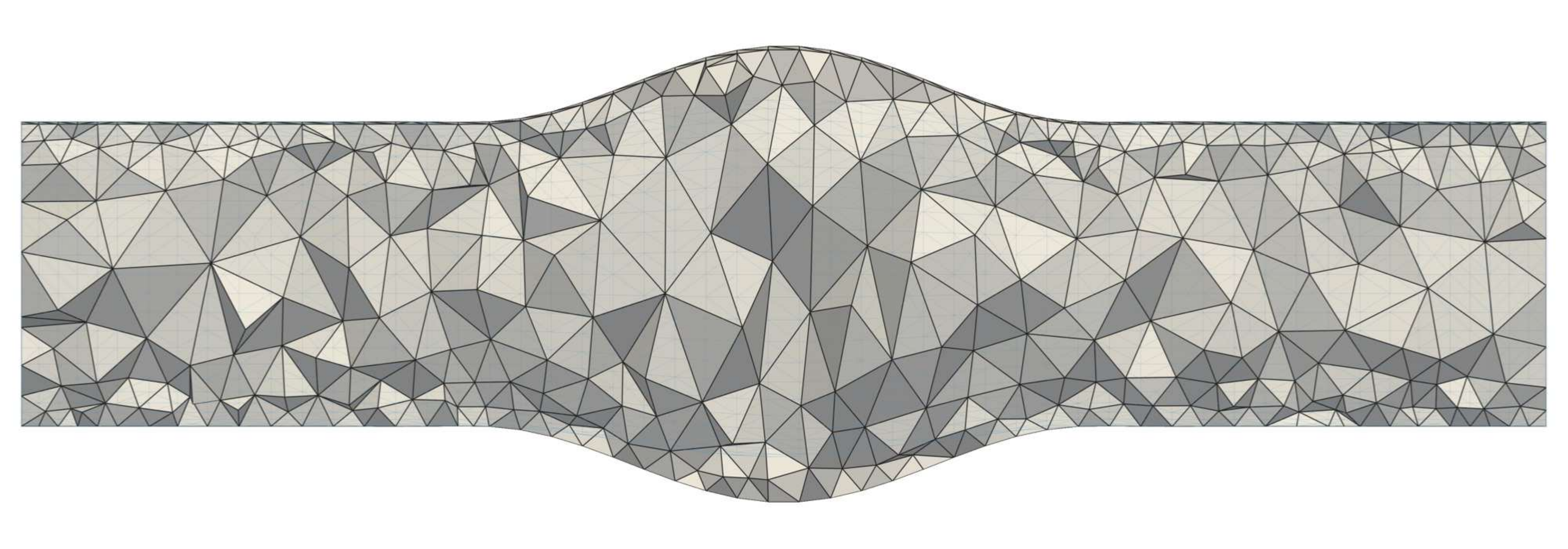}}};

    \node[anchor=east] at (-0.58,-2.36) {$t/T=$};
    \node at (0,-2.36) {$0$};
    \node at (\meshspacing,-2.36) {$1/4$};
    \node at (2*\meshspacing,-2.36) {$1/2$};
    \node at (3*\meshspacing,-2.36) {$3/4$};
\end{tikzpicture}
        }
        \caption{Aneurysm.}
    \end{subfigure}
    \caption{Three-dimensional crinkle-clipped views of moving stenosis and
    aneurysm meshes over one wall-motion cycle. Within each panel, time
    progresses from left to right. The gray meshes show the ALE-deformed
    configurations, while the translucent blue wireframes show the corresponding
    reference geometries.}
    \label{fig:moving_vessel_mesh}
\end{figure}

\paragraph{Mesh generation and CFD simulations}
For these experiments, the pipe radius is defined as in Equation~\ref{eq:r_vessel}. Instead of a stationary pipe, we prescribe a time-varying bump height,
\begin{align}
    h(t) = A\sin\paren*{2\pi f t} + h_0,
    \label{eq:vessel_motion}
\end{align}
where $A$ is the wall-motion amplitude, $f$ is the frequency, and $h_0$ is the initial bump height. We construct 50 anatomies using values of $h_0$ linearly spaced between $-0.2$ and $0.2$ cm. The motion frequency is fixed at $f=1$ Hz in both datasets. To reduce the computational cost associated with wall motion, we use coarser meshes containing approximately $5{,}000$--$6{,}000$ points and $20{,}000$--$25{,}000$ cells. Representative mesh configurations over one wall-motion cycle are shown in Figure~\ref{fig:moving_vessel_mesh}. The outlet boundary condition is the same three-element Windkessel model as in the stationary case. The wall displacement is presribed as a Dirichlet condition. The inlet and outlet faces remain fixed throughout the simulation. Blood flow in the deforming domain is simulated using the \texttt{svMultiPhysics} ALE procedure summarized in Section~\ref{sec:ale_mesh_motion}. Each simulation is run for 260 time steps, with the first four time steps discarded to remove initial transients. The remaining 256 time steps correspond to one second and one complete period of wall motion. As in the stationary case, we randomly sample $5{,}000$ points from each mesh and temporally interpolate the solution to 128 snapshots.

The two datasets differ in how the inlet flow and wall motion are sampled:
\begin{enumerate}
	\item \textbf{Geometry and wall-motion dataset.} For each anatomy, the inlet-flow waveform prescribed by Equation~\ref{eq:inflow_rate} is held fixed, and the wall-motion amplitude is set to $A=0.1$, $0.2$, or $0.3$ cm. This produces three motion cases per anatomy and 150 CFD simulations in total.
	\item \textbf{Randomized inlet--motion dataset.} For each anatomy, the inlet-flow waveform prescribed by Equation~\ref{eq:inflow_rate} is scaled by a factor sampled uniformly from $[0.7, 1.3]$, while the wall-motion amplitude $A$ is sampled uniformly from $[0.14, 0.26]$ cm. Three paired inlet–motion realizations are generated per anatomy, producing 150 CFD simulations in total.
\end{enumerate}

\paragraph{Training details}
For both datasets, the training and testing split was performed at the anatomy level, with all three realizations of each anatomy assigned to the same partition. Each dataset consists of 120 training simulations from 40 anatomies and 30 held-out test simulations from 10 anatomies. The time-dependent flow fields from each simulation were compressed into a latent array of size $128\times128$ using the CNF. We used the same network architectures, normalization, loss functions, and optimizer settings as in the stationary case. However, due to the greater spatiotemporal complexity of the moving-wall flows, longer training was required for convergence, with the CNF trained for 20,000 epochs and the LDM for 500,000 optimization steps.

\paragraph{Experiments and comparisons} Three sets of experiments are considered. First, using the geometry and wall-motion dataset with a fixed inlet flow condition, we evaluate whether physics-informed generation can accurately reconstruct flow when the boundary conditions are known. Second, we investigate the model's ability to generalize to wall-motion profiles not represented in the training dataset. Third, using the randomized inlet–motion dataset, we assess whether the model can capture uncertainty arising from unknown inlet conditions and reduce this uncertainty as additional measurements become available. Since the stationary case has already demonstrated the advantage of the template-based coordinate representation, we consider only the template-based CNF for the moving-wall experiments.

\subsubsection{Results}

\paragraph{Conditional Generations with Fixed Inlet Flow Settings} 

\begin{figure}[htbp]
	\centering
	\includegraphics[width=0.98\linewidth]{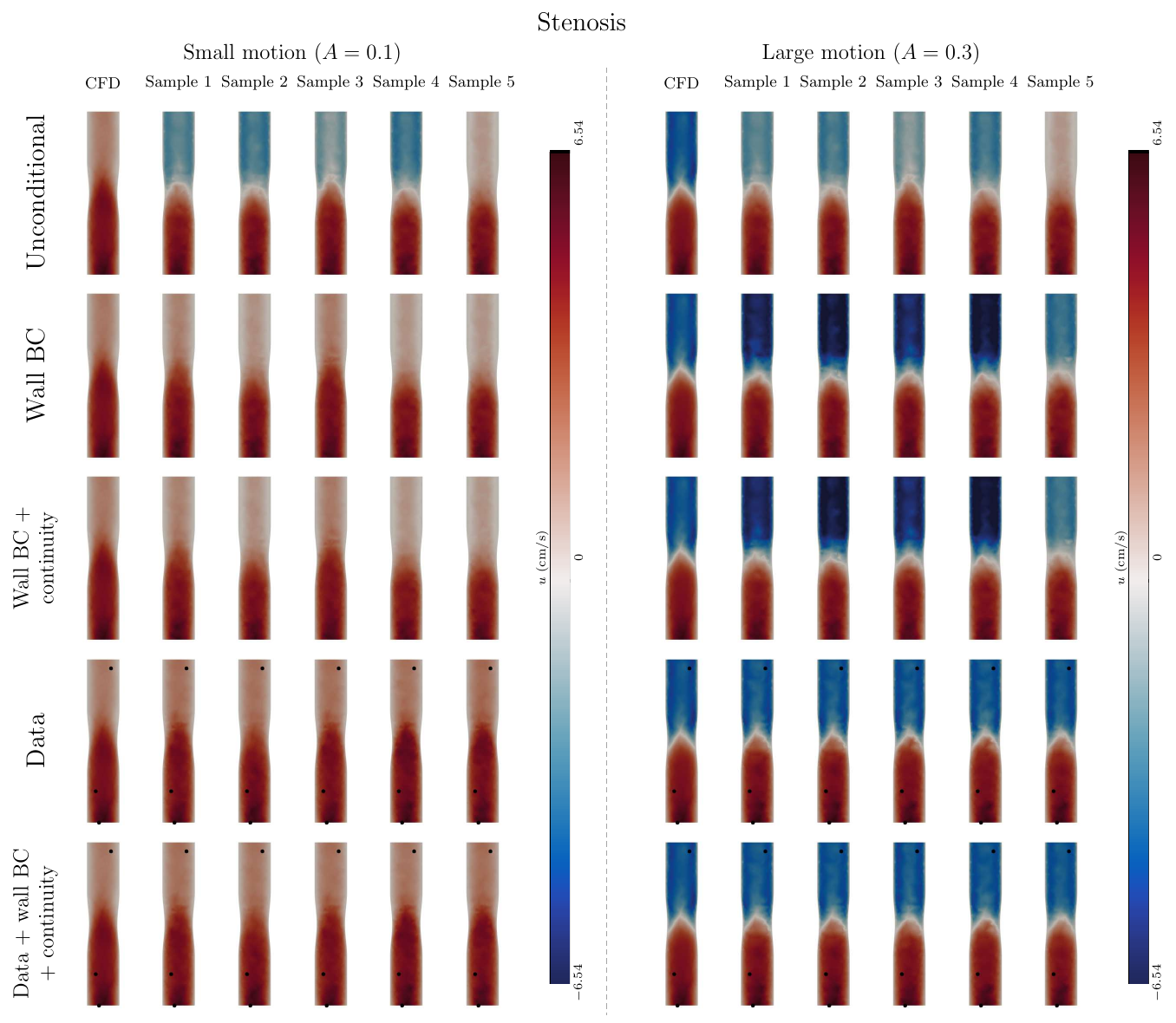}
	\caption{Generated-sample variability at $t=0.5$ s for a
	validation case with small ($A=0.1$, left) and large ($A=0.3$, right) wall
	motions. Each conditioning row shows the CFD field and five generated
	samples.}
	\label{fig:moving_walls_samples_stenosis}
\end{figure}

\begin{figure}[htbp]
	\centering
	\includegraphics[width=0.98\linewidth]{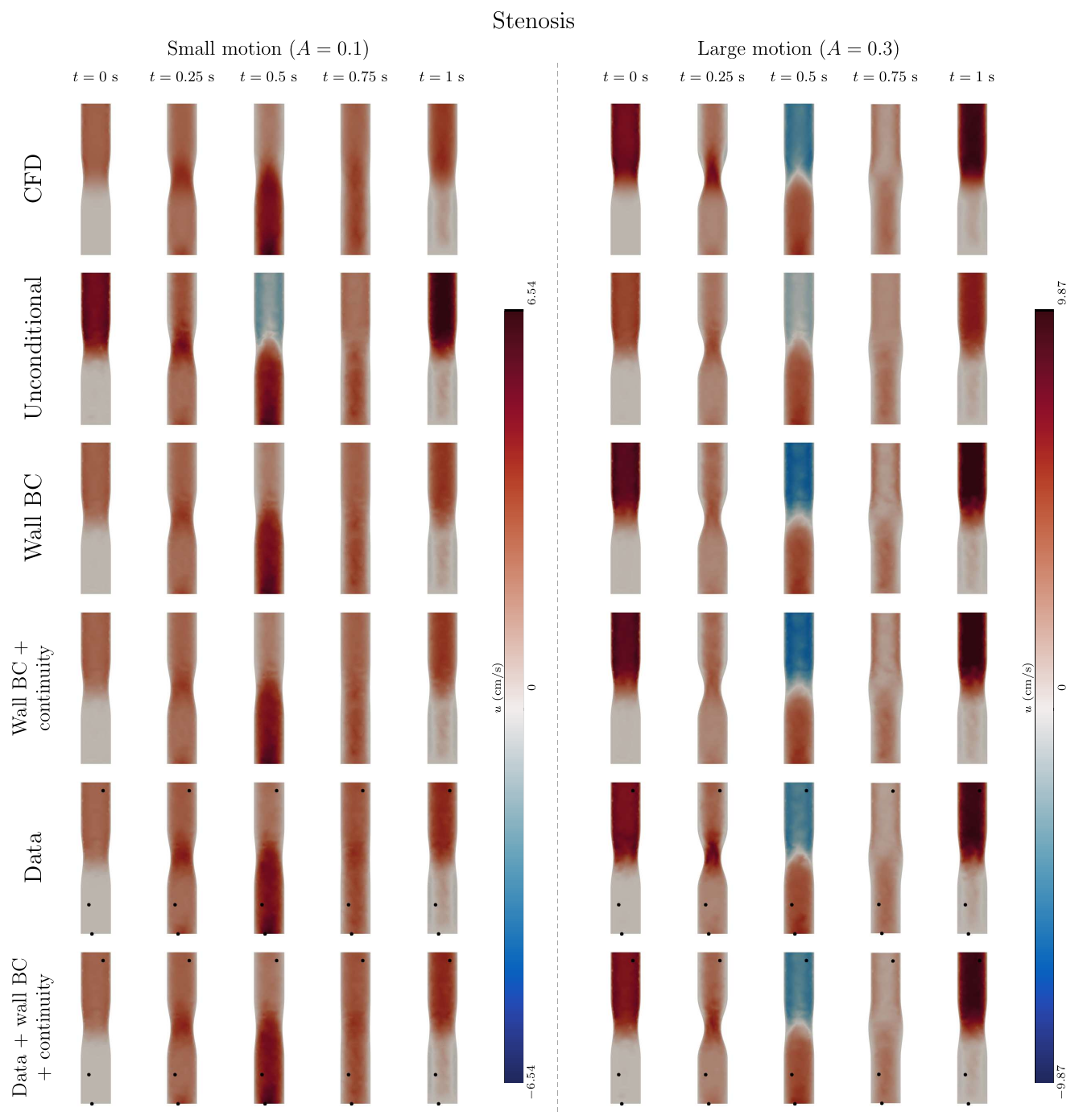}
	\caption{Full-cycle axial velocity $u$ for a validation case
	with small ($A=0.1$, left) and large ($A=0.3$, right) wall motions. Columns
	show five times spanning one cardiac cycle. Rows compare CFD with generated
	sample 2 under unconditional, wall-BC, wall-BC plus continuity, data, and
	data plus wall-BC and continuity conditioning.}
	\label{fig:moving_walls_whole_cycle_stenosis}
\end{figure}

When the inlet flow boundary condition is known, flow within a moving pipe is determined by the prescribed wall motion. We demonstrate that our physics-informed diffusion model can accurately reconstruct the flow after accounting for the wall boundary conditions. Figure~\ref{fig:moving_walls_samples_stenosis} shows multiple generated samples at mid-cycle for a pipe with an initial stenosis geometry. While unconditional generation produces diverse flow fields sampled from the learned distribution, conditioning on the wall boundary condition substantially reduces the variability, with generated samples nearly collapsing to the CFD ground truth. This behavior is observed for both small and large wall-motion amplitudes. Figure~\ref{fig:moving_walls_whole_cycle_stenosis} further shows that the generated flow fields closely match the CFD reference throughout the cardiac cycle. We also observe that sparse measurements from just three sensors distributed across the domain can effectively constrain the generated flow fields. Similar results are observed for another validation case with a different initial geometry, as shown in Appendix Figures~\ref{fig:moving_walls_samples_aneurysm} and \ref{fig:moving_walls_whole_cycle_aneurysm}.

\begingroup

\begin{table}[htbp]
  \centering
  \caption{Full-cycle reconstruction accuracy and physics residuals for the
  multi-motion moving-vessel validation cases under different conditioning
  configurations. Values are the mean $\pm$ standard deviation across
  validation cases.}
  \label{tab:vessels_moving_walls_losses_randphys_multi_motion}

  \textbf{(a) Reconstruction accuracy}\par\smallskip
  \setlength{\tabcolsep}{4pt}
  \resizebox{\textwidth}{!}{%
  \begin{tabular}{lcccccc}
    \toprule
    & \multicolumn{3}{c}{Full-cycle RMSE (cm/s)}
    & \multicolumn{3}{c}{Full-cycle $R^2$} \\
    \cmidrule(lr){2-4}\cmidrule(lr){5-7}
    Condition & $u$ & $v$ & $w$ & $u$ & $v$ & $w$ \\
    \midrule
    Unconditional
      & \pgfmathprintnumber[fixed,fixed zerofill,precision=3]{0.682139}\,$\pm$\,\pgfmathprintnumber[fixed,fixed zerofill,precision=3]{0.363639}
      & \pgfmathprintnumber[fixed,fixed zerofill,precision=3]{0.134618}\,$\pm$\,\pgfmathprintnumber[fixed,fixed zerofill,precision=3]{0.044038}
      & \pgfmathprintnumber[fixed,fixed zerofill,precision=3]{0.135295}\,$\pm$\,\pgfmathprintnumber[fixed,fixed zerofill,precision=3]{0.044321}
      & \pgfmathprintnumber[fixed,fixed zerofill,precision=3]{0.632740}\,$\pm$\,\pgfmathprintnumber[fixed,fixed zerofill,precision=3]{0.400509}
      & \pgfmathprintnumber[fixed,fixed zerofill,precision=3]{0.468995}\,$\pm$\,\pgfmathprintnumber[fixed,fixed zerofill,precision=3]{0.522593}
      & \pgfmathprintnumber[fixed,fixed zerofill,precision=3]{0.473766}\,$\pm$\,\pgfmathprintnumber[fixed,fixed zerofill,precision=3]{0.511079} \\
    Wall BC
      & \pgfmathprintnumber[fixed,fixed zerofill,precision=3]{0.303548}\,$\pm$\,\pgfmathprintnumber[fixed,fixed zerofill,precision=3]{0.179202}
      & \pgfmathprintnumber[fixed,fixed zerofill,precision=3]{0.098364}\,$\pm$\,\pgfmathprintnumber[fixed,fixed zerofill,precision=3]{0.035431}
      & \pgfmathprintnumber[fixed,fixed zerofill,precision=3]{0.099039}\,$\pm$\,\pgfmathprintnumber[fixed,fixed zerofill,precision=3]{0.035571}
      & \pgfmathprintnumber[fixed,fixed zerofill,precision=3]{0.950227}\,$\pm$\,\pgfmathprintnumber[fixed,fixed zerofill,precision=3]{0.046905}
      & \pgfmathprintnumber[fixed,fixed zerofill,precision=3]{0.813340}\,$\pm$\,\pgfmathprintnumber[fixed,fixed zerofill,precision=3]{0.077070}
      & \pgfmathprintnumber[fixed,fixed zerofill,precision=3]{0.813038}\,$\pm$\,\pgfmathprintnumber[fixed,fixed zerofill,precision=3]{0.075388} \\
    Wall BC + continuity
      & \pgfmathprintnumber[fixed,fixed zerofill,precision=3]{0.297534}\,$\pm$\,\pgfmathprintnumber[fixed,fixed zerofill,precision=3]{0.179327}
      & \pgfmathprintnumber[fixed,fixed zerofill,precision=3]{0.097639}\,$\pm$\,\pgfmathprintnumber[fixed,fixed zerofill,precision=3]{0.035235}
      & \pgfmathprintnumber[fixed,fixed zerofill,precision=3]{0.098285}\,$\pm$\,\pgfmathprintnumber[fixed,fixed zerofill,precision=3]{0.035403}
      & \pgfmathprintnumber[fixed,fixed zerofill,precision=3]{0.951791}\,$\pm$\,\pgfmathprintnumber[fixed,fixed zerofill,precision=3]{0.046107}
      & \pgfmathprintnumber[fixed,fixed zerofill,precision=3]{0.816172}\,$\pm$\,\pgfmathprintnumber[fixed,fixed zerofill,precision=3]{0.075970}
      & \pgfmathprintnumber[fixed,fixed zerofill,precision=3]{0.815797}\,$\pm$\,\pgfmathprintnumber[fixed,fixed zerofill,precision=3]{0.074607} \\
    Data + Wall BC + continuity
      & \pgfmathprintnumber[fixed,fixed zerofill,precision=3]{0.200698}\,$\pm$\,\pgfmathprintnumber[fixed,fixed zerofill,precision=3]{0.104117}
      & \pgfmathprintnumber[fixed,fixed zerofill,precision=3]{0.085295}\,$\pm$\,\pgfmathprintnumber[fixed,fixed zerofill,precision=3]{0.026589}
      & \pgfmathprintnumber[fixed,fixed zerofill,precision=3]{0.085651}\,$\pm$\,\pgfmathprintnumber[fixed,fixed zerofill,precision=3]{0.026895}
      & \pgfmathprintnumber[fixed,fixed zerofill,precision=3]{0.978449}\,$\pm$\,\pgfmathprintnumber[fixed,fixed zerofill,precision=3]{0.037266}
      & \pgfmathprintnumber[fixed,fixed zerofill,precision=3]{0.859309}\,$\pm$\,\pgfmathprintnumber[fixed,fixed zerofill,precision=3]{0.046894}
      & \pgfmathprintnumber[fixed,fixed zerofill,precision=3]{0.859949}\,$\pm$\,\pgfmathprintnumber[fixed,fixed zerofill,precision=3]{0.045581} \\
    Data only
      & \pgfmathprintnumber[fixed,fixed zerofill,precision=3]{0.257449}\,$\pm$\,\pgfmathprintnumber[fixed,fixed zerofill,precision=3]{0.273453}
      & \pgfmathprintnumber[fixed,fixed zerofill,precision=3]{0.092317}\,$\pm$\,\pgfmathprintnumber[fixed,fixed zerofill,precision=3]{0.037509}
      & \pgfmathprintnumber[fixed,fixed zerofill,precision=3]{0.092614}\,$\pm$\,\pgfmathprintnumber[fixed,fixed zerofill,precision=3]{0.037661}
      & \pgfmathprintnumber[fixed,fixed zerofill,precision=3]{0.907676}\,$\pm$\,\pgfmathprintnumber[fixed,fixed zerofill,precision=3]{0.445329}
      & \pgfmathprintnumber[fixed,fixed zerofill,precision=3]{0.778780}\,$\pm$\,\pgfmathprintnumber[fixed,fixed zerofill,precision=3]{0.528512}
      & \pgfmathprintnumber[fixed,fixed zerofill,precision=3]{0.780211}\,$\pm$\,\pgfmathprintnumber[fixed,fixed zerofill,precision=3]{0.523172} \\
    \bottomrule
  \end{tabular}%
  }

  \medskip
  \textbf{(b) Physics residuals}\par\smallskip
  \small
  \begin{tabular}{lc@{\hspace{1.5em}}c}
    \toprule
    Condition & Continuity RMS (s$^{-1}$) & Wall BC RMS (cm/s) \\
    \midrule
    CFD reference
      & \pgfmathprintnumber[fixed,fixed zerofill,precision=3]{0.34242510466666665}\,$\pm$\,\pgfmathprintnumber[fixed,fixed zerofill,precision=3]{0.13370469623446196}
      & --- \\
    Unconditional
      & \pgfmathprintnumber[fixed,fixed zerofill,precision=3]{0.826786}\,$\pm$\,\pgfmathprintnumber[fixed,fixed zerofill,precision=3]{0.299498}
      & \pgfmathprintnumber[fixed,fixed zerofill,precision=3]{0.131131}\,$\pm$\,\pgfmathprintnumber[fixed,fixed zerofill,precision=3]{0.087825} \\
    Wall BC
      & \pgfmathprintnumber[fixed,fixed zerofill,precision=3]{0.879398}\,$\pm$\,\pgfmathprintnumber[fixed,fixed zerofill,precision=3]{0.460257}
      & \pgfmathprintnumber[fixed,fixed zerofill,precision=3]{0.032304}\,$\pm$\,\pgfmathprintnumber[fixed,fixed zerofill,precision=3]{0.033596} \\
    Wall BC + continuity
      & \pgfmathprintnumber[fixed,fixed zerofill,precision=3]{0.856402}\,$\pm$\,\pgfmathprintnumber[fixed,fixed zerofill,precision=3]{0.436754}
      & \pgfmathprintnumber[fixed,fixed zerofill,precision=3]{0.033612}\,$\pm$\,\pgfmathprintnumber[fixed,fixed zerofill,precision=3]{0.036751} \\
    Data + Wall BC + continuity
      & \pgfmathprintnumber[fixed,fixed zerofill,precision=3]{0.607187}\,$\pm$\,\pgfmathprintnumber[fixed,fixed zerofill,precision=3]{0.220667}
      & \pgfmathprintnumber[fixed,fixed zerofill,precision=3]{0.034976}\,$\pm$\,\pgfmathprintnumber[fixed,fixed zerofill,precision=3]{0.021547} \\
    Data only
      & \pgfmathprintnumber[fixed,fixed zerofill,precision=3]{0.635307}\,$\pm$\,\pgfmathprintnumber[fixed,fixed zerofill,precision=3]{0.237221}
      & \pgfmathprintnumber[fixed,fixed zerofill,precision=3]{0.047483}\,$\pm$\,\pgfmathprintnumber[fixed,fixed zerofill,precision=3]{0.054934} \\
    \bottomrule
  \end{tabular}
\end{table}

\endgroup

Table~\ref{tab:vessels_moving_walls_losses_randphys_multi_motion} summarizes the reconstruction accuracy and physics consistency evaluated over the full cardiac cycle across all 30 validation cases and generated samples (five samples per case). The continuity guidance improved divergence residuals and slightly improved reconstruction accuracy. Conditioning on wall boundary conditions alone significantly improved accuracy and compliance with boundary conditions compared to unconditional generation. Data conditioning alone was highly effective in producing accurate reconstructions with smaller continuity residuals compared to physics-only conditioning. Conditioning on data, wall boundary conditions, and continuity together produced the most accurate results and the smallest divergence residuals.

\paragraph{Extrapolation to unseen wall motions}

\begin{figure}[htbp]
	\centering
	\includegraphics[width=0.98\linewidth]{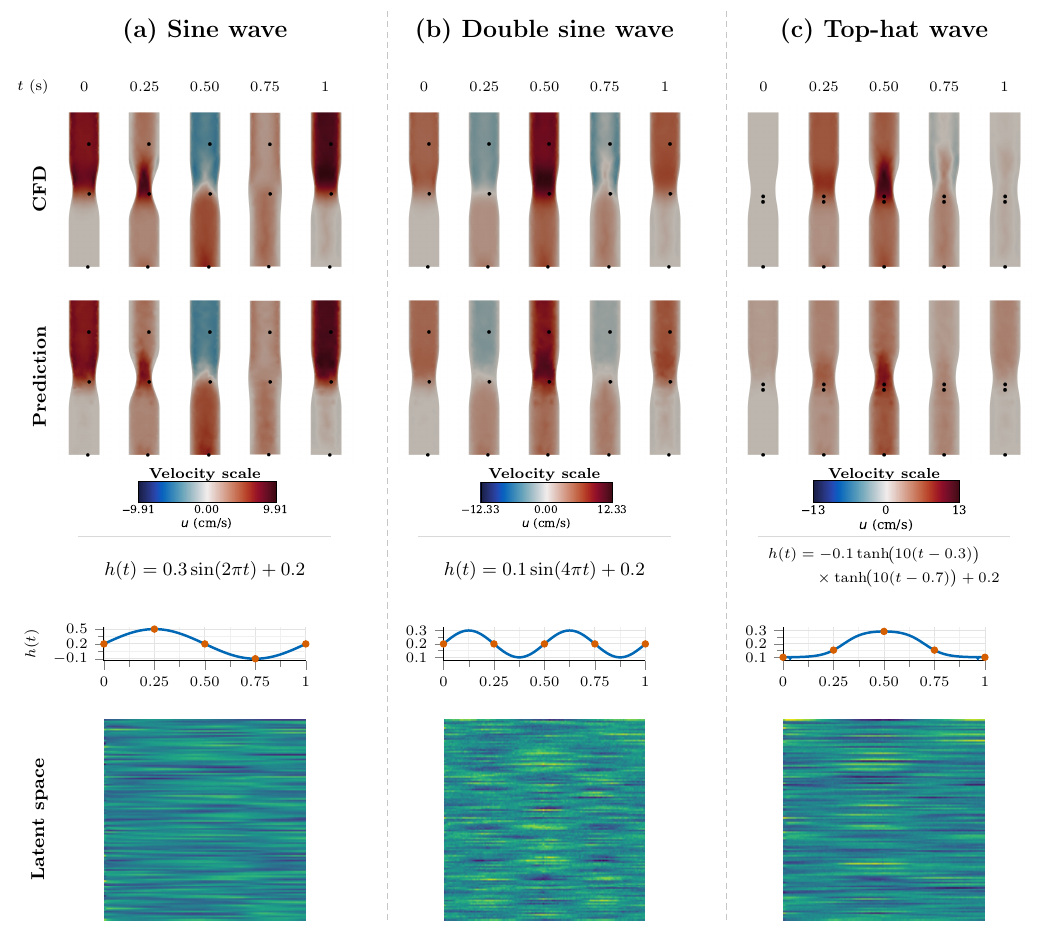}
	\caption{Reconstruction under in-distribution and unseen wall motions.
	Columns show (a) a one-period sine wave, (b) a two-period sine wave, and (c) a smooth top-hat wave. The upper rows compare the CFD axial velocity \(u\) with a generated sample at five times over the one-second cycle. The lower portion of each column shows the prescribed bump height \(h(t)\) and its generated latent representation; the latent time direction is aligned with the time axis of the motion plot. }
	\label{fig:moving_vessel_extrap}
\end{figure}

We consider a starting anatomy with a stenosis corresponding to $h_0 = 0.192$ cm, which slightly extrapolates beyond the training range of $h_0 \in [-0.2, 0.184]$ cm. Using this starting geometry, we compare three motion cases: one with the wall motion used in the training dataset and two wall-motion profiles not represented in the training dataset---a double-frequency sinusoidal motion and a smooth top-hat motion. The double-frequency sinusoidal motion has the same amplitude ($A=0.1$) as the training sinusoid but twice the frequency, while the smooth top-hat motion has a different functional form from the training sinusoid. Generation is jointly conditioned on sparse velocity measurements, the moving-wall boundary condition, and continuity.

Figure~\ref{fig:moving_vessel_extrap} compares the generated velocity fields with CFD, as well as the latent representations for the three wall-motion cases. For the in-distribution sine wave motion, the generated velocity field closely matches the CFD reference throughout the cycle, including the reversal of the axial velocity pattern as the localized constriction expands and contracts. In the double-sine case, the reconstructed field follows the two-cycle variation in wall height and reproduces the alternating high- and low-velocity states. In the top-hat case, it captures the elevated velocity near the most constricted state at \(t=0.5\) s and the lower velocities near the beginning and end of the cycle. In general, our model captures the dominant temporal response for both unseen motions, yet local differences from CFD are visible, particularly near the middle section of the vessels.

Interestingly, the latent representations generated for the in-distribution single-period sinusoidal motion exhibited temporal patterns consistent with those learned during training. In contrast, when guided by the unseen double-frequency sinusoidal and top-hat wall motions, the model generated latent representations with temporal structures corresponding to these new motion profiles. Specifically, the double-frequency case exhibited a denser, repeating pattern consistent with its higher oscillation frequency, while the top-hat case showed concentrated variations around the interval of maximum constriction. These results suggest that inference-time guidance can steer the diffusion model beyond the flow patterns represented in its training distribution. However, the latent representations for the unseen motions exhibited more noise than those generated for the training motion.

\paragraph{Conditional Generations with Random Inlet Flow Conditions}

\begin{figure}[htbp]
	\centering
	\includegraphics[width=0.98\linewidth]{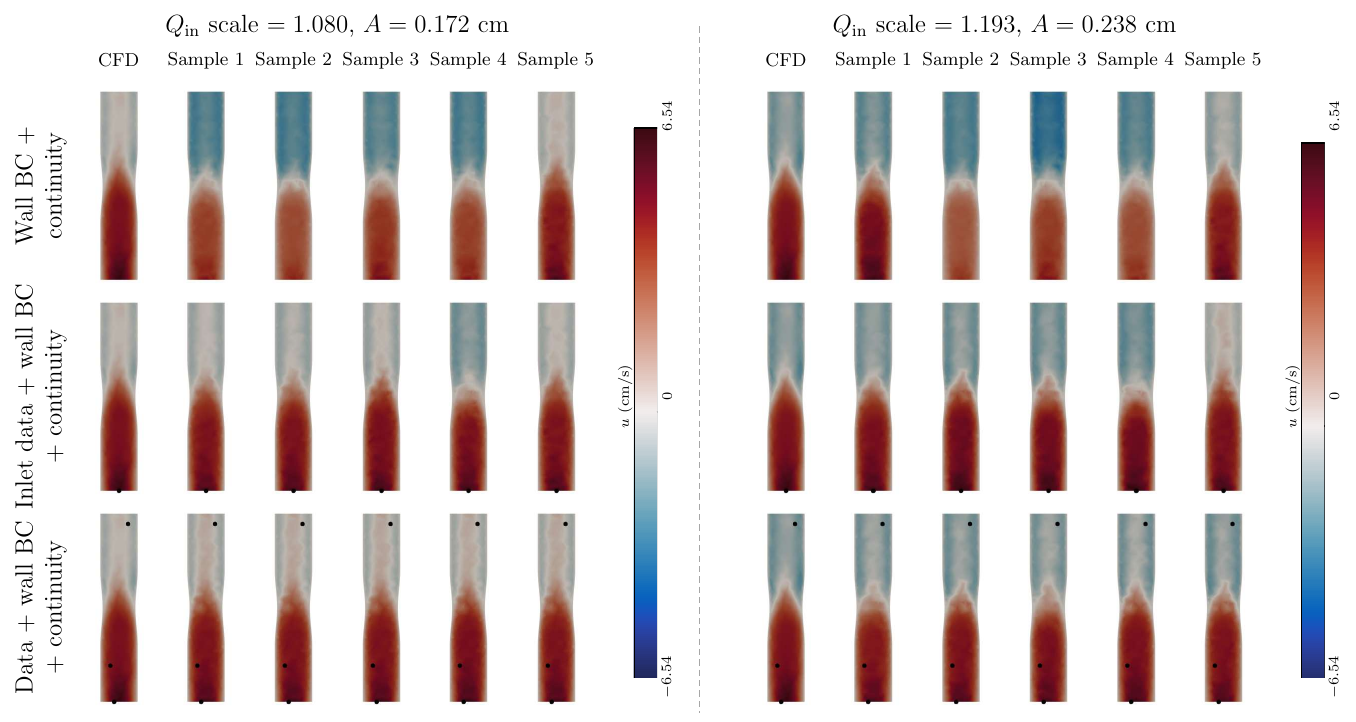}
	\caption{Generated-sample variability at $t=0.5$ s for two validation
	realizations that share the same starting geometry but have different
	inlet-flow scales and wall-motion amplitudes. Each conditioning row shows
	the CFD field and five generated samples.}
	\label{fig:moving_walls_rand_inlet_cases_samples}
\end{figure}

\begingroup

\begin{table}[htbp]
  \centering
  \caption{Full-cycle reconstruction accuracy for the
  multi-motion moving-vessel validation cases with randomized inlet inflow
  under selected conditioning configurations. Values are the mean $\pm$
  standard deviation across validation cases.}
  \label{tab:vessels_moving_walls_losses_randphys_multi_motion_rand_ale}

  \setlength{\tabcolsep}{4pt}
  \resizebox{\textwidth}{!}{%
  \begin{tabular}{lcccccc}
    \toprule
    & \multicolumn{3}{c}{Full-cycle RMSE (cm/s)}
    & \multicolumn{3}{c}{Full-cycle $R^2$} \\
    \cmidrule(lr){2-4}\cmidrule(lr){5-7}
    Condition & $u$ & $v$ & $w$ & $u$ & $v$ & $w$ \\
    \midrule
    Wall BC + continuity
      & \pgfmathprintnumber[fixed,fixed zerofill,precision=3]{0.406974}\,$\pm$\,\pgfmathprintnumber[fixed,fixed zerofill,precision=3]{0.155276}
      & \pgfmathprintnumber[fixed,fixed zerofill,precision=3]{0.097611}\,$\pm$\,\pgfmathprintnumber[fixed,fixed zerofill,precision=3]{0.016693}
      & \pgfmathprintnumber[fixed,fixed zerofill,precision=3]{0.096891}\,$\pm$\,\pgfmathprintnumber[fixed,fixed zerofill,precision=3]{0.016478}
      & \pgfmathprintnumber[fixed,fixed zerofill,precision=3]{0.905700}\,$\pm$\,\pgfmathprintnumber[fixed,fixed zerofill,precision=3]{0.072501}
      & \pgfmathprintnumber[fixed,fixed zerofill,precision=3]{0.834148}\,$\pm$\,\pgfmathprintnumber[fixed,fixed zerofill,precision=3]{0.043678}
      & \pgfmathprintnumber[fixed,fixed zerofill,precision=3]{0.838490}\,$\pm$\,\pgfmathprintnumber[fixed,fixed zerofill,precision=3]{0.040484} \\
    Inlet data + Wall BC + continuity
      & \pgfmathprintnumber[fixed,fixed zerofill,precision=3]{0.326912}\,$\pm$\,\pgfmathprintnumber[fixed,fixed zerofill,precision=3]{0.158184}
      & \pgfmathprintnumber[fixed,fixed zerofill,precision=3]{0.098697}\,$\pm$\,\pgfmathprintnumber[fixed,fixed zerofill,precision=3]{0.018210}
      & \pgfmathprintnumber[fixed,fixed zerofill,precision=3]{0.098367}\,$\pm$\,\pgfmathprintnumber[fixed,fixed zerofill,precision=3]{0.018215}
      & \pgfmathprintnumber[fixed,fixed zerofill,precision=3]{0.937047}\,$\pm$\,\pgfmathprintnumber[fixed,fixed zerofill,precision=3]{0.067550}
      & \pgfmathprintnumber[fixed,fixed zerofill,precision=3]{0.828880}\,$\pm$\,\pgfmathprintnumber[fixed,fixed zerofill,precision=3]{0.057446}
      & \pgfmathprintnumber[fixed,fixed zerofill,precision=3]{0.832017}\,$\pm$\,\pgfmathprintnumber[fixed,fixed zerofill,precision=3]{0.055398} \\
    Data + Wall BC + continuity
      & \pgfmathprintnumber[fixed,fixed zerofill,precision=3]{0.208903}\,$\pm$\,\pgfmathprintnumber[fixed,fixed zerofill,precision=3]{0.063898}
      & \pgfmathprintnumber[fixed,fixed zerofill,precision=3]{0.087627}\,$\pm$\,\pgfmathprintnumber[fixed,fixed zerofill,precision=3]{0.012821}
      & \pgfmathprintnumber[fixed,fixed zerofill,precision=3]{0.087605}\,$\pm$\,\pgfmathprintnumber[fixed,fixed zerofill,precision=3]{0.012586}
      & \pgfmathprintnumber[fixed,fixed zerofill,precision=3]{0.978178}\,$\pm$\,\pgfmathprintnumber[fixed,fixed zerofill,precision=3]{0.015603}
      & \pgfmathprintnumber[fixed,fixed zerofill,precision=3]{0.868534}\,$\pm$\,\pgfmathprintnumber[fixed,fixed zerofill,precision=3]{0.023541}
      & \pgfmathprintnumber[fixed,fixed zerofill,precision=3]{0.869695}\,$\pm$\,\pgfmathprintnumber[fixed,fixed zerofill,precision=3]{0.024948} \\
    \bottomrule
  \end{tabular}%
  }

\end{table}

\endgroup

When the inlet flow condition is unknown, the prescribed wall motion and physical constraints alone are insufficient to uniquely determine the flow field. Figure~\ref{fig:moving_walls_rand_inlet_cases_samples} shows generated flow fields for two validation cases with the same initial geometry but different inlet flow rates and wall-motion amplitudes. When conditioned only on wall boundary conditions and continuity, the generated samples exhibit substantial variability, reflecting uncertainty associated with the unknown inlet conditions. As inlet and additional interior velocity measurements are incorporated, the generated samples become less variable and converge toward the CFD reference, demonstrating how additional observations constrain the distribution of plausible flow fields. Table~\ref{tab:vessels_moving_walls_losses_randphys_multi_motion_rand_ale} further confirms that reconstruction accuracy improves as more measurements become available.

\subsection{Flow through deforming left ventricle anatomies}

The previous sections showed our framework's ability in generating flow fields for simple, idealized geometries. In this section, we further assess the framework's performance with a dataset of realistic left ventricle geometries sampled from a learned distribution of patient shapes.

\subsubsection{Experimental setup} 

\paragraph{Mesh generation and CFD simulations}

\begin{figure}[htbp]
    \centering
    \includegraphics[width=\textwidth]{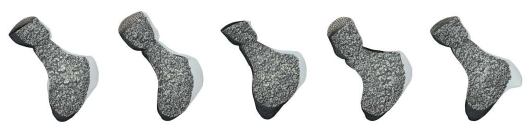}
    \caption{Example meshes of generated left ventricles. Also shown are the outlines of the LV geometries.}
    \label{fig:lv_mesh}
\end{figure}

We generated 108 left ventricular (LV) geometries using our previously developed SDF4CHD framework \cite{kong_sdf4chd_2024}, as illustrated in Appendix Figure~\ref{fig:sdf4chd_lv}. SDF4CHD learns a latent distribution of cardiac anatomy from patient-derived image segmentations, enabling the generation of new geometries by sampling latent codes and deforming a learned anatomical template. To incorporate cardiac motion, we applied a common sequence of motion codes learned from gated CT images of a patient to all generated anatomies. For each geometry, 10 cardiac phases were generated and interpolated to 1001 time steps over a 0.8-second cardiac cycle. The resulting volumetric meshes contained approximately 15,000 nodes and 85,000 elements. Representative LV meshes are shown in Figure~\ref{fig:lv_mesh}.

Flow simulations were performed using the ALE formulation of the incompressible Navier--Stokes equations, with prescribed LV wall motion and inlet and outlet boundary conditions provided by an implicitly coupled 3D--0D cardiovascular model adapted from~\cite{regazzoni_cardiac_2022}. The coupled model is illustrated in Appendix Figure~\ref{fig:3d0d_model}. Each simulation was run for five cardiac cycles (5,000 time steps) to reach a periodic steady state. Only the final cardiac cycle was retained for training.

\paragraph{Morphing to template} We use the anatomical template learned by SDF4CHD as the common template domain $\Omega_q$. The geometry-specific correspondence is obtained from the trained SDF4CHD neural ODE, with the physical-to-template mapping $\phi_{g,0}$ computed through backward integration and the inverse mapping $\psi_{g,0}$ through forward integration.

\paragraph{Training the generative framework} We randomly divide the 108 LV geometries into 86 training and 22 held-out test cases. For each geometry, we interpolate the flow fields over the cardiac cycle to 96 time snapshots and randomly sample 5,000 spatial points for CNF training. The CNF uses 96-dimensional latent codes and 96 hidden features and is trained for 17,000 epochs. The remaining architecture and optimization settings follow those used for the moving-vessel case. For LDM training, we randomly select nine geometries from the 86 CNF-training geometries for internal validation, leaving 77 geometries for diffusion training. Each LV latent trajectory is represented as a $96\times96$ single-channel image. Accordingly, the U-Net uses an image size of 96, a base channel width of 96, and channel multipliers of $(1,1,2,3,4)$. The LV LDM is trained for 500,000 optimization steps. All settings follow those used for the moving-vessel case.

\paragraph{Experiments and comparisons}

\begin{figure}[t]
	\centering
	\begin{subfigure}[t]{0.2\linewidth}
		\centering
		\includegraphics[width=\linewidth]{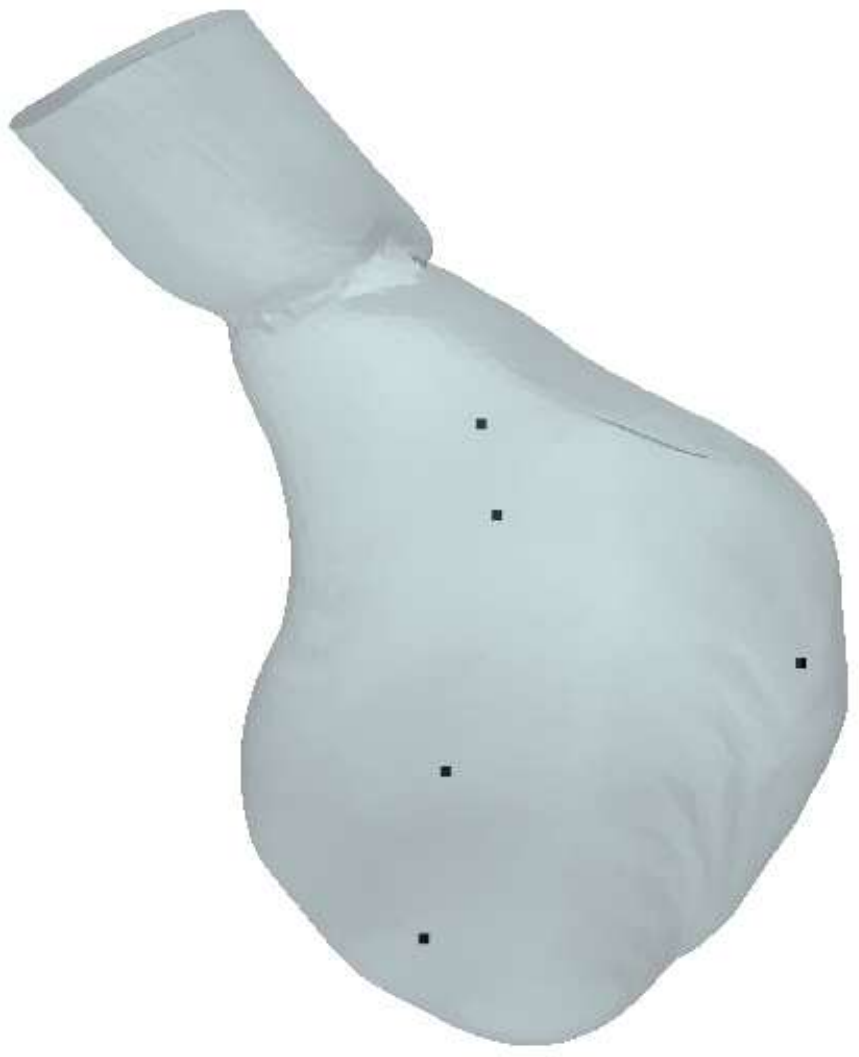}
		\caption{Five point sensors.}
		\label{subfig:lv_five_point_sensors}
	\end{subfigure}
	\hspace{0.035\linewidth}
	\begin{subfigure}[t]{0.2\linewidth}
		\centering
		\includegraphics[width=\linewidth]{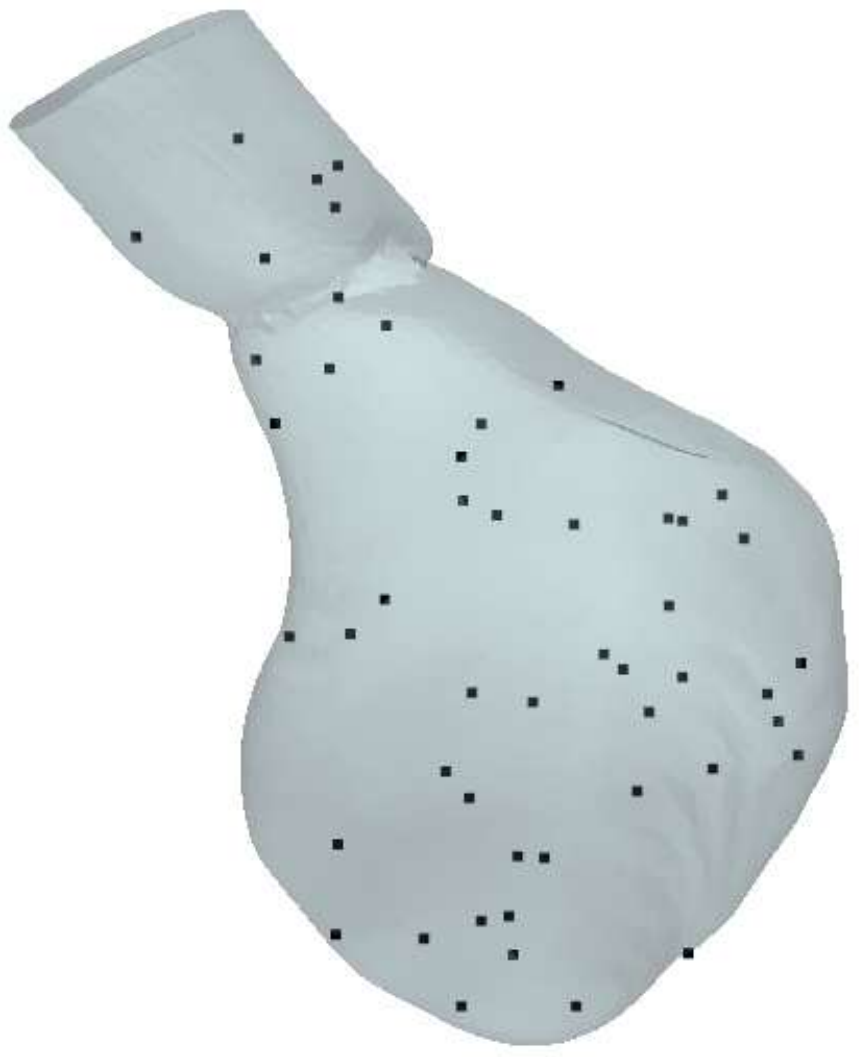}
		\caption{Fifty point sensors.}
		\label{subfig:lv_fifty_point_sensors}
	\end{subfigure}

	\vspace{0.5em}

	\begin{subfigure}[t]{0.9\linewidth}
		\centering
		\includegraphics[width=\linewidth]{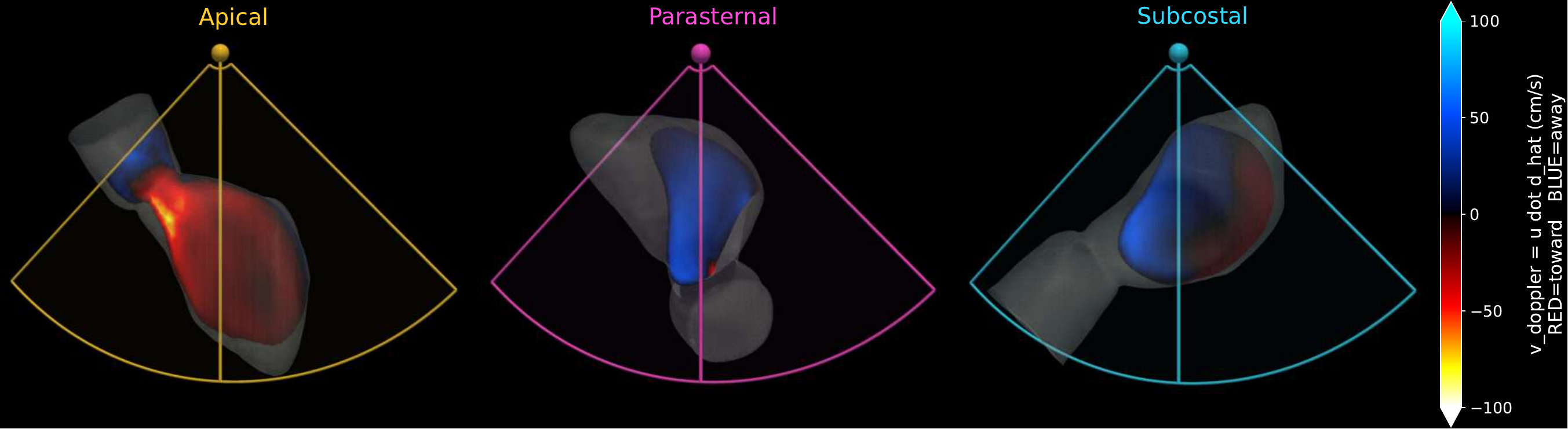}
		\caption{Color Doppler measurements at the apical, parasternal, and subcostal probe orientations.}
		\label{subfig:lv_color_doppler_signals}
	\end{subfigure}
	\caption{Conditional signals used for LV flow generation. The top row shows three-component velocity measurements at five and 50 point sensors distributed throughout the LV. The bottom row shows directional velocity measurements on three color Doppler slices through the LV anatomy.}
	\label{fig:lv_conditioning_signals}
\end{figure}

We evaluate the framework's performance in reconstructing flow fields in moving LV geometries using synthetic velocity measurements and physics guidance. We consider three measurement configurations: (1) five point sensors and (2) 50 point sensors distributed throughout the LV domain, with all three velocity components available at each sensor, and (3) synthetic Doppler measurements on three 2D slices corresponding to canonical ultrasound probe positions. The Doppler configuration represents a more clinically relevant setting, in which only the velocity component projected along the ultrasound beam direction is available. Representative sensor locations and synthetic Doppler measurements are shown in Figure~\ref{fig:lv_conditioning_signals}.

\subsubsection{Results}

\begin{figure}[htbp]
	\centering
	\includegraphics[width=\linewidth]{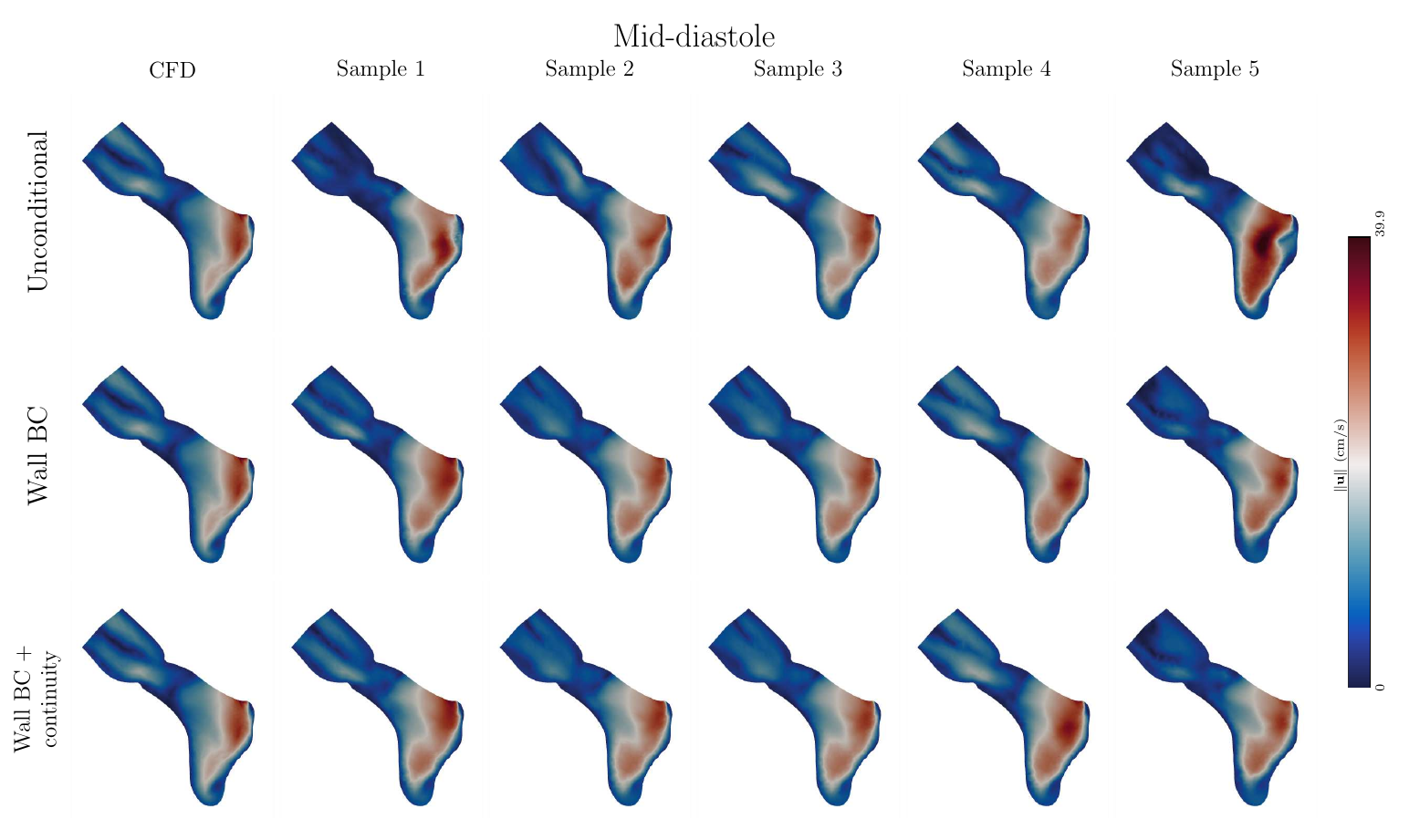}
	\caption{Generated flow fields in a left ventricle at mid-diastole under unconditional generation, wall boundary condition guidance, and combined wall boundary and continuity guidance. The generated flow fields are compared to the original CFD simulation.}
	\label{fig:lv_physics_conditioning}
\end{figure}

Figure~\ref{fig:lv_physics_conditioning} shows the effects of physics guidance on LV flow reconstruction at mid-diastole. Compared with unconditional generation, imposing moving-wall boundary conditions substantially reduces variability among generated samples and improves agreement with the CFD reference, recovering the dominant flow structures, including the mitral inflow jet and recirculating flow in the LV and aortic root. Adding continuity guidance produces relatively modest visual changes, although its benefits are reflected in the quantitative evaluation (Table~\ref{tab:lv_losses}).

\begingroup

\begin{table}[htbp]
  \centering
  \caption{Full-cycle reconstruction accuracy and physics residuals for 22
  held-out left-ventricular validation cases under different conditioning
  configurations. Values are the mean $\pm$ standard deviation across
  validation cases, with five generated samples per case.}
  \label{tab:lv_losses}

  \textbf{(a) Reconstruction accuracy}\par\smallskip
  \setlength{\tabcolsep}{4pt}
  \resizebox{\textwidth}{!}{%
  \begin{tabular}{lcccccc}
    \toprule
    & \multicolumn{3}{c}{Full-cycle RMSE (cm/s)}
    & \multicolumn{3}{c}{Full-cycle $R^2$} \\
    \cmidrule(lr){2-4}\cmidrule(lr){5-7}
    Condition & $u$ & $v$ & $w$ & $u$ & $v$ & $w$ \\
    \midrule
    Unconditional
      & \pgfmathprintnumber[fixed,fixed zerofill,precision=3]{6.729938}\,$\pm$\,\pgfmathprintnumber[fixed,fixed zerofill,precision=3]{1.905618}
      & \pgfmathprintnumber[fixed,fixed zerofill,precision=3]{4.792657}\,$\pm$\,\pgfmathprintnumber[fixed,fixed zerofill,precision=3]{0.930037}
      & \pgfmathprintnumber[fixed,fixed zerofill,precision=3]{7.209150}\,$\pm$\,\pgfmathprintnumber[fixed,fixed zerofill,precision=3]{1.719197}
      & \pgfmathprintnumber[fixed,fixed zerofill,precision=3]{0.722561}\,$\pm$\,\pgfmathprintnumber[fixed,fixed zerofill,precision=3]{0.108271}
      & \pgfmathprintnumber[fixed,fixed zerofill,precision=3]{0.533706}\,$\pm$\,\pgfmathprintnumber[fixed,fixed zerofill,precision=3]{0.143511}
      & \pgfmathprintnumber[fixed,fixed zerofill,precision=3]{0.624376}\,$\pm$\,\pgfmathprintnumber[fixed,fixed zerofill,precision=3]{0.139808} \\
    Wall BC
      & \pgfmathprintnumber[fixed,fixed zerofill,precision=3]{5.678698}\,$\pm$\,\pgfmathprintnumber[fixed,fixed zerofill,precision=3]{1.919432}
      & \pgfmathprintnumber[fixed,fixed zerofill,precision=3]{4.084982}\,$\pm$\,\pgfmathprintnumber[fixed,fixed zerofill,precision=3]{0.922956}
      & \pgfmathprintnumber[fixed,fixed zerofill,precision=3]{6.032630}\,$\pm$\,\pgfmathprintnumber[fixed,fixed zerofill,precision=3]{1.782436}
      & \pgfmathprintnumber[fixed,fixed zerofill,precision=3]{0.802954}\,$\pm$\,\pgfmathprintnumber[fixed,fixed zerofill,precision=3]{0.090348}
      & \pgfmathprintnumber[fixed,fixed zerofill,precision=3]{0.663180}\,$\pm$\,\pgfmathprintnumber[fixed,fixed zerofill,precision=3]{0.117428}
      & \pgfmathprintnumber[fixed,fixed zerofill,precision=3]{0.743715}\,$\pm$\,\pgfmathprintnumber[fixed,fixed zerofill,precision=3]{0.116087} \\
    Wall BC + continuity
      & \pgfmathprintnumber[fixed,fixed zerofill,precision=3]{5.562267}\,$\pm$\,\pgfmathprintnumber[fixed,fixed zerofill,precision=3]{1.885331}
      & \pgfmathprintnumber[fixed,fixed zerofill,precision=3]{4.043894}\,$\pm$\,\pgfmathprintnumber[fixed,fixed zerofill,precision=3]{0.936140}
      & \pgfmathprintnumber[fixed,fixed zerofill,precision=3]{5.949560}\,$\pm$\,\pgfmathprintnumber[fixed,fixed zerofill,precision=3]{1.781611}
      & \pgfmathprintnumber[fixed,fixed zerofill,precision=3]{0.810777}\,$\pm$\,\pgfmathprintnumber[fixed,fixed zerofill,precision=3]{0.085494}
      & \pgfmathprintnumber[fixed,fixed zerofill,precision=3]{0.668655}\,$\pm$\,\pgfmathprintnumber[fixed,fixed zerofill,precision=3]{0.118731}
      & \pgfmathprintnumber[fixed,fixed zerofill,precision=3]{0.753768}\,$\pm$\,\pgfmathprintnumber[fixed,fixed zerofill,precision=3]{0.111958} \\
    Data (5 sensors)
      & \pgfmathprintnumber[fixed,fixed zerofill,precision=3]{5.696787}\,$\pm$\,\pgfmathprintnumber[fixed,fixed zerofill,precision=3]{1.619943}
      & \pgfmathprintnumber[fixed,fixed zerofill,precision=3]{4.227180}\,$\pm$\,\pgfmathprintnumber[fixed,fixed zerofill,precision=3]{0.934835}
      & \pgfmathprintnumber[fixed,fixed zerofill,precision=3]{6.145882}\,$\pm$\,\pgfmathprintnumber[fixed,fixed zerofill,precision=3]{1.614418}
      & \pgfmathprintnumber[fixed,fixed zerofill,precision=3]{0.800271}\,$\pm$\,\pgfmathprintnumber[fixed,fixed zerofill,precision=3]{0.076510}
      & \pgfmathprintnumber[fixed,fixed zerofill,precision=3]{0.634839}\,$\pm$\,\pgfmathprintnumber[fixed,fixed zerofill,precision=3]{0.124090}
      & \pgfmathprintnumber[fixed,fixed zerofill,precision=3]{0.732837}\,$\pm$\,\pgfmathprintnumber[fixed,fixed zerofill,precision=3]{0.101495} \\
    Data (50 sensors)
      & \pgfmathprintnumber[fixed,fixed zerofill,precision=3]{4.192657}\,$\pm$\,\pgfmathprintnumber[fixed,fixed zerofill,precision=3]{1.214650}
      & \pgfmathprintnumber[fixed,fixed zerofill,precision=3]{3.363120}\,$\pm$\,\pgfmathprintnumber[fixed,fixed zerofill,precision=3]{0.739408}
      & \pgfmathprintnumber[fixed,fixed zerofill,precision=3]{4.365467}\,$\pm$\,\pgfmathprintnumber[fixed,fixed zerofill,precision=3]{1.239423}
      & \pgfmathprintnumber[fixed,fixed zerofill,precision=3]{0.901249}\,$\pm$\,\pgfmathprintnumber[fixed,fixed zerofill,precision=3]{0.033313}
      & \pgfmathprintnumber[fixed,fixed zerofill,precision=3]{0.781158}\,$\pm$\,\pgfmathprintnumber[fixed,fixed zerofill,precision=3]{0.070229}
      & \pgfmathprintnumber[fixed,fixed zerofill,precision=3]{0.878613}\,$\pm$\,\pgfmathprintnumber[fixed,fixed zerofill,precision=3]{0.047519} \\
    Data (50 sensors) + Wall BC + continuity
      & \pgfmathprintnumber[fixed,fixed zerofill,precision=3]{4.161194}\,$\pm$\,\pgfmathprintnumber[fixed,fixed zerofill,precision=3]{1.186108}
      & \pgfmathprintnumber[fixed,fixed zerofill,precision=3]{3.335799}\,$\pm$\,\pgfmathprintnumber[fixed,fixed zerofill,precision=3]{0.711324}
      & \pgfmathprintnumber[fixed,fixed zerofill,precision=3]{4.329288}\,$\pm$\,\pgfmathprintnumber[fixed,fixed zerofill,precision=3]{1.214664}
      & \pgfmathprintnumber[fixed,fixed zerofill,precision=3]{0.902062}\,$\pm$\,\pgfmathprintnumber[fixed,fixed zerofill,precision=3]{0.032120}
      & \pgfmathprintnumber[fixed,fixed zerofill,precision=3]{0.783580}\,$\pm$\,\pgfmathprintnumber[fixed,fixed zerofill,precision=3]{0.066784}
      & \pgfmathprintnumber[fixed,fixed zerofill,precision=3]{0.880704}\,$\pm$\,\pgfmathprintnumber[fixed,fixed zerofill,precision=3]{0.043785} \\
    Doppler
      & \pgfmathprintnumber[fixed,fixed zerofill,precision=3]{5.753425}\,$\pm$\,\pgfmathprintnumber[fixed,fixed zerofill,precision=3]{1.956358}
      & \pgfmathprintnumber[fixed,fixed zerofill,precision=3]{4.300992}\,$\pm$\,\pgfmathprintnumber[fixed,fixed zerofill,precision=3]{1.024286}
      & \pgfmathprintnumber[fixed,fixed zerofill,precision=3]{6.254576}\,$\pm$\,\pgfmathprintnumber[fixed,fixed zerofill,precision=3]{2.059551}
      & \pgfmathprintnumber[fixed,fixed zerofill,precision=3]{0.797295}\,$\pm$\,\pgfmathprintnumber[fixed,fixed zerofill,precision=3]{0.093865}
      & \pgfmathprintnumber[fixed,fixed zerofill,precision=3]{0.622675}\,$\pm$\,\pgfmathprintnumber[fixed,fixed zerofill,precision=3]{0.138656}
      & \pgfmathprintnumber[fixed,fixed zerofill,precision=3]{0.720077}\,$\pm$\,\pgfmathprintnumber[fixed,fixed zerofill,precision=3]{0.141770} \\
    Doppler + Wall BC + continuity
      & \pgfmathprintnumber[fixed,fixed zerofill,precision=3]{5.404664}\,$\pm$\,\pgfmathprintnumber[fixed,fixed zerofill,precision=3]{1.897505}
      & \pgfmathprintnumber[fixed,fixed zerofill,precision=3]{3.993184}\,$\pm$\,\pgfmathprintnumber[fixed,fixed zerofill,precision=3]{0.980350}
      & \pgfmathprintnumber[fixed,fixed zerofill,precision=3]{5.818025}\,$\pm$\,\pgfmathprintnumber[fixed,fixed zerofill,precision=3]{1.787716}
      & \pgfmathprintnumber[fixed,fixed zerofill,precision=3]{0.820949}\,$\pm$\,\pgfmathprintnumber[fixed,fixed zerofill,precision=3]{0.084228}
      & \pgfmathprintnumber[fixed,fixed zerofill,precision=3]{0.674492}\,$\pm$\,\pgfmathprintnumber[fixed,fixed zerofill,precision=3]{0.123127}
      & \pgfmathprintnumber[fixed,fixed zerofill,precision=3]{0.761051}\,$\pm$\,\pgfmathprintnumber[fixed,fixed zerofill,precision=3]{0.113917} \\
    \bottomrule
  \end{tabular}%
  }

  \medskip
  \textbf{(b) Physics residuals}\par\smallskip
  \footnotesize
  \begin{tabular}{lcc}
    \toprule
    Condition & Continuity RMS (s$^{-1}$) & Wall BC RMS (cm/s) \\
    \midrule
    CFD reference
      & \pgfmathprintnumber[fixed,fixed zerofill,precision=3]{4.3987527909090911}\,$\pm$\,\pgfmathprintnumber[fixed,fixed zerofill,precision=3]{2.3173153173817731}
      & --- \\
    Unconditional
      & \pgfmathprintnumber[fixed,fixed zerofill,precision=3]{14.977943}\,$\pm$\,\pgfmathprintnumber[fixed,fixed zerofill,precision=3]{3.060089}
      & \pgfmathprintnumber[fixed,fixed zerofill,precision=3]{2.434507}\,$\pm$\,\pgfmathprintnumber[fixed,fixed zerofill,precision=3]{0.578435} \\
    Wall BC
      & \pgfmathprintnumber[fixed,fixed zerofill,precision=3]{12.616436}\,$\pm$\,\pgfmathprintnumber[fixed,fixed zerofill,precision=3]{2.615989}
      & \pgfmathprintnumber[fixed,fixed zerofill,precision=3]{1.886358}\,$\pm$\,\pgfmathprintnumber[fixed,fixed zerofill,precision=3]{0.334513} \\
    Wall BC + continuity
      & \pgfmathprintnumber[fixed,fixed zerofill,precision=3]{12.244787}\,$\pm$\,\pgfmathprintnumber[fixed,fixed zerofill,precision=3]{2.619100}
      & \pgfmathprintnumber[fixed,fixed zerofill,precision=3]{1.893799}\,$\pm$\,\pgfmathprintnumber[fixed,fixed zerofill,precision=3]{0.347288} \\
    Data (5 sensors)
      & \pgfmathprintnumber[fixed,fixed zerofill,precision=3]{14.307360}\,$\pm$\,\pgfmathprintnumber[fixed,fixed zerofill,precision=3]{4.204903}
      & \pgfmathprintnumber[fixed,fixed zerofill,precision=3]{2.371064}\,$\pm$\,\pgfmathprintnumber[fixed,fixed zerofill,precision=3]{0.831966} \\
    Data (50 sensors)
      & \pgfmathprintnumber[fixed,fixed zerofill,precision=3]{12.629230}\,$\pm$\,\pgfmathprintnumber[fixed,fixed zerofill,precision=3]{3.993824}
      & \pgfmathprintnumber[fixed,fixed zerofill,precision=3]{2.432454}\,$\pm$\,\pgfmathprintnumber[fixed,fixed zerofill,precision=3]{1.017635} \\
    Data (50 sensors) + Wall BC + continuity
      & \pgfmathprintnumber[fixed,fixed zerofill,precision=3]{12.308253}\,$\pm$\,\pgfmathprintnumber[fixed,fixed zerofill,precision=3]{3.927622}
      & \pgfmathprintnumber[fixed,fixed zerofill,precision=3]{2.204675}\,$\pm$\,\pgfmathprintnumber[fixed,fixed zerofill,precision=3]{0.753784} \\
    Doppler
      & \pgfmathprintnumber[fixed,fixed zerofill,precision=3]{13.571375}\,$\pm$\,\pgfmathprintnumber[fixed,fixed zerofill,precision=3]{3.552781}
      & \pgfmathprintnumber[fixed,fixed zerofill,precision=3]{2.192290}\,$\pm$\,\pgfmathprintnumber[fixed,fixed zerofill,precision=3]{0.591159} \\
    Doppler + Wall BC + continuity
      & \pgfmathprintnumber[fixed,fixed zerofill,precision=3]{12.457626}\,$\pm$\,\pgfmathprintnumber[fixed,fixed zerofill,precision=3]{2.663226}
      & \pgfmathprintnumber[fixed,fixed zerofill,precision=3]{1.888724}\,$\pm$\,\pgfmathprintnumber[fixed,fixed zerofill,precision=3]{0.381093} \\
    \bottomrule
  \end{tabular}
\end{table}

\endgroup

\begin{figure}[htbp]
	\centering
	\includegraphics[width=\linewidth]{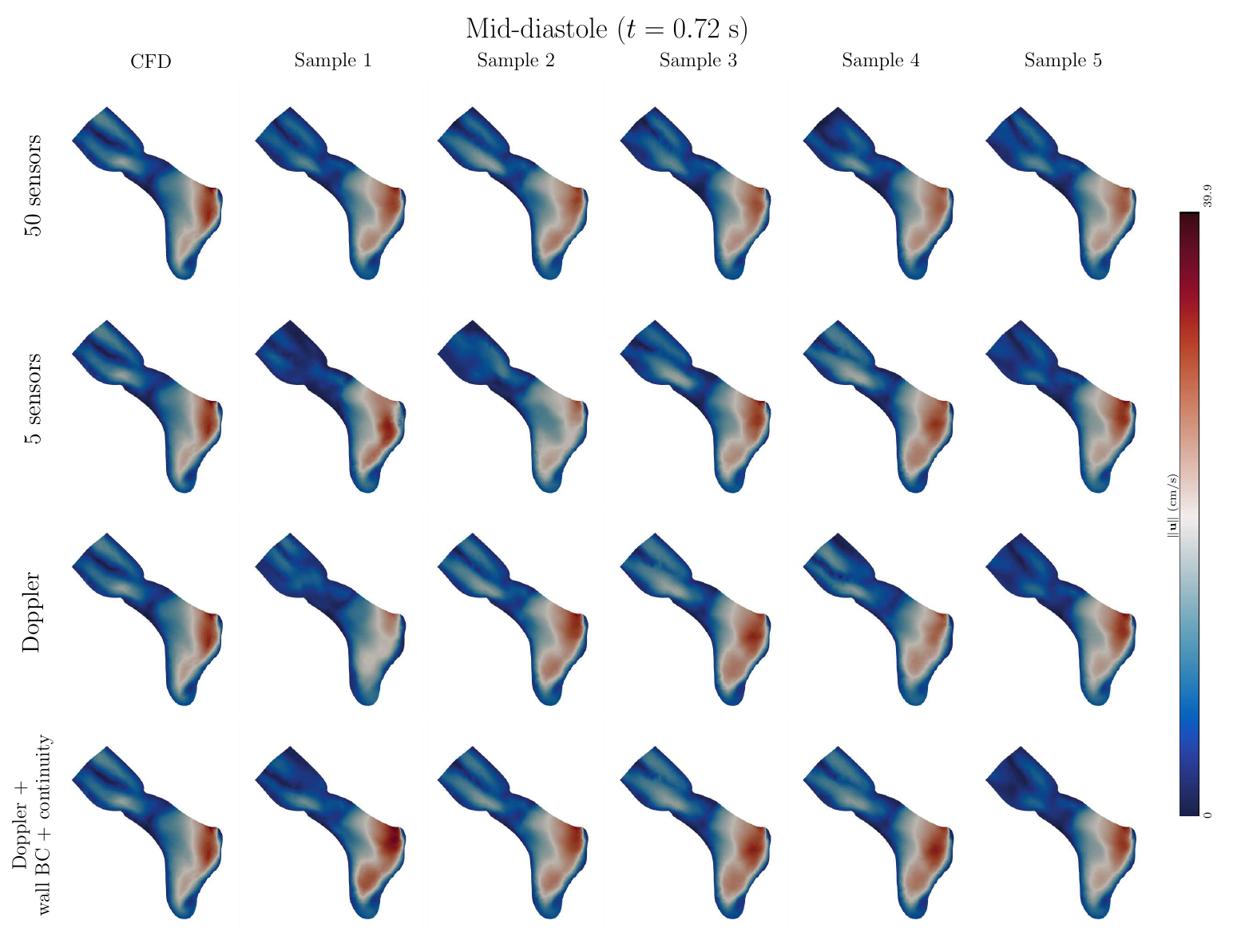}
	\caption{Generated flow fields in a left ventricle at mid-diastole under 50 sensor measurements, 5 sensor measurements, Doppler conditioning, and Doppler conditioning combined with physics guidance. The generated flow fields are compared to the original CFD simulation.}
	\label{fig:lv_data_conditioning}
\end{figure}

\begin{figure}[htbp]
	\centering
	\includegraphics[width=\linewidth]{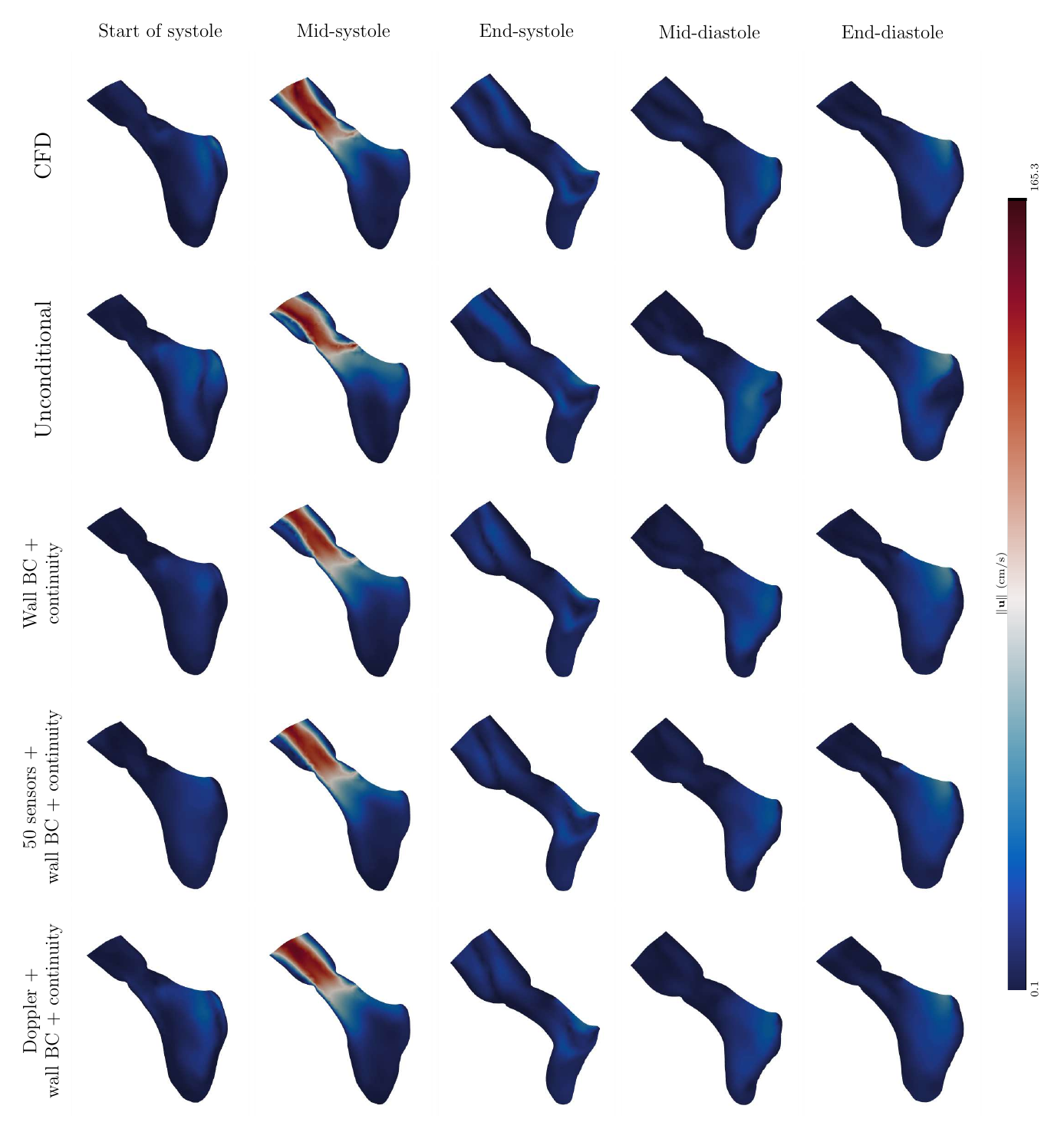}
	\caption{Generated flow fields in a left ventricle over an entire cardiac cycle under unconditional generation, physics condition guidance, and physics condition guidance with 50 sensors or doppler guidance. The generated flow fields are compared to the original CFD simulation.}
	\label{fig:lv_cardiac_cycle}
\end{figure}

Figure~\ref{fig:lv_data_conditioning} demonstrates the effects of measurement guidance. With 50 point sensors, the generated flow fields closely match the CFD reference with limited variability, whereas reducing the number of sensors to five leads to greater reconstruction errors while preserving the dominant flow patterns. Doppler conditioning provides less complete information, as only one velocity component is measured along each ultrasound beam. Nevertheless, combining Doppler measurements with wall boundary conditions and continuity guidance improves reconstruction accuracy. Figure~\ref{fig:lv_cardiac_cycle} further demonstrates that the framework captures the temporal evolution of the dominant flow structures throughout the cardiac cycle, including systolic outflow and diastolic filling.

These observations are supported by the quantitative results in Table~\ref{tab:lv_losses}, which reports full-cycle reconstruction accuracy and physics residuals across the 22 held-out LV anatomies. All conditioning strategies improve reconstruction accuracy relative to unconditional generation. Combining velocity measurements with wall boundary conditions and continuity guidance generally provides the best reconstruction accuracy while reducing physics residuals.

\FloatBarrier
\section{Discussion}

The objective of this study is to develop an efficient approach for reconstructing flow fields in deforming cardiovascular domains, particularly when only sparse or uncertain velocity measurements are available. To achieve this, we developed a physics-informed generative framework that employs a diffusion model to learn a prior distribution of latent flow fields on a common template space. This framework then generates distributions of flow fields within specified moving anatomies, conditioned on available measurements and physics constraints. 

Across all experimental cases, our framework consistently generated flow fields that closely matched the CFD reference solutions within the prescribed anatomies when sufficient conditioning information was available. In stationary vessels, continuity guidance effectively steered the generated flow fields toward the corresponding CFD reference solutions. In moving vessels and LV domains, enforcing wall boundary conditions was particularly important, as domain motion was a major source of flow variability, whereas the additional benefit of continuity guidance was less pronounced. We also observed that measurement-based conditioning generally constrained the generated flow fields more effectively than physics-based guidance alone. One possible explanation is that wall boundary conditions constrain velocities only at the domain boundaries, while continuity restricts the admissible flow fields without uniquely determining the interior velocity distribution. In contrast, velocity measurements directly constrain the flow within the domain, helping distinguish among solutions that may otherwise satisfy the same physical constraints. Even sparse measurements substantially improved reconstruction accuracy, with further improvements observed as more measurements became available, as demonstrated in the LV case.

We compared two approaches to representing flow fields across different geometries: a template-based representation that maps all geometries to a common template space, and a no-template representation that directly represents flow fields in their physical coordinates. As shown in Figure~\ref{fig:stationary_vessel_losses_physical}, the no-template approach can generate physically plausible flow fields under continuity guidance, but these fields may correspond to different anatomies rather than the target anatomy. This is because the latent representations learned by the CNF jointly encode anatomical geometry and the corresponding flow information, without explicit control over the target anatomy. Although this capability may be valuable for generating flow fields across a distribution of anatomies, it is insufficient when the objective is to reconstruct flow within a specific patient anatomy. In contrast, the template-based approach deliberately transforms flow fields into a common template space, providing explicit control over the anatomy in which flow is reconstructed. Although the transformed flow fields are not physically consistent in template space, physical consistency can be effectively encouraged through guidance evaluated in the physical domain.

An interesting finding is that inference-time guidance enables the model to reconstruct flow fields corresponding to wall motions not represented in the training dataset. This suggests that the generative model is not strictly limited to reproducing flow patterns within the training distribution, as guidance can steer the generation process toward solutions that better satisfy the imposed observations, potentially extending beyond high-probability regions of the learned prior~\cite{chidambaram_what_2024}. Nevertheless, the reconstructed fields primarily captured the dominant flow features and exhibited larger local errors than in-distribution reconstructions. Broader coverage of wall motions during training may therefore improve reconstruction accuracy under unseen conditions.

Reconstruction accuracy was lower for the more complex LV case than for the moving-vessel cases, with $R^2$ values below those reported by the PINN-based approach of Wong et al.~\cite{wong_3d_2025}. However, the two approaches use substantially different measurement configurations. While Wong et al. use time-resolved 3D Doppler velocity measurements, our framework conditions on Doppler measurements from only three 2D slices, providing considerably less information about the volumetric flow field. Furthermore, our pretrained model can reconstruct flow fields in unseen geometries without retraining, whereas the PINN-based approach requires case-specific optimization. One potential source of reconstruction error is the approximation of physics-based guidance. Due to memory constraints, the continuity and wall boundary-condition losses are evaluated at randomly sampled points rather than over the entire domain at each diffusion step, introducing sampling variability and errors into the estimated guidance gradients. These approximate gradients may not always align with the measurement-based guidance, potentially limiting reconstruction accuracy. Moreover, although physics-based guidance reduces the physical constraint residuals, the constraints may not be fully satisfied throughout the domain. More accurate evaluation of physics-based guidance could therefore further improve reconstruction accuracy.

A notable advantage of generative models is their ability to reconstruct distributions representing plausible flow fields, thereby capturing uncertainty given partial information. In our study, we designed a randomized-inlet moving-vessel experiment to evaluate the framework's ability to capture uncertainty arising from unknown inlet conditions. In this experiment, the anatomy and wall motion are specified through the moving-wall boundary condition, while the inlet flow remains unknown. Consequently, variability among generated samples conditioned on the wall boundary condition and continuity reflects alternative flow fields associated with genuinely uncertain inlet conditions. As additional inlet or interior measurements are incorporated, the reduction in variability among generated samples indicates a corresponding reduction in uncertainty. This interpretation differs from unconditional generation in the other experiments, where samples are drawn from a prior distribution of flow conditions mapped onto a template space. Because the target anatomy is already known in those cases, variation among unconditional samples should not be interpreted as uncertainty about the target flow. Although the randomized-inlet experiment demonstrates conditional uncertainty reduction, we have not established that the resulting distributions are statistically calibrated. Future work will evaluate empirical coverage against CFD or experimental reference ensembles to assess the reliability of the uncertainty estimates. 

In practice, flow measurements are also subject to noise and uncertainty. Although we treated the measurements as deterministic in this study, with both point sensor and synthetic Doppler measurements extracted directly from CFD solutions, measurement uncertainty could be incorporated into the generative framework through the guidance formulation~\cite{chung_diffusion_2023}. Specifically, the weights applied to the measurement-based score corrections control how strongly the generated flow fields are constrained by the observations and can be related to the assumed measurement uncertainty. In this study, these weights were tuned to improve reconstruction accuracy relative to the CFD reference solutions. In clinical applications, the guidance weights could instead be informed by the estimated measurement uncertainties. However, uncertainty in the generated flow distributions may also arise from limitations of the learned model and approximate guidance, which cannot necessarily be distinguished from uncertainty due to incomplete or noisy measurements. Future work will therefore investigate the effects of measurement noise and methods for distinguishing measurement-related uncertainty from variability introduced by the learned model and approximate guidance.

Quantifying full-field flow patterns in deforming cardiovascular domains can provide valuable information for cardiovascular disease diagnosis and treatment planning. However, current clinical practice often relies on partial velocity measurements from Doppler ultrasound. Although our framework has only been evaluated using synthetic anatomies and simulated flow data, it has the potential to enable full-field flow reconstruction in patient-specific anatomies using both the anatomy and the sparse flow measurements derived from clinical imaging. Specifically, existing machine learning approaches can estimate time-varying cardiac anatomy and motion from multi-view echocardiography~\cite{liu_echo4dir_2027}, which could provide the geometric and motion information required by our framework. Alternatively, CT or MRI could provide more detailed anatomical information~\cite{kong_deep-learning_2021,kong_learning_2023,kong_image-based_2026}, while echocardiography provides cardiac motion and Doppler velocity measurements for conditioning the flow reconstruction. However, combining information from different imaging modalities requires addressing potential mismatches in anatomy and motion due to differences in acquisition timing, physiological conditions, and image registration. Future work could also investigate propagating uncertainty in image-derived anatomy and motion through the generative framework by sampling plausible anatomical reconstructions and their corresponding flow distributions.

\section{Conclusion}

We developed CardioFlowGen, a physics-informed generative framework for probabilistic reconstruction of spatiotemporal flow fields in moving and anatomically varying domains. By representing flow fields on a common template and incorporating geometry-specific measurements and physical constraints through inference-time guidance, the framework enables reconstruction across different anatomies and wall motions using a single pretrained model without retraining. Experiments in stationary and deforming vessels and anatomically realistic moving left ventricles demonstrate the benefits of the common-template representation and the effectiveness of measurement and physics guidance in improving reconstruction accuracy and consistency with physical constraints while reducing variability among generated samples. We further demonstrated that inference-time guidance enables reconstruction under unseen wall motions and reduces uncertainty associated with unknown inlet conditions as additional measurements become available. In the LV experiments, the framework reproduced dominant intracardiac flow patterns across held-out anatomies using sparse velocity measurements and synthetic Doppler observations. This framework demonstrates the potential of physics-informed generative modeling to reconstruct cardiovascular flow fields while accounting for uncertainty arising from incomplete measurements and unknown boundary conditions. Future work will focus on accounting for realistic measurement uncertainties, expanding the range of cardiac motion patterns, and validating the framework using clinical imaging data.

\section*{Acknowledgments}
This work was supported in part by the National Institutes of Health (NIH) under award R01HL192617.

\bibliographystyle{plain}
\bibliography{references}

@inproceedings{sitzmann_implicit_2020,
  title={Implicit Neural Representations with Periodic Activation Functions},
  author = {Sitzmann, Vincent and Martel, Julien N. P. and Bergman, Alexander W. and Lindell, David B. and Wetzstein, Gordon},
  booktitle={Advances in Neural Information Processing Systems},
  volume={33},
  pages={7462--7473},
  url={https://proceedings.neurips.cc/paper/2020/hash/53c04118df112c13a8c34b38343b9c10-Abstract.html},
  year={2020}
}

@inproceedings{
song2021scorebased,
title={Score-Based Generative Modeling through Stochastic Differential Equations},
author={Yang Song and Jascha Sohl-Dickstein and Diederik P Kingma and Abhishek Kumar and Stefano Ermon and Ben Poole},
booktitle={International Conference on Learning Representations},
year={2021},
url={https://openreview.net/forum?id=PxTIG12RRHS}
}

@inproceedings{tancik_fourier_2020,
	title = {Fourier {Features} {Let} {Networks} {Learn} {High} {Frequency} {Functions} in {Low} {Dimensional} {Domains}},
	volume = {33},
	url = {https://proceedings.neurips.cc/paper_files/paper/2020/file/55053683268957697aa39fba6f231c68-Paper.pdf},
	booktitle = {Advances in {Neural} {Information} {Processing} {Systems}},
	publisher = {Curran Associates, Inc.},
	author = {Tancik, Matthew and Srinivasan, Pratul and Mildenhall, Ben and Fridovich-Keil, Sara and Raghavan, Nithin and Singhal, Utkarsh and Ramamoorthi, Ravi and Barron, Jonathan and Ng, Ren},
	editor = {Larochelle, H. and Ranzato, M. and Hadsell, R. and Balcan, M. F. and Lin, H.},
	year = {2020},
	pages = {7537--7547},
}

@inproceedings{perez_film_2018,
  title={{FiLM}: Visual Reasoning with a General Conditioning Layer},
  author={Perez, Ethan and Strub, Florian and de Vries, Harm and Dumoulin, Vincent and Courville, Aaron},
  booktitle={Proceedings of the AAAI Conference on Artificial Intelligence},
  volume={32},
  year={2018},
  doi={10.1609/aaai.v32i1.11671}
}

@article{shu_physics_informed_2023,
  title   = {A physics-informed diffusion model for high-fidelity flow field reconstruction},
  author  = {Shu, Dule and Li, Zijie and Barati Farimani, Amir},
  journal = {Journal of Computational Physics},
  volume  = {478},
  pages   = {111972},
  year    = {2023},
  doi     = {10.1016/j.jcp.2023.111972}
}

@inproceedings{ho_denoising_2020,
  title={Denoising Diffusion Probabilistic Models},
  author={Ho, Jonathan and Jain, Ajay N. and Abbeel, Pieter},
  booktitle={Advances in Neural Information Processing Systems},
  volume={33},
  pages={6840--6851},
  url={https://proceedings.neurips.cc/paper/2020/hash/4c5bcfec8584af0d967f1ab10179ca4b-Abstract.html},
  year={2020}
}

@inproceedings{chung_diffusion_2023,
  title={Diffusion Posterior Sampling for General Noisy Inverse Problems},
  author={Chung, Hyungjin and Kim, Jeongsol and McCann, Michael T. and Klasky, Marc L. and Ye, Jong Chul},
  booktitle={International Conference on Learning Representations},
  year={2023}
}

@article{si_tetgen_2015,
	title = {{TetGen}, a {Delaunay}-{Based} {Quality} {Tetrahedral} {Mesh} {Generator}},
	volume = {41},
	issn = {0098-3500},
	url = {https://dl.acm.org/doi/10.1145/2629697},
	doi = {10.1145/2629697},
	number = {2},
	urldate = {2026-05-22},
	journal = {ACM Transactions on Mathematical Software (TOMS)},
	author = {Si, Hang},
	month = feb,
	year = {2015},
	pages = {11:1--11:36},
}

@misc{codoni2026svmultiphysicsfiniteelementbasedsolver,
      title={svMultiPhysics: a finite element-based solver for cardiovascular simulations},
      author={Sujal Dave and David Codoni and Javiera Jilberto and Michele Bucelli and Aaron L. Brown and Divya Adil and Zachary A. Sexton and Bahetihazi Maidu and Han Zhao and David W. Parker and Nathalie D'Amours and Martin R. Pfaller and Shawn C. Shadden and Charles A. Taylor and Alison L. Marsden},
      year={2026},
      eprint={2607.19631},
      archivePrefix={arXiv},
      primaryClass={physics.flu-dyn},
      doi={10.48550/arXiv.2607.19631},
      url={https://arxiv.org/abs/2607.19631},
}

@article{vedula_method_2017,
	title = {A method to quantify mechanobiologic forces during zebrafish cardiac development using 4-{D} light sheet imaging and computational modeling},
	volume = {13},
	issn = {1553-7358},
	url = {https://journals.plos.org/ploscompbiol/article?id=10.1371/journal.pcbi.1005828},
	doi = {10.1371/journal.pcbi.1005828},
	language = {en},
	number = {10},
	urldate = {2025-09-08},
	journal = {PLOS Computational Biology},
	author = {Vedula, Vijay and Lee, Juhyun and Xu, Hao and Kuo, C.-C. Jay and Hsiai, Tzung K. and Marsden, Alison L.},
	month = oct,
	year = {2017},
	note = {Publisher: Public Library of Science},
	pages = {e1005828},
}

@article{kong_sdf4chd_2024,
	title = {{SDF4CHD}: {Generative} modeling of cardiac anatomies with congenital heart defects},
	volume = {97},
	issn = {13618415},
	shorttitle = {{SDF4CHD}},
	url = {https://linkinghub.elsevier.com/retrieve/pii/S1361841524002184},
	doi = {10.1016/j.media.2024.103293},
	language = {en},
	urldate = {2025-09-18},
	journal = {Medical Image Analysis},
	author = {Kong, Fanwei and Stocker, Sascha and Choi, Perry S. and Ma, Michael and Ennis, Daniel B. and Marsden, Alison L.},
	month = oct,
	year = {2024},
	pages = {103293},
}

@article{regazzoni_cardiac_2022,
	title = {A cardiac electromechanical model coupled with a lumped-parameter model for closed-loop blood circulation},
	volume = {457},
	issn = {0021-9991},
	url = {https://www.sciencedirect.com/science/article/pii/S0021999122001450},
	doi = {10.1016/j.jcp.2022.111083},
	urldate = {2025-09-17},
	journal = {Journal of Computational Physics},
	author = {Regazzoni, F. and Salvador, M. and Africa, P. C. and Fedele, M. and Dedè, L. and Quarteroni, A.},
	month = may,
	year = {2022},
	pages = {111083},
}

@article{motiwale_neural_2024,
	title = {A neural network finite element approach for high speed cardiac mechanics simulations},
	volume = {427},
	issn = {0045-7825},
	url = {https://www.sciencedirect.com/science/article/pii/S0045782524003165},
	doi = {10.1016/j.cma.2024.117060},
	urldate = {2026-09-16},
	journal = {Computer Methods in Applied Mechanics and Engineering},
	author = {Motiwale, Shruti and Zhang, Wenbo and Feldmeier, Reese and Sacks, Michael S.},
	month = jul,
	year = {2024},
	pages = {117060},
}

@article{regazzoni_machine_2022,
	title = {A machine learning method for real-time numerical simulations of cardiac electromechanics},
	volume = {393},
	issn = {0045-7825},
	url = {https://www.sciencedirect.com/science/article/pii/S004578252200144X},
	doi = {10.1016/j.cma.2022.114825},
	urldate = {2026-09-16},
	journal = {Computer Methods in Applied Mechanics and Engineering},
	author = {Regazzoni, F. and Salvador, M. and Dede’, L. and Quarteroni, A.},
	month = apr,
	year = {2022},
	pages = {114825},
}

@article{pegolotti_learning_2024,
	title = {Learning reduced-order models for cardiovascular simulations with graph neural networks},
	volume = {168},
	issn = {0010-4825},
	url = {https://www.sciencedirect.com/science/article/pii/S0010482523011411},
	doi = {10.1016/j.compbiomed.2023.107676},
	urldate = {2026-09-16},
	journal = {Computers in Biology and Medicine},
	author = {Pegolotti, Luca and Pfaller, Martin R. and Rubio, Natalia L. and Ding, Ke and Brugarolas Brufau, Rita and Darve, Eric and Marsden, Alison L.},
	month = jan,
	year = {2024},
	pages = {107676},
}

@article{martinez_full-field_2026,
	title = {Full-field surrogate modeling of cardiac electrophysiology encoding geometric variability},
	volume = {448},
	issn = {0045-7825},
	url = {https://www.sciencedirect.com/science/article/pii/S0045782525007169},
	doi = {10.1016/j.cma.2025.118444},
	urldate = {2026-09-16},
	journal = {Computer Methods in Applied Mechanics and Engineering},
	author = {Martinez, Elena Sabdy and Moscoloni, Beatrice and Salvador, Matteo and Kong, Fanwei and Peirlinck, Mathias and Marsden, Alison Lesley},
	month = jan,
	year = {2026},
	pages = {118444},
}

@article{salvador_digital_nodate,
	title = {Digital twinning of cardiac electrophysiology for congenital heart disease},
	volume = {21},
	issn = {1742-5689},
	url = {https://pmc.ncbi.nlm.nih.gov/articles/PMC11285762/},
	doi = {10.1098/rsif.2023.0729},
	number = {215},
	urldate = {2026-09-16},
	journal = {Journal of the Royal Society Interface},
	author = {Salvador, Matteo and Kong, Fanwei and Peirlinck, Mathias and Parker, David W. and Chubb, Henry and Dubin, Anne M. and Marsden, Alison L.},
	year = {2024},
	pages = {20230729},
}

@article{salvador_liquid_2026,
	title = {Liquid {Fourier} {Latent} {Dynamics} {Networks} for fast {GPU}-based numerical simulations in computational cardiology},
	volume = {200},
	issn = {0010-4825},
	url = {https://www.sciencedirect.com/science/article/pii/S0010482525017093},
	doi = {10.1016/j.compbiomed.2025.111355},
	urldate = {2026-09-16},
	journal = {Computers in Biology and Medicine},
	author = {Salvador, Matteo and Marsden, Alison Lesley},
	month = jan,
	year = {2026},
	pages = {111355},
}

@article{du_deep_2022,
	title = {Deep learning-based surrogate model for three-dimensional patient-specific computational fluid dynamics},
	volume = {34},
	issn = {1070-6631},
	url = {https://doi.org/10.1063/5.0101128},
	doi = {10.1063/5.0101128},
	number = {8},
	urldate = {2026-09-16},
	journal = {Physics of Fluids},
	author = {Du, Pan and Zhu, Xiaozhi and Wang, Jian-Xun},
	month = aug,
	year = {2022},
	pages = {081906},
}

@article{long_super-resolution_2023,
	title = {Super-resolution {4D} flow {MRI} to quantify aortic regurgitation using computational fluid dynamics and deep learning},
	volume = {39},
	issn = {1875-8312},
	url = {https://doi.org/10.1007/s10554-023-02815-z},
	doi = {10.1007/s10554-023-02815-z},
	language = {en},
	number = {6},
	urldate = {2026-09-16},
	journal = {The International Journal of Cardiovascular Imaging},
	author = {Long, Derek and McMurdo, Cameron and Ferdian, Edward and Mauger, Charlène A. and Marlevi, David and Nash, Martyn P. and Young, Alistair A.},
	month = jun,
	year = {2023},
	pages = {1189--1202},
}

@article{cicci_efficient_2024,
	title = {Efficient approximation of cardiac mechanics through reduced-order modeling with deep learning-based operator approximation},
	volume = {40},
	copyright = {© 2023 The Authors. International Journal for Numerical Methods in Biomedical Engineering published by John Wiley \& Sons Ltd.},
	issn = {2040-7947},
	url = {https://onlinelibrary.wiley.com/doi/abs/10.1002/cnm.3783},
	doi = {10.1002/cnm.3783},
	language = {en},
	number = {1},
	urldate = {2026-09-16},
	journal = {International Journal for Numerical Methods in Biomedical Engineering},
	author = {Cicci, Ludovica and Fresca, Stefania and Manzoni, Andrea and Quarteroni, Alfio},
	year = {2024},
	pages = {e3783},
}

@article{kissas_machine_2020,
	title = {Machine learning in cardiovascular flows modeling: {Predicting} arterial blood pressure from non-invasive {4D} flow {MRI} data using physics-informed neural networks},
	volume = {358},
	issn = {0045-7825},
	shorttitle = {Machine learning in cardiovascular flows modeling},
	url = {https://www.sciencedirect.com/science/article/pii/S0045782519305055},
	doi = {10.1016/j.cma.2019.112623},
	urldate = {2026-09-16},
	journal = {Computer Methods in Applied Mechanics and Engineering},
	author = {Kissas, Georgios and Yang, Yibo and Hwuang, Eileen and Witschey, Walter R. and Detre, John A. and Perdikaris, Paris},
	month = jan,
	year = {2020},
	pages = {112623},
}

@article{arzani_uncovering_2021,
	title = {Uncovering near-wall blood flow from sparse data with physics-informed neural networks},
	volume = {33},
	issn = {1070-6631},
	url = {https://doi.org/10.1063/5.0055600},
	doi = {10.1063/5.0055600},
	number = {7},
	urldate = {2026-09-16},
	journal = {Physics of Fluids},
	author = {Arzani, Amirhossein and Wang, Jian-Xun and D'Souza, Roshan M.},
	month = jul,
	year = {2021},
	pages = {071905},
}

@article{wong_3d_2025,
	title = {{3D} velocity and pressure field reconstruction in the cardiac left ventricle via physics informed neural network from echocardiography guided by {3D} color {Doppler}},
	volume = {263},
	issn = {0169-2607},
	url = {https://www.sciencedirect.com/science/article/pii/S0169260725000884},
	doi = {10.1016/j.cmpb.2025.108671},
	urldate = {2026-09-16},
	journal = {Computer Methods and Programs in Biomedicine},
	author = {Wong, Hong Shen and Chan, Wei Xuan and Mao, Wenbin and Yap, Choon Hwai},
	month = may,
	year = {2025},
	pages = {108671},
}

@article{vixege_full-volume_2022,
	title = {Full-volume three-component intraventricular vector flow mapping by triplane color {Doppler}},
	volume = {67},
	number = {9},
	journal = {Physics in Medicine \& Biology},
	author = {Vixège, Florian and Berod, Alain and Courand, Pierre-Yves and Mendez, Simon and Nicoud, Franck and Blanc-Benon, Philippe and Vray, Didier and Garcia, Damien},
	year = {2022},
	pages = {095004},
	doi = {10.1088/1361-6560/ac62fe},
}

@inproceedings{huang_diffusionpde_nodate,
	title = {{DiffusionPDE}: {Generative} {PDE}-{Solving} {Under} {Partial} {Observation}},
	language = {en},
	author = {Huang, Jiahe and Yang, Guandao and Wang, Zichen and Park, Jeong Joon},
	booktitle = {Advances in Neural Information Processing Systems},
	volume = {37},
	pages = {130291--130323},
	year = {2024},
	doi = {10.52202/079017-4140},
	url = {https://proceedings.neurips.cc/paper_files/paper/2024/hash/eb3878c1dcbfff9ee95d5d033e5f5942-Abstract-Conference.html},
}

@article{jacobsen_cocogen_2025,
	title = {{CoCoGen}: {Physically} {Consistent} and {Conditioned} {Score}-{Based} {Generative} {Models} for {Forward} and {Inverse} {Problems}},
	volume = {47},
	issn = {1064-8275},
	shorttitle = {{CoCoGen}},
	url = {https://epubs.siam.org/doi/10.1137/24M1636071},
	doi = {10.1137/24M1636071},
	number = {2},
	urldate = {2026-09-16},
	journal = {SIAM Journal on Scientific Computing},
	publisher = {Society for Industrial and Applied Mathematics},
	author = {Jacobsen, Christian and Zhuang, Yilin and Duraisamy, Karthik},
	month = apr,
	year = {2025},
	pages = {C399--C425},
}

@article{amoros-trepat_guiding_2026,
	title = {Guiding diffusion models to reconstruct flow fields from sparse data},
	volume = {38},
	issn = {1070-6631},
	url = {https://doi.org/10.1063/5.0304492},
	doi = {10.1063/5.0304492},
	number = {1},
	urldate = {2026-09-16},
	journal = {Physics of Fluids},
	author = {Amorós-Trepat, Marc and Medrano-Navarro, Luis and Liu, Qiang and Guastoni, Luca and Thuerey, Nils},
	month = jan,
	year = {2026},
	pages = {015112},
}

@article{li_geometry-informed_2023,
	title = {Geometry-{Informed} {Neural} {Operator} for {Large}-{Scale} {3D} {PDEs}},
	volume = {36},
	url = {https://proceedings.neurips.cc/paper_files/paper/2023/hash/70518ea42831f02afc3a2828993935ad-Abstract-Conference.html?utm_source=chatgpt.com},
	doi = {10.52202/075280-1556},
	language = {en},
	urldate = {2026-09-16},
	journal = {Advances in Neural Information Processing Systems},
	author = {Li, Zongyi and Kovachki, Nikola and Choy, Chris and Li, Boyi and Kossaifi, Jean and Otta, Shourya and Nabian, Mohammad Amin and Stadler, Maximilian and Hundt, Christian and Azizzadenesheli, Kamyar and Anandkumar, Animashree},
	month = dec,
	year = {2023},
	pages = {35836--35854},
}

@inproceedings{alkin_universal_nodate,
	title = {Universal {Physics} {Transformers}: {A} {Framework} {For} {Efficiently} {Scaling} {Neural} {Operators}},
	language = {en},
	author = {Alkin, Benedikt and Fürst, Andreas and Schmid, Simon and Gruber, Lukas and Holzleitner, Markus and Brandstetter, Johannes},
	booktitle = {Advances in Neural Information Processing Systems},
	volume = {37},
	pages = {25152--25194},
	year = {2024},
	doi = {10.52202/079017-0793},
	url = {https://proceedings.neurips.cc/paper_files/paper/2024/hash/2cd36d327f33d47b372d4711edd08de0-Abstract-Conference.html},
}

@article{du_conditional_2024,
	title = {Conditional neural field latent diffusion model for generating spatiotemporal turbulence},
	volume = {15},
	copyright = {2024 The Author(s)},
	issn = {2041-1723},
	url = {https://www.nature.com/articles/s41467-024-54712-1},
	doi = {10.1038/s41467-024-54712-1},
	language = {en},
	number = {1},
	urldate = {2026-09-16},
	journal = {Nature Communications},
	publisher = {Nature Publishing Group},
	author = {Du, Pan and Parikh, Meet Hemant and Fan, Xiantao and Liu, Xin-Yang and Wang, Jian-Xun},
	month = nov,
	year = {2024},
	pages = {10416},
}

@article{lu_learning_2021,
	title = {Learning nonlinear operators via {DeepONet} based on the universal approximation theorem of operators},
	volume = {3},
	copyright = {2021 The Author(s), under exclusive licence to Springer Nature Limited},
	issn = {2522-5839},
	url = {https://www.nature.com/articles/s42256-021-00302-5},
	doi = {10.1038/s42256-021-00302-5},
	language = {en},
	number = {3},
	urldate = {2026-09-16},
	journal = {Nature Machine Intelligence},
	publisher = {Nature Publishing Group},
	author = {Lu, Lu and Jin, Pengzhan and Pang, Guofei and Zhang, Zhongqiang and Karniadakis, George Em},
	month = mar,
	year = {2021},
	pages = {218--229},
}

@inproceedings{li_fourier_2020,
	title = {Fourier {Neural} {Operator} for {Parametric} {Partial} {Differential} {Equations}},
	url = {https://openreview.net/forum?id=c8P9NQVtmnO},
	language = {en},
	urldate = {2026-09-16},
	author = {Li, Zongyi and Kovachki, Nikola Borislavov and Azizzadenesheli, Kamyar and Liu, Burigede and Bhattacharya, Kaushik and Stuart, Andrew and Anandkumar, Anima},
	booktitle = {International Conference on Learning Representations},
	year = {2021},
}

@article{kong_learning_2023,
	title = {Learning {Whole} {Heart} {Mesh} {Generation} {From} {Patient} {Images} for {Computational} {Simulations}},
	volume = {42},
	issn = {1558-254X},
	url = {https://ieeexplore.ieee.org/document/9936657},
	doi = {10.1109/TMI.2022.3219284},
	number = {2},
	urldate = {2025-03-01},
	journal = {IEEE Transactions on Medical Imaging},
	author = {Kong, Fanwei and Shadden, Shawn C.},
	month = feb,
	year = {2023},
	note = {Conference Name: IEEE Transactions on Medical Imaging},
	pages = {533--545},
}

@article{kong_deep-learning_2021,
	title = {A deep-learning approach for direct whole-heart mesh reconstruction},
	volume = {74},
	issn = {1361-8415},
	url = {https://www.sciencedirect.com/science/article/pii/S136184152100267X},
	doi = {10.1016/j.media.2021.102222},
	urldate = {2025-03-01},
	journal = {Medical Image Analysis},
	author = {Kong, Fanwei and Wilson, Nathan and Shadden, Shawn},
	month = dec,
	year = {2021},
	pages = {102222},
}

@article{sveinsson_cepero_meshgrow_2026,
	title = {{MeshGrow}: {Integrated} framework for simulation-ready cardiac and vascular mesh construction from medical imaging},
	volume = {15},
	issn = {2048-0040},
	shorttitle = {{MeshGrow}},
	url = {https://doi.org/10.1177/20480040261455944},
	doi = {10.1177/20480040261455944},
	language = {EN},
	urldate = {2026-09-17},
	journal = {JRSM Cardiovascular Disease},
	publisher = {SAGE Publications},
	author = {Sveinsson Cepero, Numi and Narayanan, Arjun and Kong, Fanwei and Shadden, Shawn C.},
	month = may,
	year = {2026},
	pages = {20480040261455944},
}

@article{taylor_experimental_2004,
	title = {Experimental and {Computational} {Methods} in {Cardiovascular} {Fluid} {Mechanics}},
	volume = {36},
	issn = {1545-4479},
	url = {https://www.annualreviews.org/content/journals/10.1146/annurev.fluid.36.050802.121944},
	doi = {10.1146/annurev.fluid.36.050802.121944},
	urldate = {2026-09-17},
	journal = {Annual Review of Fluid Mechanics},
	publisher = {Annual Reviews},
	author = {Taylor, Charles A. and Draney, Mary T.},
	year = {2004},
	pages = {197--231},
}

@article{romano_human_2026,
	title = {Human lungs fluid mechanics: an overview of current modelling techniques},
	volume = {49},
	issn = {1292-895X},
	shorttitle = {Human lungs fluid mechanics},
	url = {https://doi.org/10.1140/epje/s10189-026-00583-x},
	doi = {10.1140/epje/s10189-026-00583-x},
	language = {en},
	number = {5},
	urldate = {2026-09-17},
	journal = {The European Physical Journal E},
	author = {Romanò, Francesco},
	month = apr,
	year = {2026},
	pages = {38},
}

@article{brown_cardiac_2026,
	title = {Cardiac {Mechanics} {Modeling}: {Recent} {Developments} and {Current} {Challenges}},
	volume = {158},
	issn = {1573-2681},
	shorttitle = {Cardiac {Mechanics} {Modeling}},
	url = {https://doi.org/10.1007/s10659-026-10204-5},
	doi = {10.1007/s10659-026-10204-5},
	language = {en},
	number = {2},
	urldate = {2026-09-17},
	journal = {Journal of Elasticity},
	author = {Brown, Aaron L. and Liu, Ju and Ennis, Daniel B. and Marsden, Alison L.},
	month = apr,
	year = {2026},
	pages = {28},
}

@article{saib_review_2025,
	title = {A review of fluid-structure interaction: blood flow in arteries},
	volume = {9},
	issn = {2667-0992},
	shorttitle = {A review of fluid-structure interaction},
	url = {https://www.sciencedirect.com/science/article/pii/S2667099225000271},
	doi = {10.1016/j.bea.2025.100171},
	urldate = {2026-09-17},
	journal = {Biomedical Engineering Advances},
	author = {Saib, Zubeir Allum and Abed, Farid and Ghayesh, Mergen H. and Amabili, Marco},
	month = jun,
	year = {2025},
	pages = {100171},
}

@article{nguyen_introductory_2020,
	title = {An {Introductory} {Overview} of {Image}-{Based} {Computational} {Modeling} in {Personalized} {Cardiovascular} {Medicine}},
	volume = {8},
	issn = {2296-4185},
	url = {https://www.frontiersin.org/journals/bioengineering-and-biotechnology/articles/10.3389/fbioe.2020.529365/full},
	doi = {10.3389/fbioe.2020.529365},
	language = {English},
	urldate = {2026-09-17},
	journal = {Frontiers in Bioengineering and Biotechnology},
	publisher = {Frontiers},
	author = {Nguyen, Thanh Danh and Kadri, Olufemi E. and Voronov, Roman S.},
	month = sep,
	year = {2020},
}

@article{li_multimodality_2023,
	title = {Multi-modality cardiac image computing: {A} survey},
	volume = {88},
	issn = {1361-8415},
	shorttitle = {Multi-modality cardiac image computing},
	url = {https://www.sciencedirect.com/science/article/pii/S1361841523001299},
	doi = {10.1016/j.media.2023.102869},
	urldate = {2026-09-17},
	journal = {Medical Image Analysis},
	author = {Li, Lei and Ding, Wangbin and Huang, Liqin and Zhuang, Xiahai and Grau, Vicente},
	month = aug,
	year = {2023},
	pages = {102869},
}

@article{bissell_4dflow_2023,
	title = {{4D} {Flow} cardiovascular magnetic resonance consensus statement: 2023 update},
	volume = {25},
	issn = {1532-429X},
	shorttitle = {{4D} {Flow} cardiovascular magnetic resonance consensus statement},
	url = {https://doi.org/10.1186/s12968-023-00942-z},
	doi = {10.1186/s12968-023-00942-z},
	number = {1},
	urldate = {2025-03-30},
	journal = {Journal of Cardiovascular Magnetic Resonance},
	author = {Bissell, Malenka M. and Raimondi, Francesca and Ait Ali, Lamia and Allen, Bradley D. and Barker, Alex J. and Bolger, Ann and Burris, Nicholas and Carhäll, Carl-Johan and Collins, Jeremy D. and Ebbers, Tino and Francois, Christopher J. and Frydrychowicz, Alex and Garg, Pankaj and Geiger, Julia and Ha, Hojin and Hennemuth, Anja and Hope, Michael D. and Hsiao, Albert and Johnson, Kevin and Kozerke, Sebastian and Ma, Liliana E. and Markl, Michael and Martins, Duarte and Messina, Marci and Oechtering, Thekla H. and van Ooij, Pim and Rigsby, Cynthia and Rodriguez-Palomares, Jose and Roest, Arno A. W. and Roldán-Alzate, Alejandro and Schnell, Susanne and Sotelo, Julio and Stuber, Matthias and Syed, Ali B. and Töger, Johannes and van der Geest, Rob and Westenberg, Jos and Zhong, Liang and Zhong, Yumin and Wieben, Oliver and Dyverfeldt, Petter},
	month = jul,
	year = {2023},
	pages = {40},
}

@article{zhong_application_2018,
	title = {Application of {Patient}-{Specific} {Computational} {Fluid} {Dynamics} in {Coronary} and {Intra}-{Cardiac} {Flow} {Simulations}: {Challenges} and {Opportunities}},
	volume = {9},
	issn = {1664-042X},
	shorttitle = {Application of {Patient}-{Specific} {Computational} {Fluid} {Dynamics} in {Coronary} and {Intra}-{Cardiac} {Flow} {Simulations}},
	url = {https://pmc.ncbi.nlm.nih.gov/articles/PMC6028770/},
	doi = {10.3389/fphys.2018.00742},
	urldate = {2026-09-17},
	journal = {Frontiers in Physiology},
	author = {Zhong, Liang and Zhang, Jun-Mei and Su, Boyang and Tan, Ru San and Allen, John C. and Kassab, Ghassan S.},
	month = jun,
	year = {2018},
	pages = {742},
}

@article{morris_computational_2016,
	address = {British Cardiac Society},
	title = {Computational fluid dynamics modelling in cardiovascular medicine},
	volume = {102},
	issn = {1468-201X},
	doi = {10.1136/heartjnl-2015-308044},
	language = {eng},
	number = {1},
	journal = {Heart},
	author = {Morris, Paul D. and Narracott, Andrew and von Tengg-Kobligk, Hendrik and Silva Soto, Daniel Alejandro and Hsiao, Sarah and Lungu, Angela and Evans, Paul and Bressloff, Neil W. and Lawford, Patricia V. and Hose, D. Rodney and Gunn, Julian P.},
	month = jan,
	year = {2016},
	pages = {18--28},
}

@article{cimino_vivo_2012,
	series = {Cardiovascular {Flows}},
	title = {\textit{{In} vivo} analysis of intraventricular fluid dynamics in healthy hearts},
	volume = {35},
	issn = {0997-7546},
	url = {https://www.sciencedirect.com/science/article/pii/S0997754612000489},
	doi = {10.1016/j.euromechflu.2012.03.014},
	urldate = {2025-09-23},
	journal = {European Journal of Mechanics - B/Fluids},
	author = {Cimino, S. and Pedrizzetti, G. and Tonti, G. and Canali, E. and Petronilli, V. and De Luca, L. and Iacoboni, C. and Agati, L.},
	month = sep,
	year = {2012},
	pages = {40--46},
}

@article{gharib_optimal_2006,
	title = {Optimal vortex formation as an index of cardiac health},
	volume = {103},
	url = {https://www.pnas.org/doi/abs/10.1073/pnas.0600520103},
	doi = {10.1073/pnas.0600520103},
	number = {16},
	urldate = {2025-09-23},
	journal = {Proceedings of the National Academy of Sciences},
	publisher = {Proceedings of the National Academy of Sciences},
	author = {Gharib, Morteza and Rambod, Edmond and Kheradvar, Arash and Sahn, David J. and Dabiri, John O.},
	month = apr,
	year = {2006},
	pages = {6305--6308},
}

@article{hammareus_wall_2024,
	title = {Wall shear stress measured with {4D} flow {CMR} correlates with biomarkers of inflammation and collagen synthesis in mild-to-moderate ascending aortic dilation and tricuspid aortic valves},
	volume = {25},
	issn = {2047-2404},
	url = {https://doi.org/10.1093/ehjci/jeae130},
	doi = {10.1093/ehjci/jeae130},
	number = {10},
	urldate = {2025-03-30},
	journal = {European Heart Journal - Cardiovascular Imaging},
	author = {Hammaréus, Filip and Trenti, Chiara and Björck, Hanna M and Engvall, Jan and Lekedal, Hanna and Krzynska-Trzebiatowska, Aleksandra and Kylhammar, David and Lindenberger, Marcus and Lundberg, Anna K and Nilsson, Fredrik and Nilsson, Lennart and Swahn, Eva and Jonasson, Lena and Dyverfeldt, Petter},
	month = oct,
	year = {2024},
	pages = {1384--1393},
}

@article{mittal_computational_2016,
	title = {Computational modeling of cardiac hemodynamics: {Current} status and future outlook},
	volume = {305},
	issn = {0021-9991},
	shorttitle = {Computational modeling of cardiac hemodynamics},
	url = {https://www.sciencedirect.com/science/article/pii/S0021999115007627},
	doi = {10.1016/j.jcp.2015.11.022},
	urldate = {2025-03-01},
	journal = {Journal of Computational Physics},
	author = {Mittal, Rajat and Seo, Jung Hee and Vedula, Vijay and Choi, Young J. and Liu, Hang and Huang, H. Howie and Jain, Saurabh and Younes, Laurent and Abraham, Theodore and George, Richard T.},
	month = jan,
	year = {2016},
	pages = {1065--1082},
}

@article{rodriguez_munoz_intracardiac_2013,
	title = {Intracardiac flow visualization: current status and future directions},
	volume = {14},
	issn = {2047-2404},
	shorttitle = {Intracardiac flow visualization},
	url = {https://doi.org/10.1093/ehjci/jet086},
	doi = {10.1093/ehjci/jet086},
	number = {11},
	urldate = {2025-09-24},
	journal = {European Heart Journal - Cardiovascular Imaging},
	author = {Rodriguez Muñoz, Daniel and Markl, Michael and Moya Mur, José Luis and Barker, Alex and Fernández-Golfín, Covadonga and Lancellotti, Patrizio and Zamorano Gómez, José Luis},
	month = nov,
	year = {2013},
	pages = {1029--1038},
}

@article{rothenberger_modeling_2022,
	title = {Modeling {Bias} {Error} in {4D} {Flow} {MRI} {Velocity} {Measurements}},
	volume = {41},
	issn = {1558-254X},
	url = {https://ieeexplore.ieee.org/document/9705548},
	doi = {10.1109/TMI.2022.3149421},
	number = {7},
	urldate = {2025-06-13},
	journal = {IEEE Transactions on Medical Imaging},
	author = {Rothenberger, Sean M. and Zhang, Jiacheng and Brindise, Melissa C. and Schnell, Susanne and Markl, Michael and Vlachos, Pavlos P. and Rayz, Vitaliy L.},
	month = jul,
	year = {2022},
	pages = {1802--1812},
}

@article{russ_pulsed_2023,
	title = {Pulsed wave {Doppler} ultrasound: {Accuracy}, variability, and impact of acquisition parameters on flow measurements},
	volume = {50},
	copyright = {© 2023 American Association of Physicists in Medicine.},
	issn = {2473-4209},
	shorttitle = {Pulsed wave {Doppler} ultrasound},
	url = {https://onlinelibrary.wiley.com/doi/abs/10.1002/mp.16774},
	doi = {10.1002/mp.16774},
	language = {en},
	number = {11},
	urldate = {2025-09-24},
	journal = {Medical Physics},
	author = {Russ, Megan K. and Lafata, Nicole M. and Robertson, Scott H. and Samei, Ehsan},
	year = {2023},
	note = {\_eprint: https://aapm.onlinelibrary.wiley.com/doi/pdf/10.1002/mp.16774},
	pages = {6704--6713},
}

@article{nayak_cardiovascular_2015,
	title = {Cardiovascular magnetic resonance phase contrast imaging},
	volume = {17},
	issn = {1532-429X},
	doi = {10.1186/s12968-015-0172-7},
	language = {eng},
	number = {1},
	journal = {Journal of Cardiovascular Magnetic Resonance: Official Journal of the Society for Cardiovascular Magnetic Resonance},
	author = {Nayak, Krishna S. and Nielsen, Jon-Fredrik and Bernstein, Matt A. and Markl, Michael and D Gatehouse, Peter and M Botnar, Rene and Saloner, David and Lorenz, Christine and Wen, Han and S Hu, Bob and Epstein, Frederick H. and N Oshinski, John and Raman, Subha V.},
	month = aug,
	year = {2015},
	pages = {71},
}

@article{sorajja_scaihfsa_2017,
	title = {{SCAI}/{HFSA} clinical expert consensus document on the use of invasive hemodynamics for the diagnosis and management of cardiovascular disease},
	volume = {89},
	copyright = {© 2017 the Society for Cardiovascular Angiography and Interventions and the Heart Failure Society of America},
	issn = {1522-726X},
	url = {https://onlinelibrary.wiley.com/doi/abs/10.1002/ccd.26888},
	doi = {10.1002/ccd.26888},
	language = {en},
	number = {7},
	urldate = {2026-09-17},
	journal = {Catheterization and Cardiovascular Interventions},
	author = {Sorajja, Paul and Borlaug, Barry A. and Dimas, Vasiliki V. and Fang, James C. and Forfia, Paul R. and Givertz, Michael M. and Kapur, Navin K. and Kern, Morton J. and Naidu, Srihari S.},
	year = {2017},
	pages = {E233--E247},
}

@article{bavo_patient-specific_2016,
	title = {Patient-specific {CFD} simulation of intraventricular haemodynamics based on {3D} ultrasound imaging},
	volume = {15},
	issn = {1475-925X},
	doi = {10.1186/s12938-016-0231-9},
	language = {eng},
	number = {1},
	journal = {Biomedical Engineering Online},
	author = {Bavo, A. M. and Pouch, A. M. and Degroote, J. and Vierendeels, J. and Gorman, J. H. and Gorman, R. C. and Segers, P.},
	month = sep,
	year = {2016},
	pages = {107},
}

@misc{kong_image-based_2026,
	title = {Image-{Based} {Whole}-{Heart} {Cardiac} {Flow} {Simulations} in {Health} and {Congenital} {Heart} {Disease}},
	copyright = {Creative Commons Attribution Non Commercial No Derivatives 4.0 International},
	url = {https://arxiv.org/abs/2605.09629},
	doi = {10.48550/ARXIV.2605.09629},
	language = {en},
	urldate = {2026-06-03},
	publisher = {arXiv},
	author = {Kong, Fanwei and Brown, Aaron and Loecher, Michael and Choi, Perry S. and Shi, Lei and Ma, Michael and Ennis, Daniel B. and Marsden, Alison},
	year = {2026},
	note = {Version Number: 1},
}

@article{seo_effect_2013,
	title = {Effect of diastolic flow patterns on the function of the left ventricle},
	volume = {25},
	issn = {1070-6631},
	url = {https://doi.org/10.1063/1.4819067},
	doi = {10.1063/1.4819067},
	number = {11},
	urldate = {2025-09-23},
	journal = {Physics of Fluids},
	author = {Seo, Jung Hee and Mittal, Rajat},
	month = aug,
	year = {2013},
	pages = {110801},
}

@article{vedula_hemodynamics_2015,
	title = {Hemodynamics in the {Left} {Atrium} and {Its} {Effect} on {Ventricular} {Flow} {Patterns}},
	volume = {137},
	issn = {0148-0731, 1528-8951},
	url = {https://asmedigitalcollection.asme.org/biomechanical/article/doi/10.1115/1.4031487/371134/Hemodynamics-in-the-Left-Atrium-and-Its-Effect-on},
	doi = {10.1115/1.4031487},
	language = {en},
	number = {11},
	urldate = {2025-09-23},
	journal = {Journal of Biomechanical Engineering},
	author = {Vedula, Vijay and George, Richard and Younes, Laurent and Mittal, Rajat},
	month = nov,
	year = {2015},
	pages = {111003},
}

@article{black_calibration_2023,
	title = {Calibration of patient-specific boundary conditions for coupled {CFD} models of the aorta derived from {4D} {Flow}-{MRI}},
	volume = {11},
	issn = {2296-4185},
	url = {https://pmc.ncbi.nlm.nih.gov/articles/PMC10210162/},
	doi = {10.3389/fbioe.2023.1178483},
	urldate = {2026-09-17},
	journal = {Frontiers in Bioengineering and Biotechnology},
	author = {Black, Scott MacDonald and Maclean, Craig and Hall Barrientos, Pauline and Ritos, Konstantinos and McQueen, Alistair and Kazakidi, Asimina},
	month = may,
	year = {2023},
	pages = {1178483},
}

@article{antonuccio_effects_2021,
	title = {Effects of {Uncertainty} of {Outlet} {Boundary} {Conditions} in a {Patient}-{Specific} {Case} of {Aortic} {Coarctation}},
	volume = {49},
	issn = {1573-9686},
	url = {https://doi.org/10.1007/s10439-021-02841-9},
	doi = {10.1007/s10439-021-02841-9},
	language = {en},
	number = {12},
	urldate = {2026-09-17},
	journal = {Annals of Biomedical Engineering},
	author = {Antonuccio, Maria Nicole and Mariotti, Alessandro and Fanni, Benigno Marco and Capellini, Katia and Capelli, Claudio and Sauvage, Emilie and Celi, Simona},
	month = dec,
	year = {2021},
	pages = {3494--3507},
}

@article{schiavazzi_patient-specific_2017,
	title = {Patient-specific parameter estimation in single-ventricle lumped circulation models under uncertainty},
	volume = {33},
	issn = {2040-7947},
	doi = {10.1002/cnm.2799},
	language = {eng},
	number = {3},
	journal = {International Journal for Numerical Methods in Biomedical Engineering},
	author = {Schiavazzi, Daniele E. and Baretta, Alessia and Pennati, Giancarlo and Hsia, Tain-Yen and Marsden, Alison L.},
	month = mar,
	year = {2017},
	pages = {e02799},
}

@article{itu_personalized_2017,
	title = {Personalized blood flow computations: {A} hierarchical parameter estimation framework for tuning boundary conditions},
	volume = {33},
	copyright = {Copyright © 2016 John Wiley \& Sons, Ltd.},
	issn = {2040-7947},
	shorttitle = {Personalized blood flow computations},
	url = {https://onlinelibrary.wiley.com/doi/abs/10.1002/cnm.2803},
	doi = {10.1002/cnm.2803},
	language = {en},
	number = {3},
	urldate = {2026-09-17},
	journal = {International Journal for Numerical Methods in Biomedical Engineering},
	author = {Itu, Lucian and Sharma, Puneet and Suciu, Constantin and Moldoveanu, Florin and Comaniciu, Dorin},
	year = {2017},
	pages = {e02803},
}

@article{salvador_fast_2023,
	title = {Fast and robust parameter estimation with uncertainty quantification for the cardiac function},
	volume = {231},
	issn = {1872-7565},
	doi = {10.1016/j.cmpb.2023.107402},
	language = {eng},
	journal = {Computer Methods and Programs in Biomedicine},
	author = {Salvador, Matteo and Regazzoni, Francesco and Dede', Luca and Quarteroni, Alfio},
	month = apr,
	year = {2023},
	pages = {107402},
}

@inproceedings{liu_echo4dir_2027,
	address = {Cham},
	title = {{Echo4DIR}: {4D} {Implicit} {Heart} {Reconstruction} from {2D} {Echocardiography} {Videos}},
	isbn = {978-3-032-38186-6},
	shorttitle = {{Echo4DIR}},
	doi = {10.1007/978-3-032-38186-6_49},
	language = {en},
	booktitle = {Medical {Image} {Computing} and {Computer} {Assisted} {Intervention} – {MICCAI} 2026},
	publisher = {Springer Nature Switzerland},
	author = {Liu, Yanan and Li, Qinya and Zhang, Hao and He, Kangjian and Yang, Xuan and Li, Hao and Xu, Dan and Li, Lei},
	editor = {Yang, Guang and Adeli, Ehsan and de Bruijne, Marleen and Papież, Bartłomiej W. and Speidel, Stefanie and Tiwari, Pallavi and Zheng, Guoyan and Yaqub, Mohammad and Dou, Qi and Rekik, Islem},
	year = {2026},
	pages = {517--526},
}

@article{you_physics-guided_2022,
	title = {A {Physics}-{Guided} {Neural} {Operator} {Learning} {Approach} to {Model} {Biological} {Tissues} {From} {Digital} {Image} {Correlation} {Measurements}},
	volume = {144},
	issn = {0148-0731, 1528-8951},
	url = {https://asmedigitalcollection.asme.org/biomechanical/article/144/12/121012/1147461/A-Physics-Guided-Neural-Operator-Learning-Approach},
	doi = {10.1115/1.4055918},
	language = {en},
	number = {12},
	urldate = {2026-11-13},
	journal = {Journal of Biomechanical Engineering},
	author = {You, Huaiqian and Zhang, Quinn and Ross, Colton J. and Lee, Chung-Hao and Hsu, Ming-Chen and Yu, Yue},
	month = dec,
	year = {2022},
	pages = {121012},
}

@misc{koohy_physics-conditioned_2026,
	title = {A {Physics}-{Conditioned} {Neural} {Operator} for {Generalization} of {Atrioventricular} {Valve} {Mechanics} across {Pressure} and {Tissue} {Properties}},
	url = {http://arxiv.org/abs/2609.23826},
	doi = {10.48550/arXiv.2609.23826},
	urldate = {2026-11-13},
	publisher = {arXiv},
	author = {Koohy, Shawn and Wu, Wensi and Jolley, Matthew A. and Perdikaris, Paris},
	month = sep,
	year = {2026},
	note = {arXiv:2609.23826 [cs.LG]},
}

@article{naghavi_rapid_2026,
	title = {Rapid prediction of cardiac activation in the left ventricle with geometric deep learning: a step towards cardiac resynchronization therapy planning},
	volume = {9},
	copyright = {2026 The Author(s)},
	issn = {2398-6352},
	shorttitle = {Rapid prediction of cardiac activation in the left ventricle with geometric deep learning},
	url = {https://www.nature.com/articles/s41746-026-02399-7},
	doi = {10.1038/s41746-026-02399-7},
	language = {en},
	number = {1},
	urldate = {2026-11-13},
	journal = {npj Digital Medicine},
	publisher = {Nature Publishing Group},
	author = {Naghavi, Ehsan and Wang, Haifeng and Ziaei-Rad, Vahid and Guccione, Julius and Kassab, Ghassan and Boddeti, Vishnu and Baek, Seungik and Lee, Lik-Chuan},
	month = feb,
	year = {2026},
	pages = {225},
}

@article{shi_heartsimsage_2026,
	title = {{HeartSimSage}: {Attention}-enhanced graph neural networks for accelerating cardiac mechanics modeling},
	volume = {560},
	issn = {0021-9991},
	shorttitle = {{HeartSimSage}},
	url = {https://www.sciencedirect.com/science/article/pii/S0021999126002457},
	doi = {10.1016/j.jcp.2026.114895},
	urldate = {2026-11-13},
	journal = {Journal of Computational Physics},
	author = {Shi, Lei and Chen, Yurui and Vedula, Vijay},
	month = sep,
	year = {2026},
	pages = {114895},
}

@article{kaczmarek_reconstructing_2025,
	title = {Reconstructing cerebral hemodynamics from sparse data using {Neural} {Operator} {Transformers}},
	volume = {195},
	issn = {0010-4825},
	url = {https://www.sciencedirect.com/science/article/pii/S0010482525008431},
	doi = {10.1016/j.compbiomed.2025.110492},
	urldate = {2026-11-13},
	journal = {Computers in Biology and Medicine},
	author = {Kaczmarek, Wojciech and Magdziarz Ibrahim-El-Nur, Jakub and Łoś, Magdalena and Roleder, Tomasz},
	month = sep,
	year = {2025},
	pages = {110492},
}

@article{ryan_physics-informed_2026,
	title = {Physics-{Informed} {Neural} {Operators} for {Parameter} {Inference} in {Multi}-vessel {Cardiovascular} {Networks}},
	issn = {1573-9686},
	url = {https://doi.org/10.1007/s10439-026-04219-1},
	doi = {10.1007/s10439-026-04219-1},
	language = {en},
	urldate = {2026-11-13},
	journal = {Annals of Biomedical Engineering},
	author = {Ryan, William and Taylor-LaPole, Alyssa and Olufsen, Mette S. and Vyshemirsky, Vladislav and Husmeier, Dirk},
	month = jun,
	year = {2026},
}

@article{davey_simulating_2024,
	title = {Simulating cardiac fluid dynamics in the human heart},
	volume = {3},
	copyright = {https://creativecommons.org/licenses/by/4.0/},
	issn = {2752-6542},
	url = {https://academic.oup.com/pnasnexus/article/doi/10.1093/pnasnexus/pgae392/7754726},
	doi = {10.1093/pnasnexus/pgae392},
	language = {en},
	number = {10},
	urldate = {2025-05-15},
	journal = {PNAS Nexus},
	author = {Davey, Marshall and Puelz, Charles and Rossi, Simone and Smith, Margaret Anne and Wells, David R and Sturgeon, Gregory M and Segars, W Paul and Vavalle, John P and Peskin, Charles S and Griffith, Boyce E},
	editor = {Faghih, Rose},
	month = oct,
	year = {2024},
	pages = {pgae392},
}

@article{feng_whole-heart_2024,
	title = {Whole-heart modelling with valves in a fluid–structure interaction framework},
	volume = {420},
	issn = {0045-7825},
	url = {https://www.sciencedirect.com/science/article/pii/S0045782523008472},
	doi = {10.1016/j.cma.2023.116724},
	urldate = {2025-09-27},
	journal = {Computer Methods in Applied Mechanics and Engineering},
	author = {Feng, Liuyang and Gao, Hao and Luo, Xiaoyu},
	month = feb,
	year = {2024},
	pages = {116724},
}

@article{karabelas_global_2022,
	title = {Global {Sensitivity} {Analysis} of {Four} {Chamber} {Heart} {Hemodynamics} {Using} {Surrogate} {Models}},
	volume = {69},
	issn = {1558-2531},
	url = {https://ieeexplore.ieee.org/document/9745350},
	doi = {10.1109/TBME.2022.3163428},
	number = {10},
	urldate = {2026-02-08},
	journal = {IEEE Transactions on Biomedical Engineering},
	author = {Karabelas, Elias and Longobardi, Stefano and Fuchsberger, Jana and Razeghi, Orod and Rodero, Cristobal and Strocchi, Marina and Rajani, Ronak and Haase, Gundolf and Plank, Gernot and Niederer, Steven},
	month = oct,
	year = {2022},
	pages = {3216--3223},
}

@inproceedings{chidambaram_what_2024,
	title = {What does guidance do? {A} fine-grained analysis in a simple setting},
	shorttitle = {What does guidance do?},
	url = {https://proceedings.neurips.cc/paper_files/paper/2024/hash/9a3942c235daa9c5f62a8598ae81a946-Abstract-Conference.html},
	doi = {10.52202/079017-2698},
	urldate = {2026-11-20},
	author = {Chidambaram, Muthu and Gatmiry, Khashayar and Chen, Sitan and Lee, Holden and Lu, Jianfeng},
	booktitle = {Advances in Neural Information Processing Systems},
	volume = {37},
	pages = {84968--85005},
	year = {2024},
}

@misc{ozturk2026spatialtemporalsuperresolutiondenoising,
      title={Spatial and Temporal Super-Resolution and Denoising of Intracardiac 4D Flow MRI}, 
      author={Yusuf A. Ozturk and Jie Zheng and Fanwei Kong},
      year={2026},
      eprint={2611.04053},
      archivePrefix={arXiv},
      primaryClass={cs.CV},
      url={https://arxiv.org/abs/2611.04053}, 
}

@article{ferdian20204dflownet,
  title={4DFlowNet: super-resolution 4D flow MRI using deep learning and computational fluid dynamics},
  author={Ferdian, Edward and Suinesiaputra, Avan and Dubowitz, David J and Zhao, Debbie and Wang, Alan and Cowan, Brett and Young, Alistair A},
  journal={Frontiers in Physics},
  volume={8},
  pages={138},
  year={2020},
  doi={10.3389/fphy.2020.00138},
  publisher={Frontiers Media SA}
}

@ARTICLE{Callmer11456266,
  author={Callmer, Pia and Bonini, Mia and Ferdian, Edward and Nordsletten, David and Giese, Daniel and Young, Alistair A. and Fyrdahl, Alexander and Marlevi, David},
  journal={IEEE Transactions on Medical Imaging}, 
  title={Deep Learning for Temporal Super-Resolution 4D Flow MRI}, 
  year={2026},
  volume={45},
  number={7},
  pages={3451-3463},
  doi={10.1109/TMI.2026.3676987}}

\appendix
\numberwithin{figure}{section}
\section{Additional figures}

\begin{figure}[htbp]
	\centering
	\includegraphics[width=\linewidth]
		{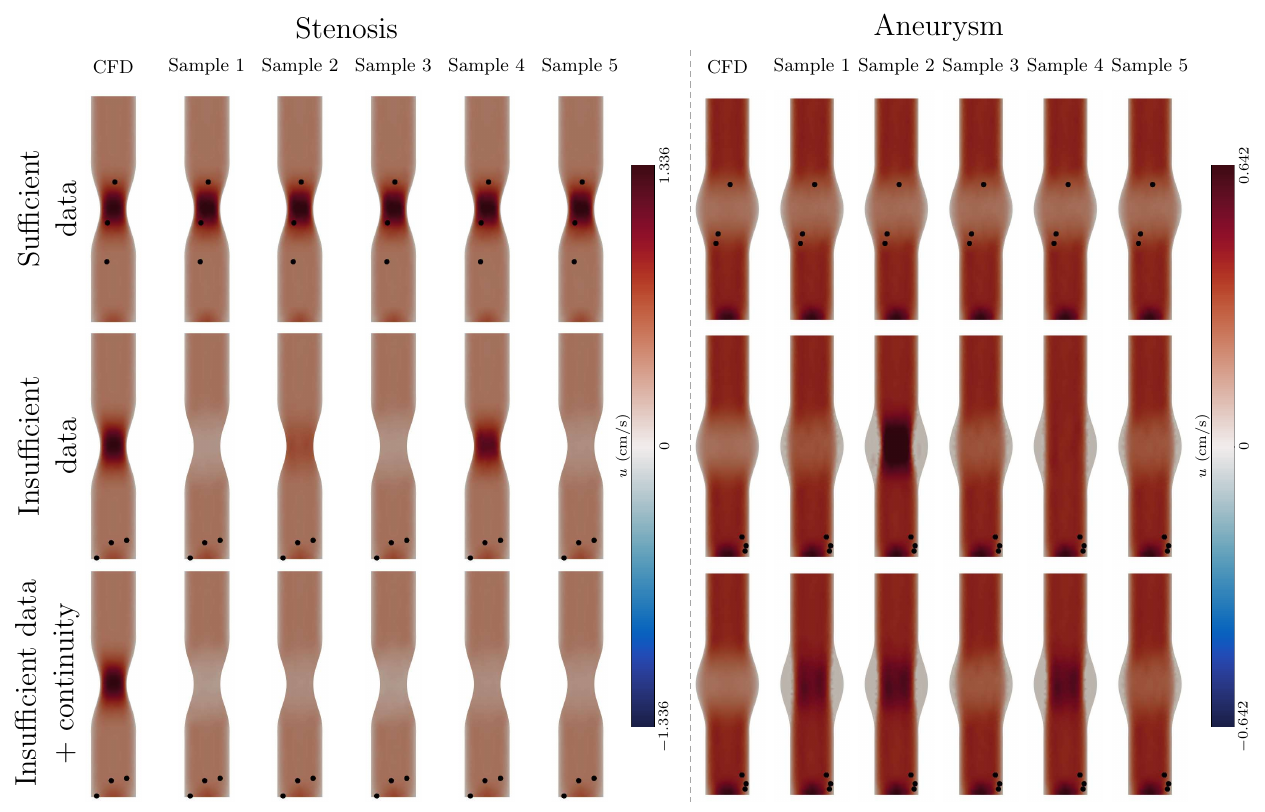}
	\caption{Conditionally generated axial-velocity samples from the
	no-template physical-coordinate baseline for the stationary stenosis
	(left) and aneurysm (right) validation cases at $t=0.5$ s.  The columns,
	rows, and sensor markers follow the arrangement in
	Figure~\ref{fig:stationary_vessel_losses}.}
	\label{fig:stationary_vessel_losses_physical}
\end{figure}

\begin{figure}[h]
	\centering
	\includegraphics[width=0.98\linewidth]{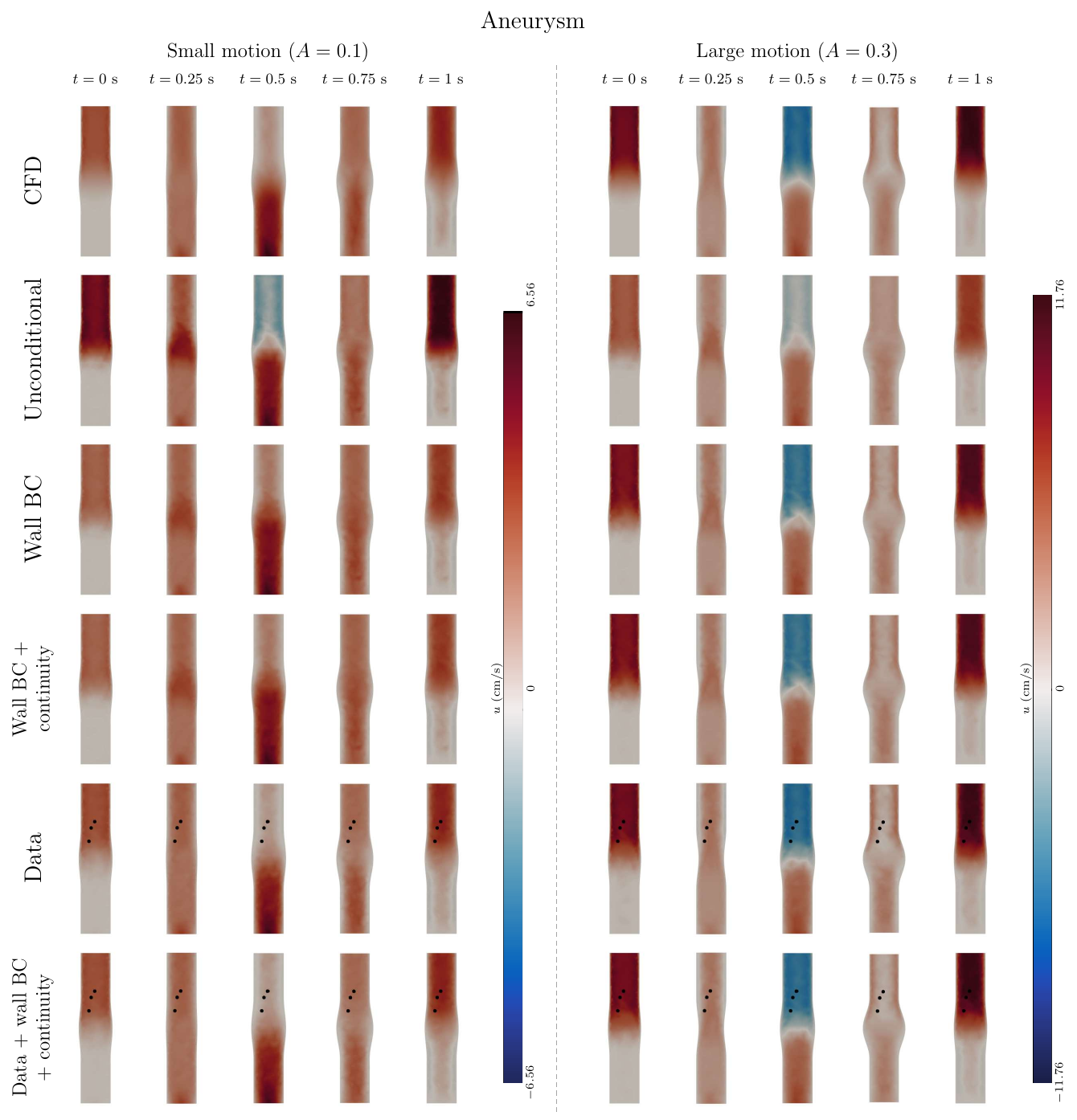}
	\caption{Full-cycle axial velocity $u$ for the aneurysm validation cases
	with small ($A=0.1$, left) and large ($A=0.3$, right) wall motions. Columns
	show five times spanning one cardiac cycle. Rows compare CFD with generated
	sample 2 under unconditional, wall-BC, wall-BC plus continuity, data, and
	data plus wall-BC and continuity conditioning.}
	\label{fig:moving_walls_whole_cycle_aneurysm}
\end{figure}

\begin{figure}[h]
	\centering
	\includegraphics[width=0.98\linewidth]{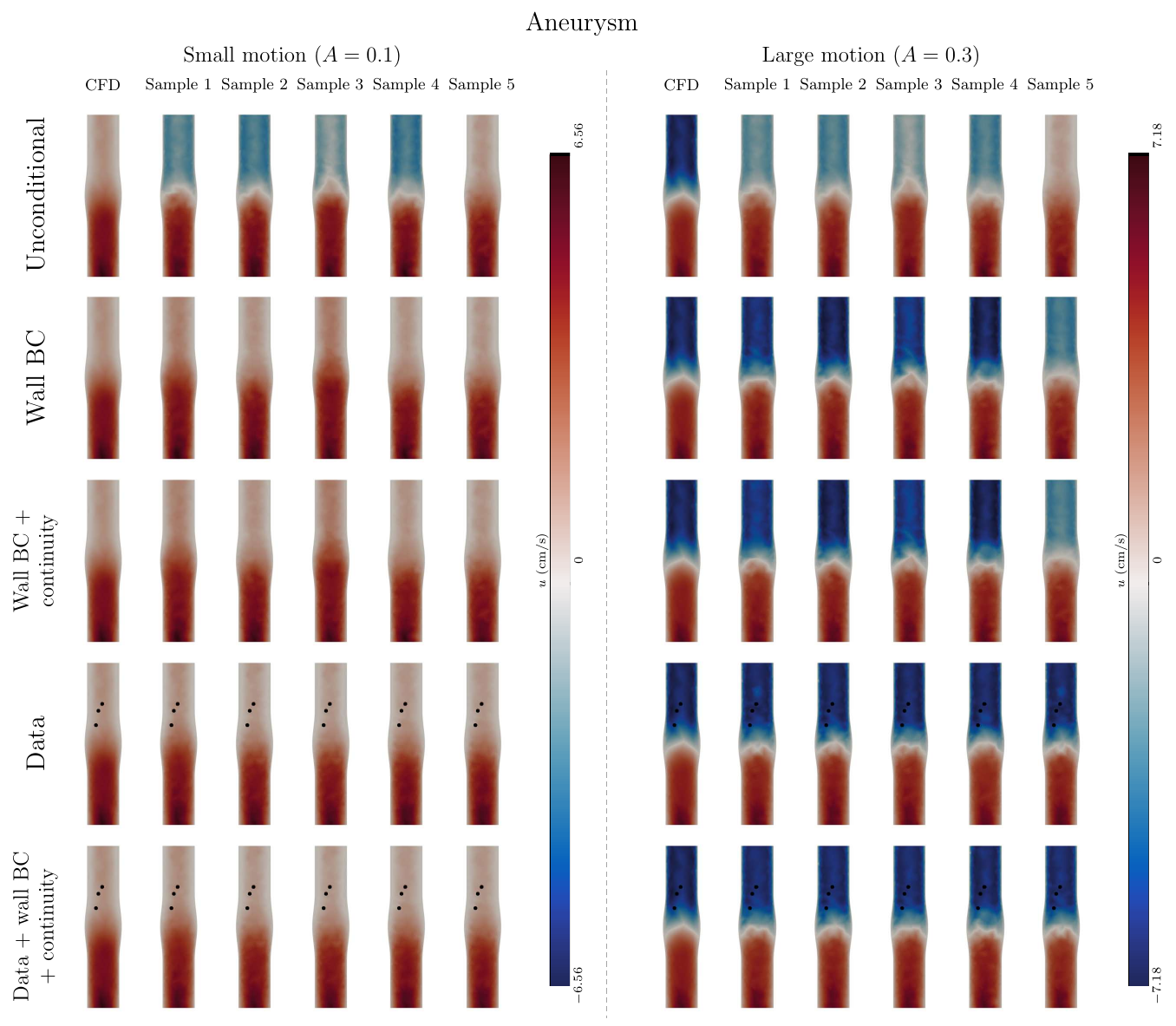}
	\caption{Generated-sample variability at $t=0.5$ s for the aneurysm
	validation cases with small ($A=0.1$, left) and large ($A=0.3$, right) wall
	motions. Each conditioning row shows the CFD field and five generated
	samples.}
	\label{fig:moving_walls_samples_aneurysm}
\end{figure}

\begin{figure}
    \centering
    \includegraphics[width=0.85\textwidth]{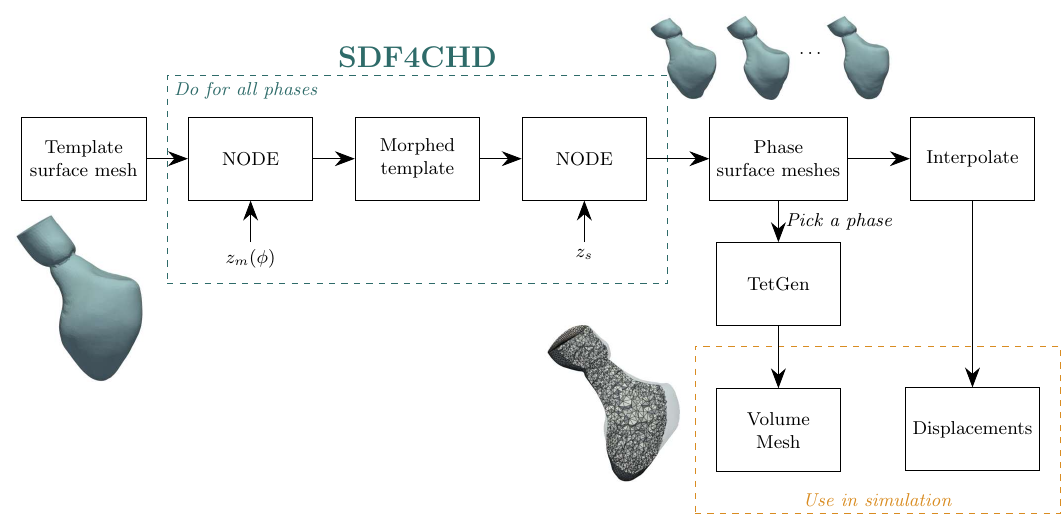}
    \caption{SDF4CHD framework for generating left ventricle geometries.}
    \label{fig:sdf4chd_lv}
\end{figure}

\begin{figure}
	\centering
	\includegraphics[height=0.5\textwidth]{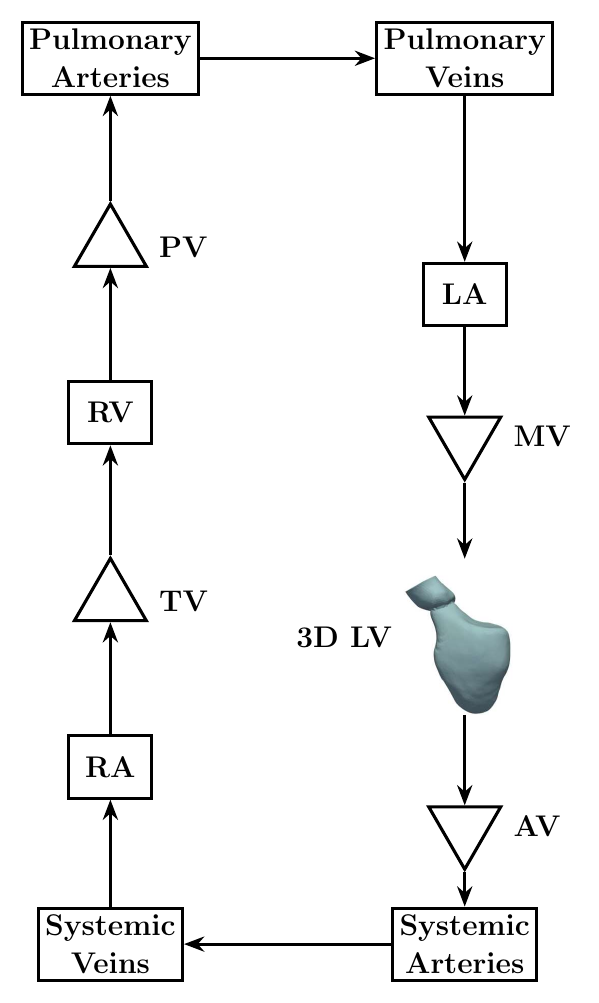}
	\caption{Coupled 3D--0D model used for LV simulations. LA: left atrium; MV: mitral valve; AV: aortic valve; RA: right atrium; TV: tricuspid valve; RV: right ventricle; PV: pulmonary valve.}
	\label{fig:3d0d_model}
\end{figure}
\end{document}